\documentclass[12pt]{article}
\usepackage[utf8]{inputenc}
\usepackage{graphicx}
\usepackage{float}
\usepackage{indentfirst}
\usepackage{cite}
\usepackage{gensymb}
\usepackage[margin=1.0in]{geometry}
\usepackage{setspace} 
\usepackage{tabularx}
\usepackage{wrapfig}
\usepackage[labelfont=bf]{caption}
\usepackage[font={footnotesize}]{caption}
\usepackage[nottoc]{tocbibind}
\usepackage{hyperref}
\usepackage{authblk}
\usepackage{amsmath}
\usepackage[table, dvipsnames]{xcolor}
\usepackage[version=4]{mhchem}
\usepackage{booktabs}

\hypersetup{
    colorlinks,
    citecolor=black,
    filecolor=black,
    linkcolor=black,
    urlcolor=black
}
\usepackage{subfig}
\title{Confinement-Dependent Photodimerization and Cleavage of Coumarin in Bulk Polymer Networks}
\author{Surbhi Punhani-Schillinger, Grant VanWoert, M. Reed Blocksome, Charlie Burton, Michelle M.\ Driscoll, Robert C.\ Ferrier Jr.\, Caroline Szczepanski}
\date{\today}

\begin{document}

\maketitle

\section*{Abstract}
%Basic introduction (1-2) 
%50-250 WORDS per RSC guidelines, single paragraph
Photo-responsive groups within a bulk polymer network are attractive for materials encountering diverse and dynamic environments such as separation systems, medical devices and smart coatings. 
%More detailed background (2-3) 
However, the influence of network constraints, particularly on photo-mediated events and switchable  behavior are not fully understood, as prior works have  largely focused on thin films and/or dilute systems. 
Here, we investigate the dimerization and cleavage of a coumarin functionalized acrylate integrated into a soft polymer network based in poly(ethylene glycol) acrylate. 
%This consisting of a permanent cross-linker and a co-polymer. 
Dynamic mechanical analysis (DMA) shows post-cure irradiation with 365 nm induces the dimerization of coumarin groups; this process is significantly slower than the free-radical polymerization of the base acrylic network. 
The rate and efficiency of coumarin dimerization is influenced by the network architecture and composition: higher coumarin content correlates to slower photo-mediated cross-linking events within the network. 
Additionally, gradients in network cross-linking were observed in samples with high coumarin content as a result of light attenuation. Our analysis highlights how the extent of coumarin dimerization impacts key surface properties such as morphology evolution during swelling and surface wettability.
% Thi gradient doesn't disappear as the samples are irradiated over time.
% However, we demonstrate that the photo-cleavage process with 254 nm is limited to the surface only, as the DMA measurements show no change in Young's Modulus of the bulk network. 
Overall, this investigation into the kinetics of photo-switchable coumarin within a bulk network establishes design principles needed for designing soft materials with complex patterning, responsive behavior, and dynamic wettability.

\begin{figure}[H]
    \centering
    \includegraphics[scale=0.6, angle=0, trim={0cm 0cm 0cm 0cm},clip]{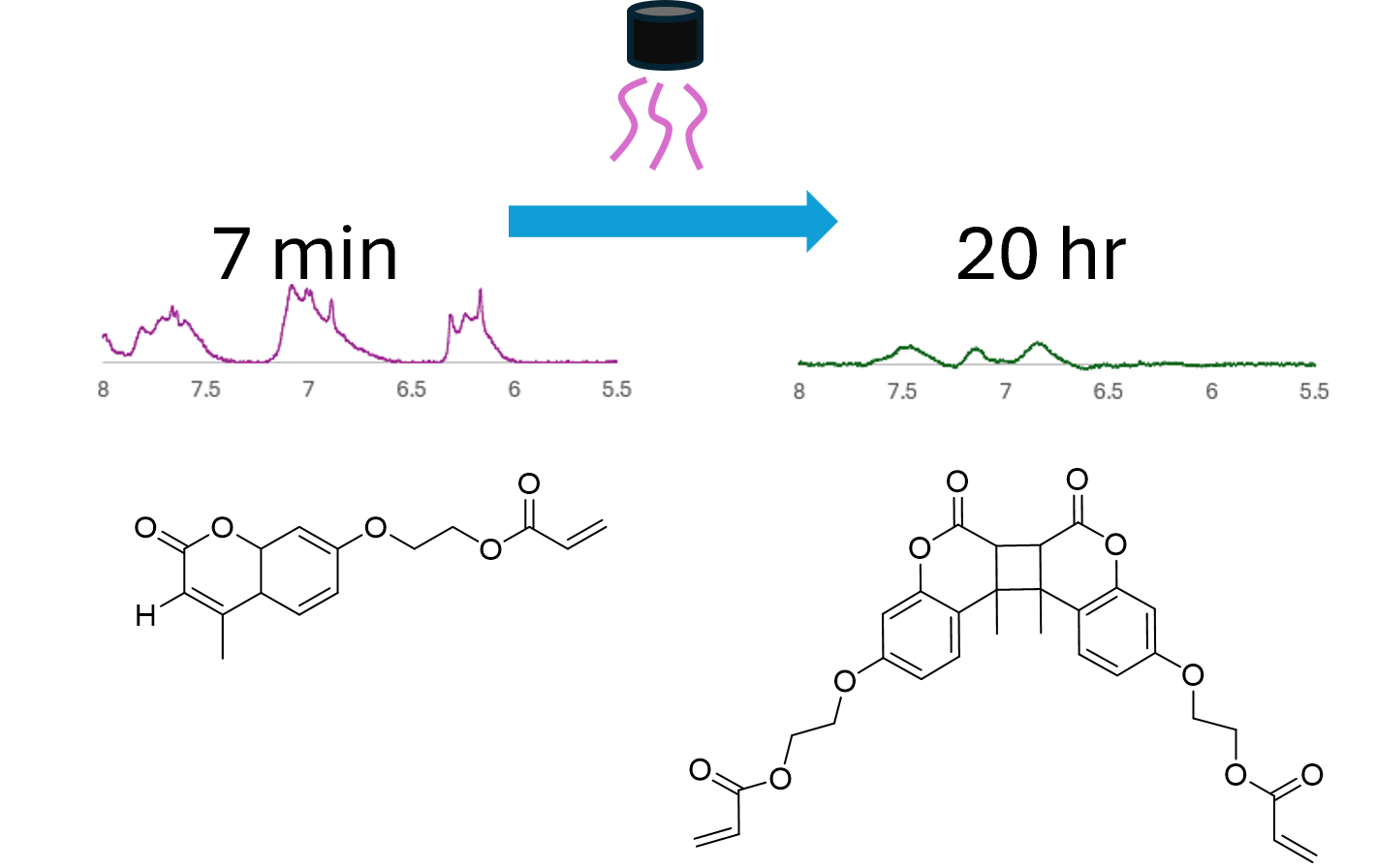}
    %\caption{\textbf{}}
    \label{fig:abstract}
\end{figure}

\newpage
\doublespacing

\newpage
\doublespacing
%the introduction should serve three main purposes: 1) expose the gaps in the current state of the field,
%2) state the main problem your work addresses, and 3) use literature to justify the novelty of your work's contribution.
\section{Introduction}
%1st paragraph: follow inverted triangle principle
%%first sentence should be broad in scope and should attract the reader's attention
Numerous dynamic chemistries are being integrated into soft materials to engineer responses to external stimuli including pH, temperature, or solvent exposure\cite{Wan2022, ZENG20136929, sinkel, ji,  GOPONENKO2016415, Chakma2019Dynamic}.
%%narrow topic by citing work
These adaptive materials enable applications in fields including soft-robotics, tissue engineering, drug delivery and anti-fouling coatings \cite{HUANG2020110094, YUAN2017569, Rosario2024, Burroughs2023Gelation}. Incorporating dynamic chemistry within polymer systems, in particular, allows for dynamic modulation of critical parameters related to stiffness, rheology, processing, etc. 
A large fraction of these dynamic systems have been investigated to promote sol-to-gel transitions; i.e., external stimuli can induce reversible transitions between a solid and a liquid state. 
% The dynamic behavior makes them an attractive candidate for dynamic platforms \cite{creton, apostolides}. 
Among various stimuli-responsive systems, photo-responsive materials are particularly attractive because they offer non-invasive, energy efficient, spatiotemporal controlled, and accessible tunability \cite{Lu2023, https://doi.org/10.1002/adma.74258, Burroughs2023Gelation}.  
However, despite extensive advances in the development of photo-responsive materials, understanding of the spatial and temporal scales over which dynamic chemistries can operate when constrained within a bulk network remains limited\cite{doi:10.31635/ccschem.026.202607612, COLANGES2025113655}.

%middle paraphraphs: literature review
%Historically - dynamic chemistry in polymer gels
%the beginning should cite the most important historical contributions that this paper uses as foundation (Colanges)
%
% In photo-responsive systems,
Traditionally, a photopolymer network consists of a three-dimensional structure that is formed via light irradiation of a liquid resin (i.e., a solution of (co)monomers, cross-linkers, and initiators). 
The presence of cross-links provides dimensional stability and integrity to the formed network, while the flexibility and chain length of the cross-links impacts the overall stiffness and flexibility of the network
% allows for some modulation   
\cite{gels8090577, 10.1021/acs.chemmater.4c02573, anastasiadis}. 
Incorporating dynamic chemistry, particularly responsive cross-linkers, thus allows for the modulation of network properties such as stiffness and swelling capacity via manipulation of cross-link density
% . 
% In particular, dynamic cross-links influence network properties including stiffness and swelling capacity 
\cite{TANG2025101872, 10.1039/c9py00261h, VanZanten2024, polym13030396}.
A number of photoswitchable chemistries including azobenzene, spiropyran, coumarin, cinnamoyl, and anthracene have been explored explicitly for this objective\cite{Xu2026Multistate, anastasiadis, 10.1039/c9py00261h, Wagner, polym13030396}. %The cured flexible network can be tuned on the basis of the dynamic chemistry incorporated.  
% For instance, with a photo-responsive cross-linker, the chemistry can dimerize leading to increase in cross-link density or cleave leading to reducing cross-link density. 
For applications where dimensional stability is desired over the lifetime of the material, a hybrid approach where both permanent and dynamic cross-links co-exist in a network is ideal \cite{polym13030396}. However, given that the quality (i.e., molecular weight, backbone structure) and density (i.e., molar ratio) of permanent cross-links correlates with network stiffness and rigidity, the tunability associated with dynamic bond formation or cleavage may be limited. Understanding the dynamic behavior of stimuli-responsive cross-links within the constraints of a permanent network structure can help design materials exposed to diverse external environments or envisioned distinct use-case scenarios, such as anti-fouling coatings.

In addition to constraints imposed by a permanent network structure, when utilizing light as stimuli for responsive chemistry, attenuation can also limit dynamic network modulation, particularly when specimens are thicker and/or larger than thin films \cite{Kanokwijitsilp2021, Yu2026Morphogenetic, Benjamin_2019}. 
As quantified in the Beer-Lambert law, the thickness of a specimen is a significant factor in determining light attenuation \cite{Tian2024UVinducedCS}. 
Furthermore, it has been shown that as cross-link density increases, the light attenuation increases beyond what is predicted by Beer-Lambert. 
Alharbi et al.~ investigated thick negative photoresist SU-8 polymers for their transmission properties and found increases in cross-link density correlated with greater attenuation. 
% indicating reduced light attenuation
\cite{Alharbi2023}.  
To minimize this issue, the mechanisms of photo-reversibility are often studied in dilute systems or thin specimens \cite{Huyck01112007, Kabb, ji}, however this fails to capture the behavior in constrained systems which may be more relevant for emerging applications.
% Incorporating dynamic chemistries into a bulk network changes the network behavior. 
% The response of the polymer gel results from the intricate network formation, and 
%Understanding the dynamic behavior that arises when these chemistries are integrated into non-dilute network systems can help elucidate the properties needed for emerging applications.    

%why coumarin
Coumarin, in particular, has been of growing interest for integrating photo-responsive behavior to polymer networks \cite{https://doi.org/10.1002/pen.27125, liu2022}. Coumarin containing compounds are found in nature, have low toxicity and are used in commercial products such as hand soap \cite{GARRARD20141052}. These qualities makes coumarin an attractive chemistry to investigate for soft materials employed in healthcare and environmental applications. 
%including anti-fouling coatings that may be applied in healthcare settings or marine environments. 
Coumarin functionalities undergo reversible [2+2] cycloaddition, i.e. \textit{dimerization}, when irradiated with 365 nm UV light and \textit{cleavage} when irradiated with 254 nm UV light \cite{Kabb, Wagner, vijay2022}. Our prior work explored this mechanism in a hybrid poly(ethylene glycol) network system where both covalent (i.e.~ permanent) and coumarin-based (i.e.~ dynamic) cross-links were present; specifically investigating the influence on swelling behavior and associated instabilities\cite{coumarin}. 
% Specifically, we investigated how cross-linker  content impacted morphology during swelling, density, and swelling behavior. 
% The dynamics of coumarin cleavage and dimerization impact key gel properties. 
We found irradiation with 365 nm light, which promotes coumarin dimerization, increased the network modulus, whereas irradiation with 254 nm light, which promotes coumarin cleavage, had no measurable impact on similar bulk properties. Interestingly, 254 nm irradiation did accelerate network relaxations at the outer surface of the formed material; this was determined via instabilities (i.e. creases) that formed during swelling.
% faster relaxation of the network. 
From these initial results, we hypothesize that a combination of network constraints, as well as non-uniform light attenuation, impacts the dynamics of these photoresponsive events and their impact on bulk vs.~surface behavior.  

The impact of light attenuation is echoed in related works investigating photo-responsive chemistries. As an example, Colanges et al. investigated the spatiotemporal evolution of the cinnamic moiety in polybutadiene rubber using thiol-ene click chemistry \cite{COLANGES2025113655}. Using Raman spectroscopy and atomic force microscopy, the authors confirmed gradients in cross-link density through the millimeter-scale samples during UV irradiation; eventually the gradients decrease with longer irradiation periods. Furthermore, they show that the intensity  of UV light decreases through the depth of samples resulting in lower efficiency of the photo-dimerization process. 
% The decrease in light attenuation is confirmed by our prior work confirmed the delay of dimerization in the dual-cross-linked system. 
We hypothesize that similar limits exist in our hybrid, coumarin-based networks, however the kinetics of coumarin dimerization and cleavage events within the network need further investigation.

%final paragraph: "road-map" of paper
Here, we show how network mechanics can be manipulated in a hybrid poly(ethylene glycol) (PEG)-based network where both permanent cross-links based in poly(ethylene glycol) diacrylate (PEGDA) and photo-responsive cross-links, based in coumarin, coexist. 
% To study the behavior and impact of the photo-responsive cross-links when constrained in a bulk polymer network, 
% samples with 0.5 mm, 1 mm and 2 mm thickness were investigated to specifically determine 
The extent, impact, and rate of coumarin dimerization and cleavage as a function of irradiation protocol and sample dimensions were investigated via mechanical characterization (stress-strain analysis), spectroscopy (nuclear magnetic resonance - NMR), and imaging (microscopy).
% spectroscopy based on different UV exposure times (7 min to 48 hours). 
Additionally, samples irradiated for long periods were subjected to swelling in water 
 and the resulting topography during this process 
 %crease images were taken to quantify the heterogeneity arising from coumarin dimerization, 
was analyzed to estimate depth-wise gradients within the  hybrid network. The findings provide insight into spatial and temporal control of photoresponsive chemistry in a dual-cross-linked network and provide guidelines for designing materials for emerging applications including dynamic coatings.

\section{Materials and Methods}

\subsection{Materials}
Resin formulations were prepared following our prior work \cite{coumarin}. In brief, all resins consisted of a comonomer: poly(ethylene glycol) methyl ether methacrylate (PEGMA), a covalent (i.e.~`permanent') cross-linker: poly (ethylene glycol) diacrylate (PEGDA), and a synthesized and photo-responsive (i.e.~`dynamic') cross-linker: 7-(2-acryloylethoxy)-4-methylcoumarin (CoumAc) \cite{Kabb, coumarin}. Additionally, each resin had a small amount of photonitiator, 2,2-dimethoxy-2-phenylacetaphenone (DMPA), incorporated at 0.5 wt\%. All materials were purchased from Sigma-Aldrich except for the dynamic cross-linker 7-(2-acryloylethoxy)-4-methylcoumarin which was synthesized in house (see below).

\begin{figure}[H]
    \centering
    \includegraphics[width =\linewidth, trim={5cm 0cm 0cm 0cm},clip]{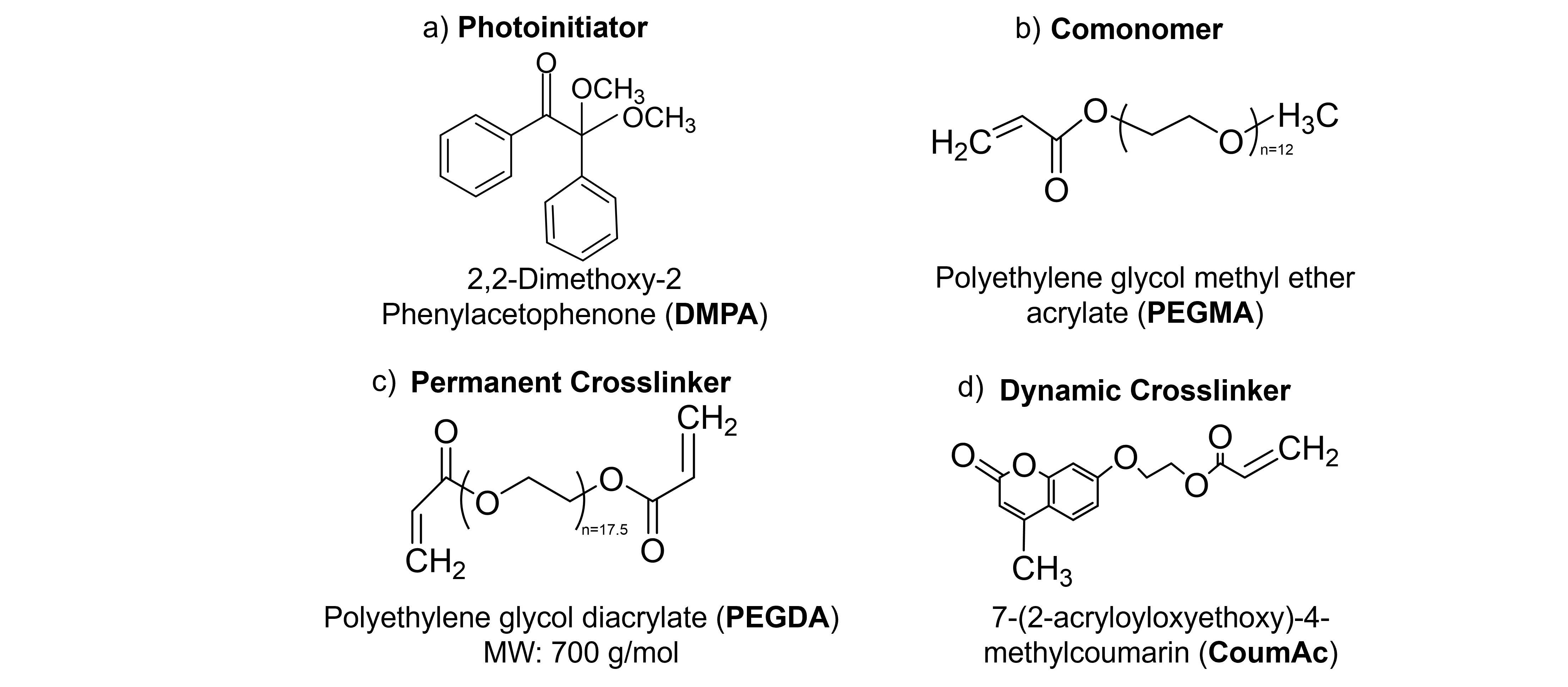}
    \caption{\textbf{Molecular structures of a) DMPA, b) PEGMA, c) PEGDA, and d) CoumAc.}}
    \label{fig:chemical structures}
\end{figure}

\subsection{Methods}
\subsubsection{Synthesis of 7-(2-acryloylethoxy)-4-methylcoumarin (CoumAc)}
The photo-responsive cross-linker employed in this work was synthesized following a two-step procedure that was previously reported \cite{Kabb} and has been employed by our team in prior works \cite{coumarin} (\textbf{Fig. \ref{fig:synthesis}}). In the first step,
4-methyl-umbelliferone (12 g) and potassium carbonate (18.82 g) were suspended in dimethylformamide (120 mL) in a nitrogen environment, then treated with 2-bromoethanol (7.2 mL). 
The mixture was stirred at 90\degree C for 18 hours, cooled, and combined with ice cold DI water to form a pink slurry. The pink/off-white precipitate was vacuum filtered, dried for 2 days, and yielded 7-(2-hydroxyethoxy)-4-methylcoumarin (15 g, 100\%). The structure was confirmed via $^1$H-NMR spectroscopy (\textbf{Fig. \ref{fig:syn_step1}}).
        
In the second step, the 7-(2-hyroxyethoxy)-4-methylcoumarin (15 g) was suspended in chloroform under nitrogen atmosphere, with triethylamine (19.2 mL) and acryloyl chloride (11 mL) added. The reaction was stirred for 1 hour at room temperature before adding additional triethylamine (9.6 mL) and acryloyl chloride (5.5 mL). The reaction mixture was left to stir overnight. The product was washed twice with 2M sodium bicarbonate solution (100 mL x 2), DI water (100 mL x 2), and NaCl brine (100 mL x 2). The solution was dried over sodium sulfate, and gravity filtered. In a clean beaker, Ethanol (500 mL) was added to the filtered solution, which was stirred and evaporated, this was repeated once more. The final product was scrapped once the ethanol was evaporated to get the final product CoumAc (10 g, 54\%). The final product was verified by $^1$H-NMR spectroscopy(\textbf{Fig. \ref{fig:syn_step2}}).

\subsubsection{Preparation of PEG-CoumAc Polymer Networks}
 Resin formulations were prepared to have varied co-monomer fractions (90 - 99 mol \%), as well as differing ratios of permanent:dynamic cross-linkers (1:1 up to 1:9) as described in \textbf{Table \ref{tab:resin formulations}}. All raw materials, including the photoinitiator (DMPA) were weighed following the formulation specifications, added to a glass vial, and magnetically stirred at 60$\celsius$ for $\sim$15 minutes to homogenize CoumAc and DMPA, which are solids, in liquid PEGDA and PEGMA.

\begin{table}[ht]
        \centering
                \caption{\textbf{Gel resin compositions of permanent cross-linker (PEGDA):dynamic cross-link (CoumAc): co-monomer (PEGMA)  and naming scheme}}

        \begin{tabular}{|c|c|c|c|}
        \hline
            Name & PEGDA mol\% & CoumAc mol\% & PEGMA mol\% \\
        \hline
            0.5:0.5:99 & 0.5 & 0.5 & 99\\
        \hline
            0.5:4.5:95 & 0.5 & 4.5 & 95\\
        \hline
            1:1:98 & 1 & 1 & 98\\
        \hline
            1:9:90 & 1 & 9 & 90\\
        \hline
        \end{tabular}
        \label{tab:resin formulations}
    \end{table}
% \subsubsection{Sample curing times}

\begin{figure}[H]
    \centering
    \includegraphics[scale=0.6, angle=0, trim={0cm 0cm 0cm 0cm},clip]{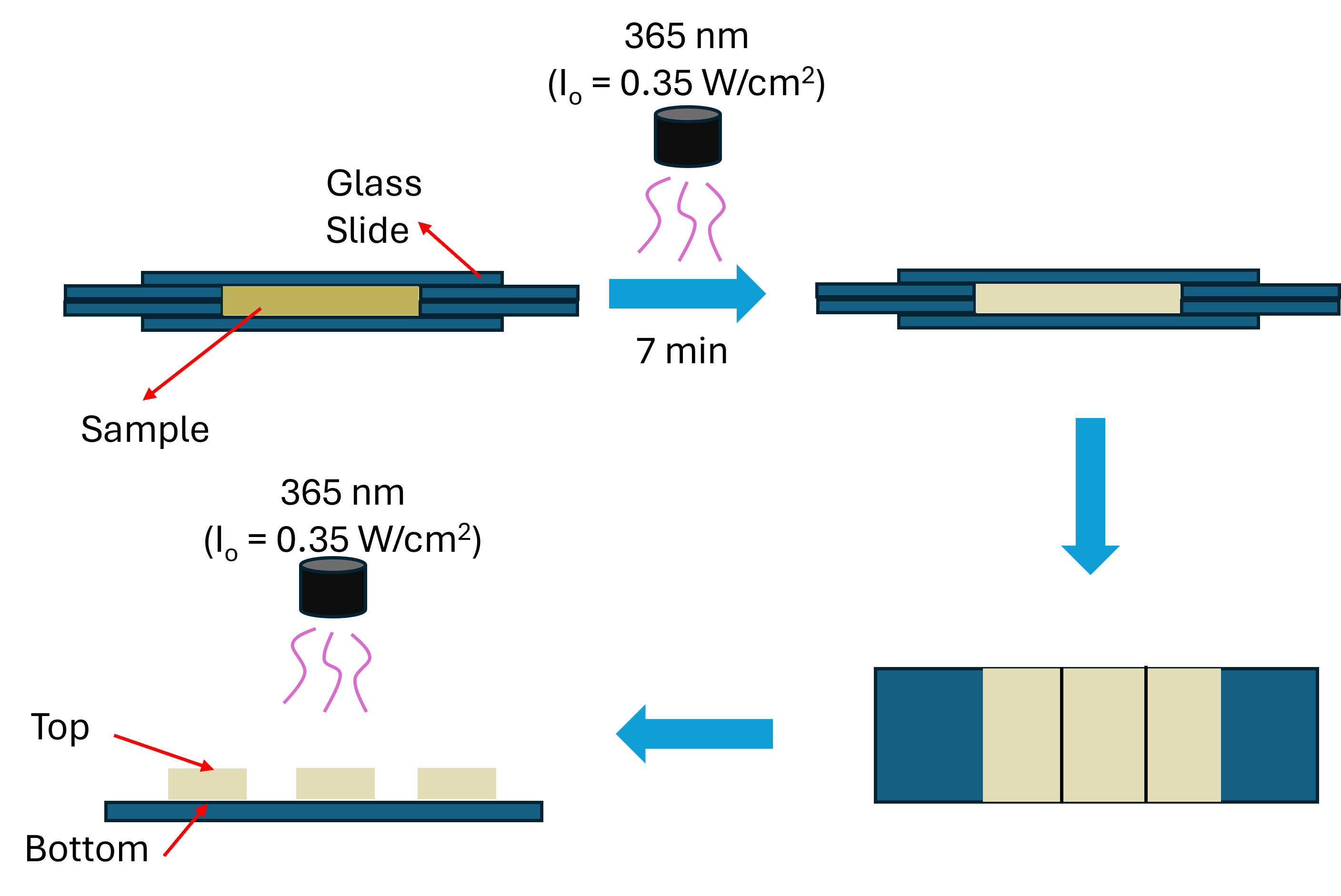}
    \caption{\textbf{Sample preparation for mechanical characterization.} Initially, the resin was inserted into a glass mold (length x width: 30 mm x 25 mm, varied thicknesses) and then cured for 7 minutes ($\lambda$= 365 nm). The cured gel is then removed and cut to 10 mm width prior to additional irradiation at 365 nm.}
    \label{fig:sample_prep}
\end{figure}

To prepare cured gels for mechanical characterization, bar molds with 25 mm x 10 mm (\textit{length} x \textit{width}) dimensions were prepared with varied thicknesses (0.5 mm, 1 mm and 2 mm). Molds were made using glass slides along with Buna-N rubber sheets of different thicknesses. All contacting materials were sprayed with Rain-X for easy removal of the cured samples. After injecting liquid resin formulations into prepared molds, samples were first cured with a 365 nm source (Intelliray 600 with UVA Lamp, $I_{o}$ = 0.35 W / $cm^{2}$) for 7 minutes to ensure complete consumption of the acrylate groups (\textbf{Fig. \ref{fig:FTIR}}). Samples were removed from the mold, cut to 10 mm in width and placed on a new glass slide for further irradiation (\textbf{Fig. \ref{fig:sample_prep}}).  To assess the impact of post-cure irradiation on extent of dimerization of coumarin cross-links, samples were further irradiated at 365 nm (Intelliray 600 with UVA Lamp, $I_{o}$ = 0.35 W/$cm^{2}$) for periods of 4, 8, 12, 16, 20 and 24 hours. The 0.5:4.5:95 and 1:9:90 formulation samples were irradiated at two additional time points (36 and 48 hours) to determine the time needed for maximum (i.e., `plateau') dimerization. 

%DMA samples were then irradiated at 365 nm (Intelliray 600 with UVA Lamp, $I_{o}$ = 0.14 W/$cm^{2}$) for longer time based on the measurement.

Cured samples for contact angle analyses were prepared using custom-made, rectangular rubber molds of the same dimension as samples prepared for mechanical characterization (see above). The molds were prepared using laser (Light Object Ranger 3) engraving and Buna-N rubber sheets with dimensions of 25 mm x 10 mm (\textit{length} x \textit{width}) and the three thicknesses (0.5 mm, 1 mm and 2 mm). The samples were cured on silanized glass slides (see methodology, below) following the same process as \textbf{Fig.~\ref{fig:sample_prep}}. Each slide was used for 1 sample.
%insert table of the samples made

To characterize the efficiency and impact of cleavage of coumarin cross-links, select samples underwent post-cure irradiation with 254 nm light (Stratagene UV Stratalinker 2400, $I_{o}$ = 0.0088 $\frac{W}{cm^2}$). Given the limited penetration depth associated with UV-C irradiation, samples were flipped during this process at five-minute intervals for a total period of 25 minutes, alternating which side faced the lamp. Long irradiation time (5 hour) samples were not flipped given the extended exposure time. %Stress-strain data were collected at each time interval.
%insert table of times for curing?

\subsubsection{Silanization of Glass Substrate}
For certain characterizations (mainly, contact angle analysis), samples were cured on silanized glass slides to ensure robust adhesion to this substrate during curing. For silanization, glass slides were washed with soap and DI water, rinsed with ethanol, then air dried. A solution of 95 vol\% toluene with 5 vol\% silane (3-(trimethoxysilyl) methacrylate) was prepared at room temperature. The cleaned glass slides were submerged in the silane solution for 1 hour. The glass slides were then placed in an oven at $110^{\circ}$ C for 90 minutes, and brought to room temperature prior to use.

\subsubsection{Dynamic Mechanical Analysis}
Dynamic mechanical analysis (DMA) (DMA 850, TA Instruments) was used to perform stress-strain tests on specimens with varying curing protocols at room temperature.  To characterize the stress-strain behavior, strain ramp tests were performed. Samples were set to stretch at 1 $\frac{mm}{min}$ until failure or the sample reached the maximum stretch of the instrument (10 mm). DMA was also employed to measure storage modulus ($E'$) and tan delta ($\tan \delta$) via a temperature sweep from -40 \degree C to 100 \degree C at ramp rate of 3 $\frac{\degree C}{min}$ in tensile mode for samples with approximate dimensions: 25 mm x 10 mm x 2 mm (\textit{l} x \textit{w} x \textit{t}).

%\subsubsection {Methods for calculating Young's Modulus}
    
Young's modulus was calculated based  on the slope of the stress-strain curve at low strains (0-5\%). 
% The curve was fitted linearly to determine the slope, which can be used to calculate Young's modulus. 
A narrower strain range was used (0-1\%) for samples with high CoumAc loading that had been processed with long irradiation times as the region of linear behavior was limited. Similarly, some samples broke prior to reaching 5 \% strain. In these cases, the slope from 0 to 0.5 \% below the failure strain was used to calculate Young's modulus.

\subsubsection{Nuclear Magnetic Resonance (NMR) spectroscopy}
NMR spectroscopy was used to analyze the extent of dimerization of photo-responsive cross-links (i.e. CoumAc). $^{1}$H NMR spectra for 4-methylumbelliferone in acetone-$d_6$ (starting product of the CoumAc synthesis) and synthesized CoumAc in $\text{CDCl}_3$ were collected on Agilent 500 MHz DDR2. Samples of 4-methylumbelliferone and CoumAc were irradiated using ThorLabs Solis LED 365C (0.1 $\frac{W}{cm^2}$) to prevent evaporation of solvent.  Spectra of cured gels in $\ce{D2O}$ were collected on Bruker Avance NEO 500 MHz. The initial dimensions of the cured gel was 50 x 25 x 1 mm (\textit{l} x \textit{w} x \textit{t}); for the NMR collection the samples were cut to fit inside 5 mm (outer diameter) NMR tubes to cover the viewing window. High-Resolution Magic-Angle Spinning (HR-MAS) on cured gels were collected on Bruker Avance NEO 400 MHz. All NMR spectra were collected at room temperature with chemical shifts reported in parts per million (ppm). NMR spectra for 4-methylumbelliferone and cured gels taken in solution can be found in SI (\textbf{Fig. \ref{fig:NMR_4methyl_1} - \ref{fig:NMR_gel_7}})
%\ref{fig:NMR_4methyl_2},
%\ref{fig:NMR_4methyl_3},
%\ref{fig:NMR_4methyl_4},
%\ref{fig:NMR_4methyl_5},
%\ref{fig:NMR_4methyl_6},
%\ref{fig:NMR_gel_full},
%\ref{fig:NMR_gel_1},
%\ref{fig:NMR_gel_2},
%\ref{fig:NMR_gel_3},
%\ref{fig:NMR_gel_4},
%\ref{fig:NMR_gel_5},
%\ref{fig:NMR_gel_6},
%\ref{fig:NMR_gel_7}}). 
Spectra for CoumAc and HR-MAS can be found in results \& discussion and SI (\textbf{Fig. \ref{fig:NMR_coumac_1}-\ref{fig:NMR_hrmas_3}})
%\ref{fig:NMR_coumac_2},
%\ref{fig:NMR_coumac_3},
%\ref{fig:NMR_coumac_4},
%\ref{fig:NMR_coumac_5},
%\ref{fig:NMR_coumac_6},
%\ref{fig:NMR_coumac_7},
%\ref{fig:NMR_basePEG},
%\ref{fig:NMR_focPEG},
%\ref{fig:NMR_hrmas_1},
%\ref{fig:NMR_hrmas_2},
%\ref{fig:NMR_hrmas_3}}).

\subsubsection{Contact Angle Goniometry}
A Krüss goniometer (DSA30) was used to measure the contact angle between air bubbles and cured gels that were placed in a water bath using the captive bubble method. This method is ideal to characterize the wettability of hydrophilic materials that swell in water \cite{BAEK201223}.  Samples (25 mm x 10 mm, with thickness varying 0.5 mm, 1 mm or 2 mm) were placed in a custom 3D printed holder (\textbf{Fig. \ref{fig:set_up}}) which was placed in a transparent vessel containing 500 ml of DI water. DI water used for contact angle measurements was obtained from an in-house source. Contact angle measurements were taken at regular intervals over a 20 minute swelling period that were chosen based on the dynamics of swelling (i.e. the rapid influx of mass at early swelling points that eventually plateaus when reaching equilibrium at later time points). Specifically, during the first five minutes of swelling, measurements were taken every 30 s (starting at the 1 minute time point). After 5 minutes of swelling, measurements were taken at 1-minute intervals until a total of 10 minutes of swelling had passed. After this point, measurements were taken at 5 minute intervals. Image-J contact angle plug-in was used to analyze the angle for each image.

\subsubsection{Imaging of surface features during swelling}
Dry samples (25 mm x 10 mm x 2 mm) were placed in a transparent cylindrical dish atop rubber feet along the length of the sample to minimize substrate adhesion. MilliQ ultra-pure water as solvent was added simultaneously to both gel faces with two Pasteur pipettes until the gel was completely submerged in solvent.
% and no bubbles were apparent underneath the gel. 
Samples were weighed down with a glass pane to prevent movement and minimize curvature to enable focused viewing without constraining swelling. An Olympus IX83 P2ZF microscope on brightfield settings used a Hamamatsu ORCA-Flash4.0 to digitally capture images of the gels ranging from 30 seconds to 30 minutes of swelling.

%\subsubsection{}
%\subsubsection{}
%\subsubsection{}
%\subsubsection{}
%\subsubsection{}

%\newpage
\section{Results and Discussion}

The PEG-based system investigated in this work consist of a dual-cross-linked network containing both poly (ethylene glycol) diacrylate (PEGDA), and 7-(2-acryloylethoxy)-4-methylcoumarin (CoumAc). The PEGDA cross-links, being covalent in nature, provide structural integrity while CoumAc dimers enable reversible modulation of the cross-link density through post-cure light irradiation. CoumAc undergoes reversible [2+2] cycloaddition reaction to form cyclobutane dimers when irradiated with 365 nm UV light. Conversely, irradiating with 254 nm light promotes photocleavage of the dimers (\textbf{Fig. \ref{fig:schematic}}).  
Because light attenuation may significantly affect both network formation and post-cure irradiation behavior of dynamic chemistry, sample thickness is expected to influence the kinetics of CoumAc events and was varied  from 0.5 mm, 1 mm to 2 mm.
By systematically investigating the impact of attenuation at different thicknesses, this work provides insight into the behavior of dynamic photochemistries when simultaneous constraints associated with permanent cross-links exist. This section outlines (i) how CoumAc dimerization impacts bulk stiffness and the confirmation of dimerization via NMR, (ii) assessment of CoumAc cleavage kinetics within the system, and (iii) the influence of dynamically-modulated cross-link density on surface morphology and wettability. The insights provide a foundation for designing smart materials such as tunable coatings via spatiotemporal control of material properties and mechanics.

\subsection{Photodimerization behavior of CoumAc in Bulk Networks}
    In our prior work, we observed that CoumAc dimers take significantly longer to form compared to the conversion of acrylate functionalities via free-radical photopolymerization (including those present on the covalent cross-linker PEGDA) \cite{coumarin}. While acrylate functionalities are fully consumed after a few minutes of ambient photo-polymerization (365 nm, $I_{o}$ = 0.35 W / $cm^{2}$) (\textbf{Fig. \ref{fig:FTIR}}), the kinetics of CoumAc dimer formation remained unresolved and only general observations were made. Specifically, we found that post-cure irradiation with 365 nm light for 1-4 hours corresponded to a bulk stiffness increase; the magnitude of this increase varied based on network composition. 
    %This serves as evidence of CoumAc dimer formation. 
   % However, post-cure irradiation with 254 nm light did not result in any appreciable change in bulk stiffness as measured via Young's Modulus, suggesting limited efficacy of CoumAc cleavage. Interestingly, swelling experiments demonstrated that network relaxations were accelerated with \textit{in-situ} 254 nm light, suggesting at a minimum of surface-active CoumAc cleavage events.
Here, we establish a more precise timescale for the dimerization process in this hybrid network and quantify the impact on bulk properties. 
    %Thus, this work investigates the spatial and temporal evolution of the dynamic cross-linker - CoumAc - and highlights how it can be exploited for advanced material design. 

\subsubsection{NMR spectroscopy analysis of CoumAc dimerization}%NMR spectroscopy for different degree of dimerization} 

\begin{figure}[H]
    \centering
    \includegraphics[width=\linewidth, trim={0cm 0cm 0cm 0cm},clip]{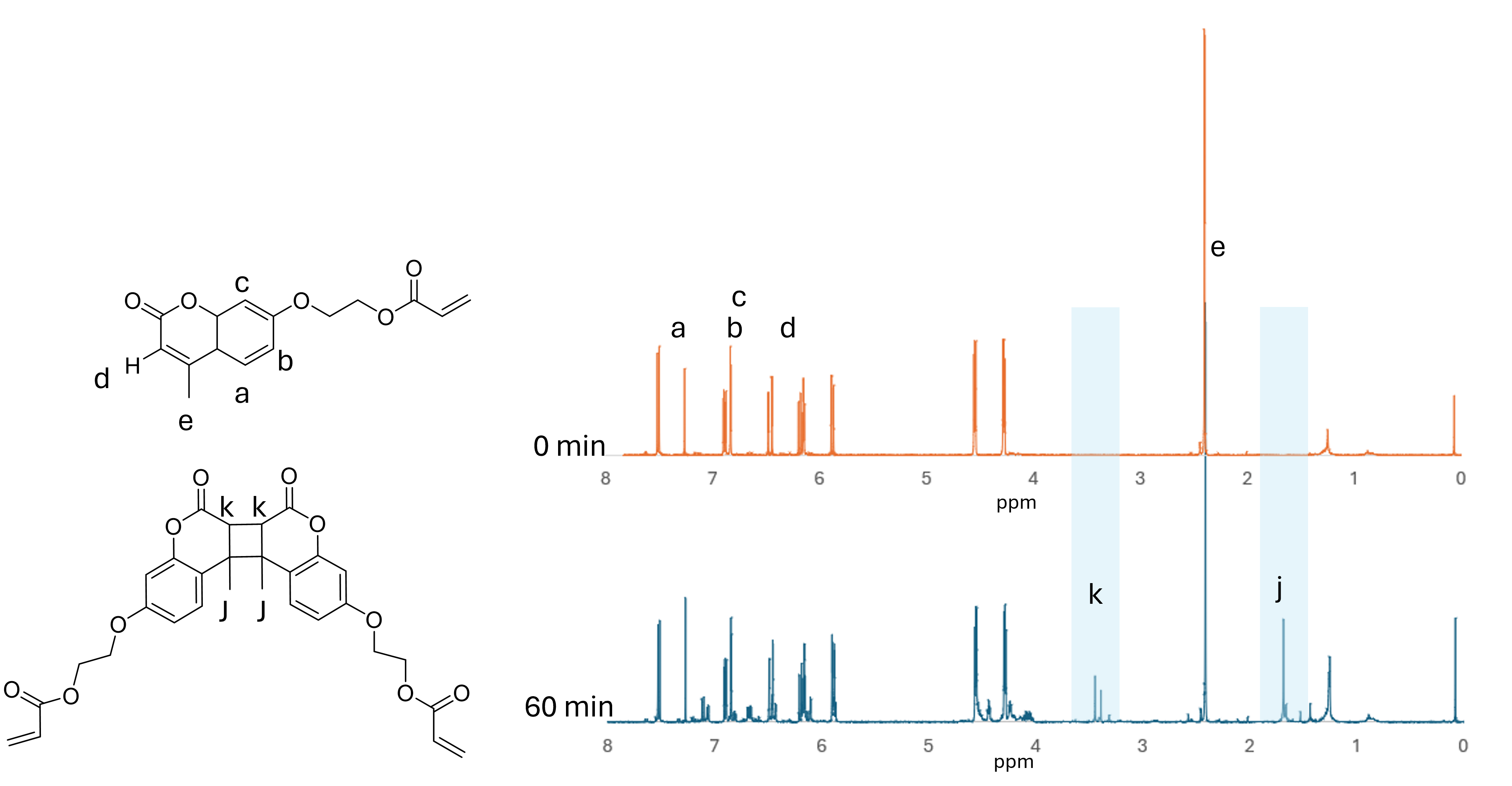}
    \caption{\textbf{$^1H$ NMR spectroscopy of synthesized CoumAc recorded in CDCl$_3$ taken at 0 minute irradiation and 60 min of 365 nm irradiation.} CoumAc undergoes dimerization which is confirmed by the peaks at k ($\delta$ = 3.43) and j ($\delta$ = 1.67). $^1$H NMR (500 MHz, CDCl$_3$) $\delta$ 7.51 (d, 1H, -C\textbf{H}=CH-C=CH),
6.89 (dd, 1H, -CH=C\textbf{H}-C=CH), 6.83 (d, 1H, -CH=CH-C=C\textbf{H}),
6.46 (dd, 1H, O=C-C\textbf{H}=C-CH$_3$), 2.40 (d, 3H, O=C-CH=C-C\textbf{H$_3$}), 3.43 (s, 1H, O=C-C\textbf{H}-C-CH$_3$), 1.67 (d, 3H, O=C-CH-C-C\textbf{H$_3$})}.
    \label{fig:NMR_coum}
\end{figure}

    NMR spectroscopy was used to quantify the extent of dimer formation as a function of irradiation. Starting with synthesized CoumAc in solution prior to cross-linking, NMR spectra in $\text{CDCl}_3$ were collected prior to and after 365 nm irradiation, which should promote dimer formation. The results, shown in \textbf{Fig.~\ref{fig:NMR_coum}} highlight that after 60 minutes of irradiation, some dimerization occurs, as new peaks (labeled k and j) corresponding to the cyclobutane ring are observed. From our analysis, we estimate roughly ~26\% of potential dimers form during this period (\textbf{Table \ref{tab:nmr_conversion_coumac}}). While this does provide insight into how the dimerization process can be observed via NMR spectroscopy, since this analysis is done in solution, it does not capture how dimerization events arise within the constraints of a network polymer.
    
    % We are able to confirm that these dimers do form.  
     
\begin{figure}[H]
    \centering
    \includegraphics[width=\linewidth, trim={0cm 0cm 0cm 0cm},clip]{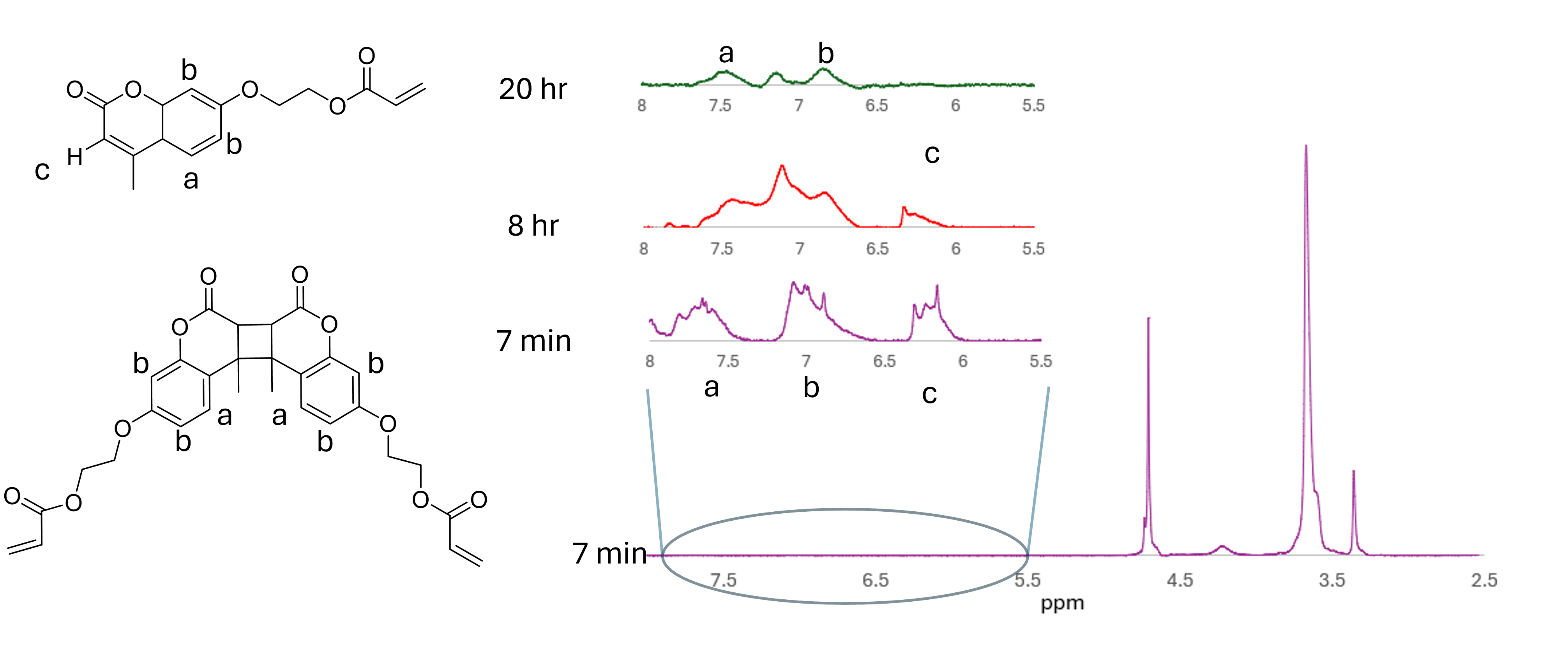}
    \caption{$^1$H NMR (400 MHz, D$_2$O) $\delta$ 8.00--7.40
(-C\textbf{H}=CH-C=CH), 7.20--6.60 (bm, -CH=C\textbf{H}-C=CH),
6.40--5.90 (bm, O=C-C\textbf{H}=C-CH$_3$), 3.843--3.475
(bm, PEG backbone, CH$_2$CH$_2$O).}
    \label{fig:HR_mas}
\end{figure}

    % Given that the formed PEG:CoumAc networks are insoluble in solvent
    To address this gap, HR-MAS spectroscopy is used to track CoumAc dimerization events within a formed network that is insoluble in solvent. For this analysis, samples comprised of the 1:9:90 formulation (PEGDA : CoumAc : PEGMA) with 1 mm thickness were swollen in $\mathrm{D_2O}$ for 24 hours prior to measurement. 
    In the resulting spectra (\textbf{Fig. \ref{fig:HR_mas}}), the peaks at 1.67 and 3.43 ppm that were used to characterize CoumAc dimerization in solution became dwarfed by the PEG acrylate network (see \textbf{Fig. \ref{fig:NMR_basePEG}}  for a reference spectra of a base PEG-network without any coumarin present). Thus, peaks in the 5.5-8 ppm region representing the benzene ring shift as the dimerization occurs were tracked (to see full spectral range see \textbf{Fig. \ref{fig:NMR_hrmas_full}}). 
    %These vibrations are overshadowed by a peak corresponding to the PEG backbone, which comprises a significant fraction of the total network compared to CoumAc groups.
    %Thus, we tracked peaks related to CoumAc dimerization in a ppm region that did not overlap with peaks from the polymer (5.5 to 8 ppm). Here, there is a shift in the benzene ring as the dimers form. 
    When comparing samples that were irradiated for 7 minutes, 8 hours and 20 hours, 
    %(\textbf{Fig.~\ref{fig:HR_mas}}). 
    peaks in this region (labeled as \textit{a}, \textit{b} and \textit{c} - \textbf{Fig.~\ref{fig:HR_mas}}) confirm the dimer formation, notably the systematic reduction of peak \textit{c}.
%Using the PEG backbone peak at $\delta$ = 3.60 ppm as the reference (integral set to 10,000), we integrate the peak c ($\delta$ = 6.23 ppm). The integral of peak c changes from 21.06 to 6.15 at 8 hour and 0 at 20 hour irradiation. 
Given the complete elimination of peak \textit{c} after 20 hours of post-cure irradiation, this analysis indicates that dimerizaton is complete after this time period.
    %The HR-MAS spectra limits the ability to see all the peaks due to the PEG peak dominating the spectra. 

\subsubsection{Mechanical Effect of CoumAc dimerization in the bulk network}

\begin{figure}[H]
    \centering
    \includegraphics[width=0.9\linewidth, trim={0cm 0cm 0cm 0cm},clip]{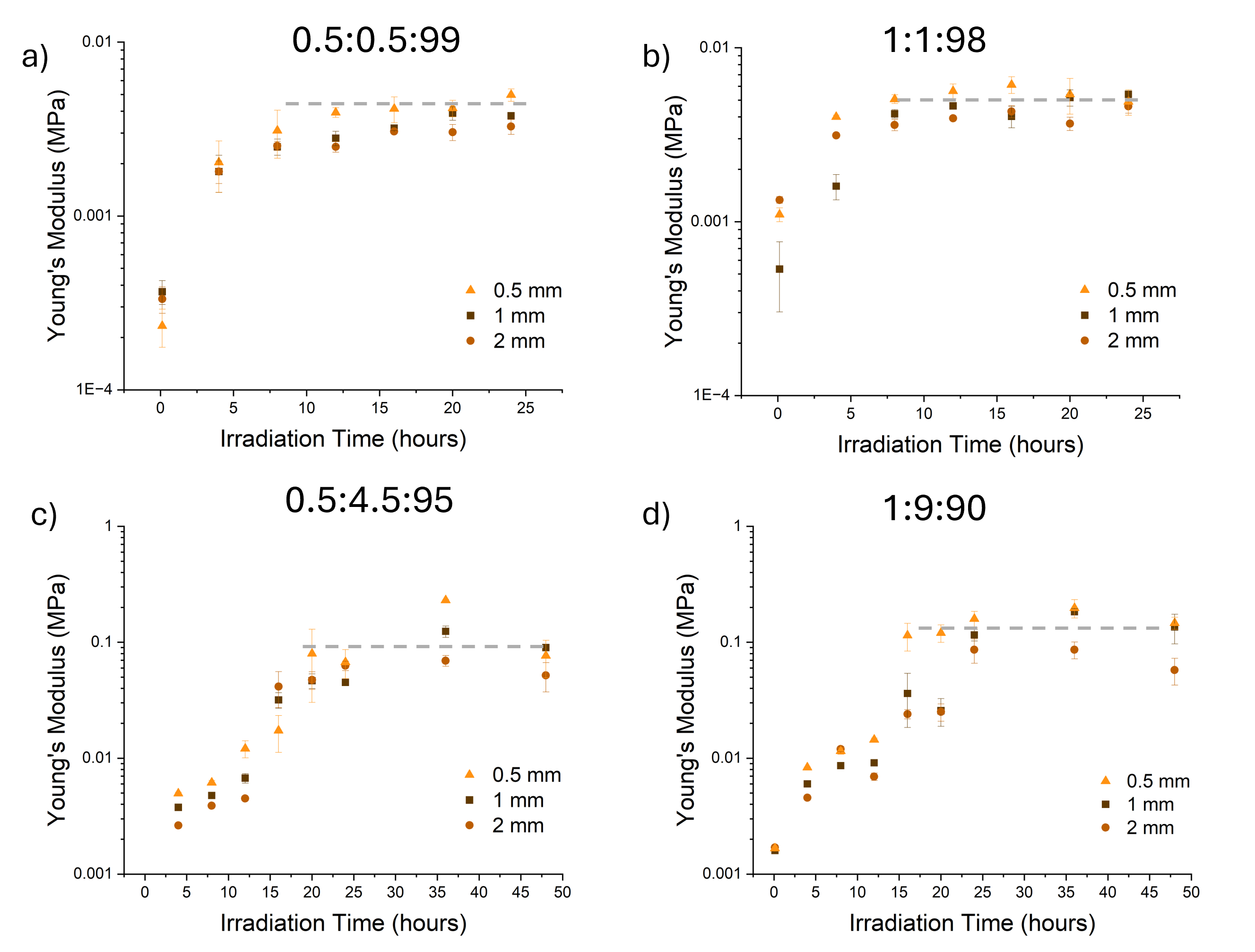}
    \caption{\textbf{Increasing CoumAc content in a network increases the time to reach maximum dimerization.} Young's modulus is used to identify the plateau of dimerization in a) 0.5:0.5:99 b) 1:1:98 c) 0.5:4.5:95 and d) 1:9:90 formulations (mol\%PEGDA, mol\%CoumAc, mol\%PEGMA). Dashed grey line demonstrates the plateau.}
    \label{fig:DMA_YM}
\end{figure}

Given the confirmation of dimerization during post-cure irradiation via NMR spectroscopy, we then evaluate how this correlates with the evolution of bulk mechanical properties. Comparing the Young's Modulus obtained from stress-strain curves of samples with varying post-cure irradiation times, we can determine the time required for maximum dimerization via 365 nm irradiation as a function of resin formulation (i.e.~ overall degree of cross-linking and ratio of permanent to dynamic cross-links) as well as sample thickness. 
    % Fig X shows the time and the Young's modulus for the 4 formulation. 
 \textbf{Fig.~\ref{fig:DMA_YM}} summarizes these results and shows that the Young's Modulus  for all samples have a period of rapid increase followed by a plateau which indicates no additional stiffening with further post-cure irradiation. This time-dependent increase in Young's Modulus corresponds to an  increase in stiffness and thus confirms CoumAc dimer formation during post cure-irradiation. Depending on the formulation, the irradiation time needed to reach a maximum dimerization state varies.
    % formulations with higher CoumAc content take significantly longer. 
    Specifically, as the CoumAc content increases (i.e.~ moving from panels A-D), it takes a longer post-cure period to observe a plateau in Young's Modulus. For 0.5:0.5:99 and 1:1:98 formulations, a plateau is noticed after 8 hours of curing. Whereas, for 0.5:4.5:95 and 1:9:90, it takes about 20-24 hours to see a plateau. 
    % As demonstrated by the NMR spectroscopy, the maximum dimerization has occurred which aligns with the DMA data. 
    This corresponds with the NMR data, particularly for the 1:9:90 formulation (\textbf{Fig.~\ref{fig:HR_mas}}). This provides an estimate of the timescale needed to achieve maximum dimerization, and highlights how the major factor impacting this timescale is the CoumAc content. 
     
     The Young's modulus for each formulation did not vary significantly based on thickness.  This indicates that crosslinking via 365 nm irradiation occurs throughout the bulk of the material, as the Young's modulus (an intrinsic property) when dimerization is complete is not significantly altered based on sample dimensions. Interestingly, some qualitative observations were made related to the stress-strain behavior at intermediate times. Specifically, at shorter post-cure irradiation on the order of hours, samples with low CoumAc content had linear stress-strain curves. By contrast, in 2 mm thick samples with high CoumAc content, non-linear curves indicating more ductile behavior was observed, particularly at long post-cure irradiation times. This observation likely indicates that a gradient in material properties arises. This is confirmed by morphology analysis during swelling (discussed in a later section -  \textbf{Fig.~\ref{fig:wrinkles}}).

\begin{figure}[H]
    \centering
    \includegraphics[scale=0.8, angle=0, trim={0cm 0cm 0cm 0cm},clip]{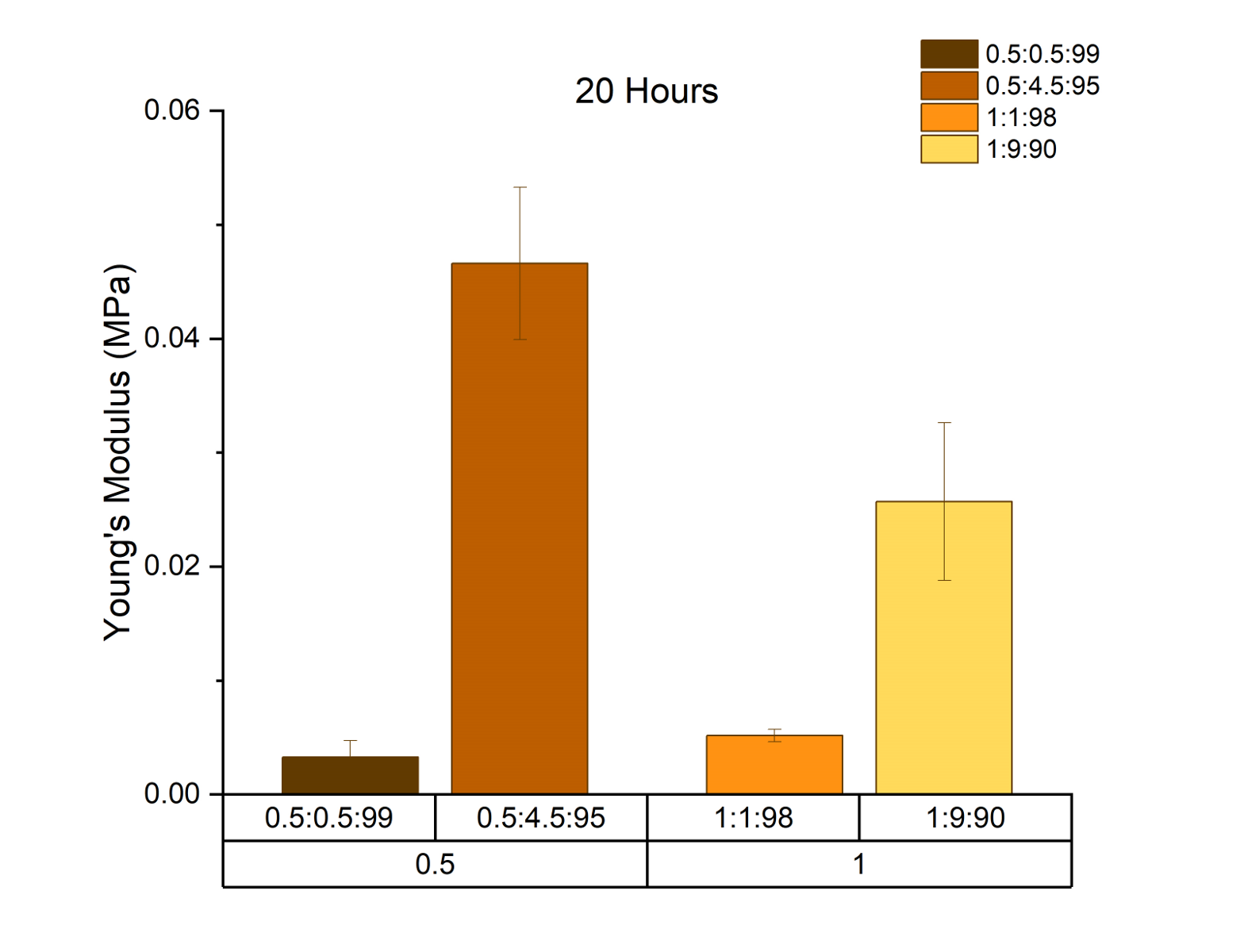}
    \caption{\textbf{Stiffness of 1 mm thick specimens near maximum dimerization via 365 nm UV irradiation.} The Young's Modulus of  four formulations after 20 hours post-cure irradiation at 365 nm is displayed. This comparison highlights that stiffness, as measured via Young's Modulus, is influenced by the degree of network constraints (i.e. permanent cross-links) which limit CoumAc dimerization efficiency.}
    \label{fig:YM_cpm}
\end{figure}

  It should be noted that all samples in \textbf{Fig.~\ref{fig:DMA_YM}} were initially photopolymerized for 7 min to fully consume acrylate bonds prior to any post-cure irradiation period. Thus, data provided in \textbf{Fig.~\ref{fig:DMA_YM}} demonstrates variations in Young's Modulus due to network modifications associated with the CoumAc dimers. While we observe a plateau in Young's Modulus after sufficiently long periods of irradiation, this maximum dimerization does not  necessarily equate to dimerization of all CoumAc moieties. The network will likely have constraints based on the overall cross-link density and rigidity that ultimately limits the number of dimers formed over time. This can be better visualized by comparing absolute values of the Young's Modulus at sufficiently long irradiation periods as shown in \textbf{Fig.~\ref{fig:YM_cpm}} (note that this data is plotted on a linear scale whereas \textbf{Fig. \ref{fig:DMA_YM}} is logarithmic). Here we observe that an increase in overall cross-linker content (i.e.~ combined content  of PEGDA and CoumAc) does not equate to higher Young's Modulus. For instance, comparing the Young's Modulus after 20 hours post-cure irradiation of the 0.5:4.5:95 and 1:9:90 reveals a modestly higher stiffness in 0.5:4.5:95 sample, which has an overall lower cross-linker content. This can be explained when considering that the 1:9:90 sample has a higher contribution of permanent, covalent cross-links (i.e., 1 mol\% PEGDA). These covalent cross-links create more constraints within the network that limits the efficiency of photo-induced CoumAc dimers. Whereas, in the 0.5:4.5:95 formulation, there is ultimately flexibility within the network for the CoumAc dimers to associate more efficiently and form effective cross-links. Beyond the additional constraints within the network, the 1:9:90 system displays more significant heterogeneity which is discussed via $T_{g}$ and morphology analyses in the following sections, which also impacts this comparison of bulk properties. 
  % This can be better visualized by comparing absolute values of the young's modulus at sufficiently long irradiation periods (\textbf{Fig \ref{fig:YM_cpm}}).
  %It is important to note that the y-axis scale is linear in \textbf{Fig.~\ref{fig:YM_cpm}} unlike \textbf{Fig.~\ref{fig:DMA_YM}}. 

  %The linear comparison demonstrates a wider gap between the results.  % 

\begin{figure}[H]
    \centering
    \includegraphics[scale=0.8, angle=0, trim={0cm 0cm 0cm 0cm},clip]{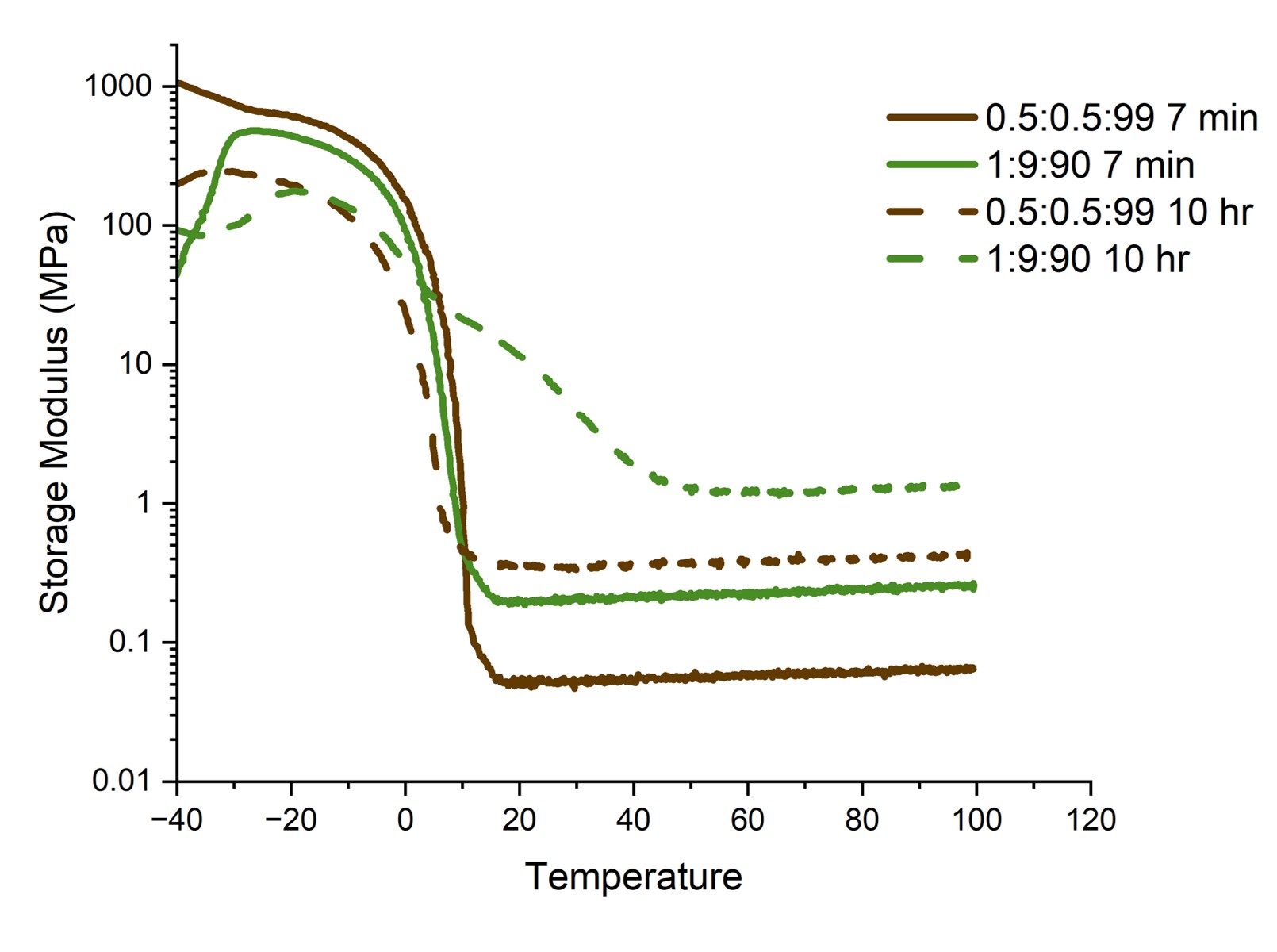}
    \caption{\textbf{Mechanical properties measured via temperature sweep dynamic mechanical analysis as a function of post-cure 365 nm UV irradiation periods.} Storage modulus ($E'$) of 0.5:0.5:99 and 1:9:90 at 7 minutes and 10 hour irradiation.}
    \label{fig:temp_sweep_cpm}
\end{figure}

  From rubber elastic theory, the plateau in storage modulus ($E'$) at temperatures above the glass transition ($T_{g}$) correlates with network cross-link density\cite{TAInstruments2014_RH102}. To confirm that the observed increases in Young's Modulus correspond to increasing crosslink-density, we employed temperature sweep DMA measurements to determine $E'$  of two formulations (0.5:0.5:99 and 1:9:90) after different irradiation periods (\textbf{Fig.~\ref{fig:temp_sweep_cpm}}), which complements our Young's Modulus data; these formulations were chosen for comparison as they have significant differences in the total cross-linker content. To verify that the observed increase in Young's Modulus corresponds to an increase in cross-link density, samples cured with 365 nm irradiation for 7 minutes and with 10 hours additional post-cure irradiation were compared. The 7 minute cure time was chosen as our prior work and FTIR characterization confirms (\textbf{Fig.~\ref{fig:FTIR}}) that this is a sufficient period for complete consumption of  acrylate double bonds within the resin formulations, and 10 hours corresponds to significant variations in Young's Modulus  for both formulations (\textbf{Fig.~\ref{fig:DMA_YM}}). The resulting data (\textbf{Fig.~\ref{fig:temp_sweep_cpm}}) highlights that both formulations see an increase in the plateau modulus (i.e. storage modulus - $E'$ - at high temperatures) after 10 hours of post-cure irradiation. This confirms additional cross-linking arises due to the dimerization of CoumAc. Notably, the 0.5:0.5:99 formulation after 10 hours post-cure irradiation shows a similar plateau modulus ($E'$) as the 1:9:90 sample that was cured for 7 minutes. This makes sense because for the 1:9:90 sample - 7 mins, no significant post-cure irradiation has been applied and thus only the permanent cross-links (PEGDA) have formed, which are included in the network at 1 mol\%. Conversely, for 0.5:0.5:99 10 hour samples, the CoumAc dimers have formed, and thus a total contribution of 1 mol\% cross-links has formed. The absolute values of $E'$ when comparing these two networks are different as the structure of the CoumAc dimers, in particular the smaller size and the cyclobutane ring, creates steric hindrance. 
  % Even with a similar storage modulus, the internal structures are significantly different. 
  This similarity is lost once the 1:9:90 formulation undergoes post-cure irradiation of 10 hours, as a much higher degree of cross-linking occurs. 
  %This is a further indicator that we are able to control the cross-link density not with just the addition of cross-linker but also with irradiation time.
%Interestingly, we also observe that the 1:9:90 sample that is post-cured for 10 hours is more heterogeneous based on the increased breadth of the glass transition ($T_{g}$).

An interesting feature in \textbf{Fig.~\ref{fig:temp_sweep_cpm}} is that the 1:9:90 sample with significant post-cure irradiation has a broad glass transition ($T_{g}$), this is visualized by the lack of a sharp decrease in $E'$ to the plateau modulus. We hypothesize that this correlates with our previous observation that with higher CoumAc content (0.5:4.5:95 and 1:9:90 formulations), a gradient is forming as the bulk mechanical properties are appearing more heterogeneous (\textbf{Fig.~\ref{fig:DMA_YM}}). 
% The gradient significantly impacts the bulk network. 

\subsection{Mechanical Influence of CoumAc dimer cleavage in Bulk Networks}
\begin{figure}[H]
    \centering
    \includegraphics[width=\linewidth, trim={0cm 0cm 0cm 0cm},clip]{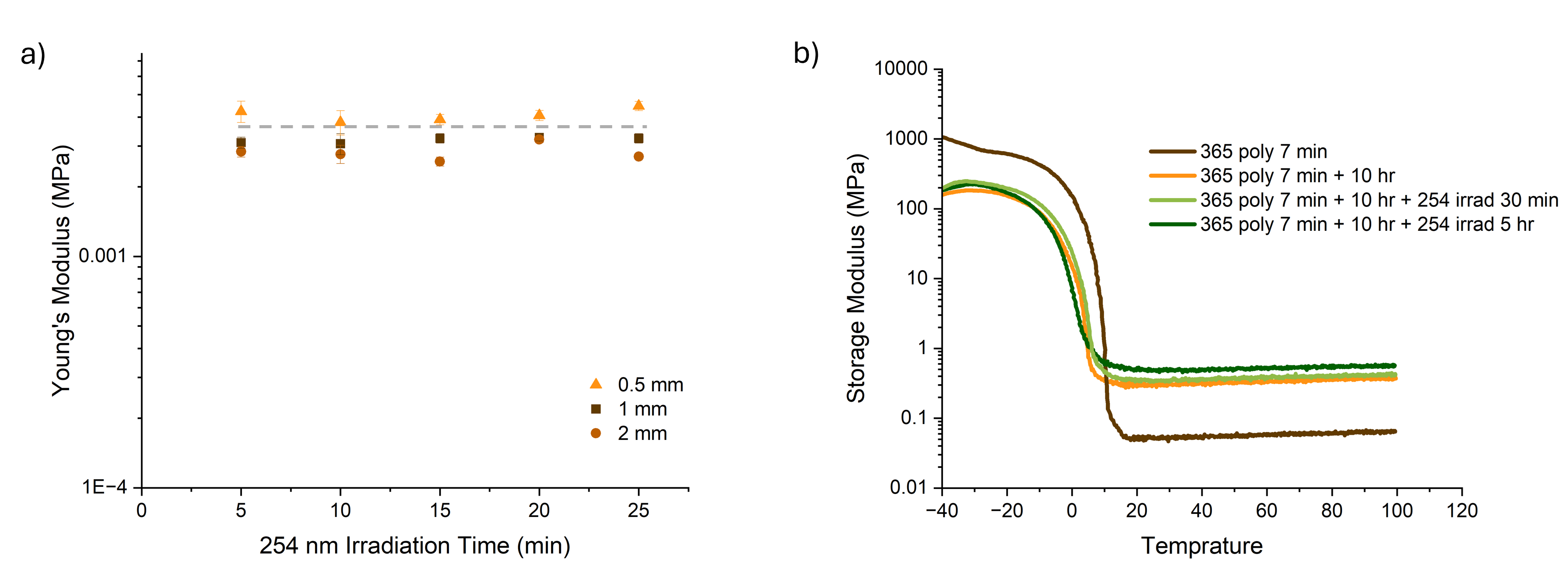}
    \caption{\textbf{0.5:0.5:99 samples cured for 7 minutes at 365 followed by 10 hours of 365 nm to reach max dimerization.} The samples were then irradiated at 254 nm from 5 min to 25 with respective Young's Modulus plotted.}
    \label{fig:254_YM}
\end{figure}

Our prior work presented accelerated network relaxation with 254 nm post cure irradiation of 30 minutes during swelling. To quantify the influence of CoumAc cleavage on mechanics in the bulk network, we again use DMA.
In this analysis, the 0.5:0.5:99 formulation was first irradiated for 10 hours (365 nm) to achieve maximum dimerization following our prior results (\textbf{Fig. \ref{fig:DMA_YM}}) and then subsequently irradiated with 254 nm light ($I_{o}$ = 0.0088 $\frac{W}{cm^2}$). The influence of 254 nm irradiation was investigated for both short (0-30 mins) and long (5 hours) post-cure irradiation periods. With this analysis, we found no measurable change in the Young's Modulus during short periods of 254 nm irradiation (roughly 30 minutes, \textbf{Fig. \ref{fig:254_YM}a}). 
Similarly, temperature sweep data collected after both short (30 mins) and long-term (5 hours) 254 nm irradiation periods indicate no significant change to the plateau modulus ($E'$) or glass transition temperature ($T_{g}$, see \textbf{Fig. \ref{fig:254_YM}b}). 
This indicates limited efficacy of 254 nm irradiation and any associated cleavage events on bulk network properties. 
%The samples were irradiated at two time points to ensure samples were irradiated with 254 nm for sufficient time.

   % \begin{figure}[H]
    %\centering
    %\includegraphics[scale=0.6, angle=0, trim={0cm 0cm 0cm 0cm},clip]{Figures/SM_up.png}
    %\caption{\textbf{Storage Modulus from -40 $^\circ$ C to 100 $^\circ$ C.} The temperature sweep was collected on samples at 7 minutes, 10 hour irradiation at 365 nm, 10 hour 365 nm irradiation + 30 minutes 254 irradiation, and 10 hour 365 nm irradiation + 5 hour 254 nm irradiation. a) 0.5:0.5:99 formulation, b) 1:9:90 formulation }
    %\label{fig:SM}
%\end{figure}

%The results shown in \textbf{Fig \ref{fig:254_YM}b} indicate similar behavior as the Young's Modulus data. When comparing the storage modulus at the plateau, 
One significant factor influencing these results is that the intensity is different between the 365 nm ($I_{o}$ = 0.35 W / $cm^{2}$) and 254 nm ($I_{o}$ = 0.0088 $\frac{W}{cm^2}$) irradiation sources. However, even at the longer 254 nm irradiation (5 hour) periods we see limited bulk relaxations; with similar irradiation periods of 365 nm light an order of magnitude increase in stiffness was observed (\textbf{Fig. \ref{fig:DMA_YM}a}). %This was confirmed with temperature sweep data as well. 
This can be explained by considering how 254 nm light has limited penetration depth due to its shorter wavelength, thus dimer cleavage is limited beyond the surface of the sample, making reversibility of bulk properties such as stiffness in our system limited. NMR spectroscopy confirms this finding as no changes were observed in the CoumAc spectra after irradiating with 254 nm (\textbf{Fig. \ref{fig:NMR_gel_7}}).

\subsection{Influence of CoumAc dimerization on surface morphology and wettability}
\begin{figure}[H]
    \centering
    \includegraphics[width=\linewidth, trim={0.4cm 0cm 0cm 0cm},clip]{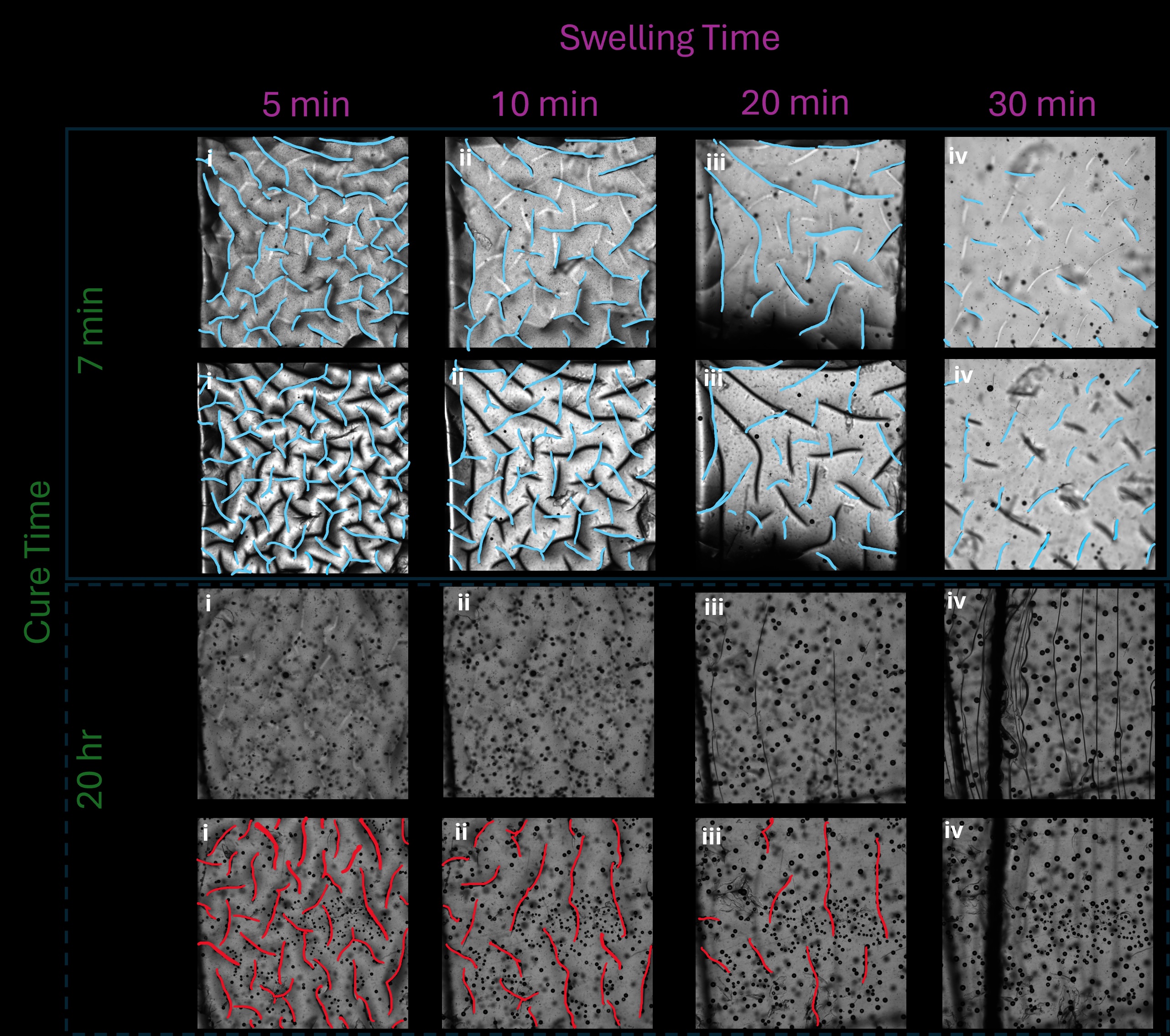}
    \caption{\textbf{Microscopy images taken during swelling reveal a gradient as a result of UV irradiation.} 2 mm thick 1:9:90 samples cured for 7 minutes and 20 hours  were imaged.
    In focus creases are traced in blue (7 min samples) or red (20 hour samples) to highlight the patterns. Creases present on the out-of-focus, opposite face, of the sample show up as dark black lines. 
    (a,b) 7 minute samples shows  wrinkles evolving on the top and bottom surface during swelling. (c, d) 20 hour samples reveal no morphology on the top surface, while the bottom of the sample has wrinkles at earlier swelling times, eventually relaxing within 30 minutes of swelling.
    Original microscope images are included in \textbf{Fig \ref{fig:wrinkles_NT}}. The black dots are air bubbles. }
    \label{fig:wrinkles}
\end{figure}

Knowing that CoumAc dimerization, in particular, impacts the mechanical behavior of these networks, we now investigate how these dynamic cross-links impact solvent transport and associated instabilities and surface properties. Following the skin foundation theory, when polymer networks swell in a compatible solvent, there is a gradient in mechanical properties between the core and the exterior of a sample, resulting in instabilities such as creases and wrinkles \cite{Genzer}. 
 % Gels create surface topography as a result of this instability. 
 Prior work from our team investigated this phenomenon and we noted how transient surface features during swelling arise in  networks with lower cross-link density as the rapid intake of solvent allows such a gradient to form during the swelling process \cite{VanZanten2024}. However, in highly cross-linked networks, surface features are not observed and instead the surface remains smooth during the process of isotropic expansion. Here, to probe if changes in cross-link density from CoumAc dimerization impact this behavior, images of surface morphology during swelling are used 
 % to demonstrate the difference in cross-linking at the top and bottom of the samples.  
 % We want to compare this established behavior within our dynamic system and we see a gradient in z-direction based on the wrinkling that occurs, shown in  
 (\textbf{Fig.~\ref{fig:wrinkles}}). 
 
%internal network constraints impact the swelling behavior of polymer gels in lower cross-linked gels. When the samples swell they form buckles as a result of compressive stresses.

% When the 1:9:90 20 hour post-cure samples are swollen in DI water, the osmotic pressure between the outside and inside of the network creates stress. 
When the 1:9:90 samples (2 mm thickness)
% which correspond to a high CoumAc content, 
are swollen in DI water after a 7 min initial cure, surface features are observed on both the top and bottom of the samples during swelling. Here, the assumption is that limited coumarin dimerization has occurred in this sample as no post-cure irradiation has been applied. The similar morphology on both faces of the sample indicates that the network is uniform through the depth of the sample; the formation of creases correlates with our prior work as the covalent (permanent) cross-links in this network are only at a fraction of 1 mol\%. 
However, after 20 hours post-cure irradiation, the morphology is varied on the different faces of the sample (\textbf{Fig. \ref{fig:wrinkles}c, d}). 
% 20 hour samples were chosen to demonstrate this because with samples cured for 24 hours had a tendency to rupture making the imaging difficult. 
The top side, which was facing the irradiation source does not have any visible morphology during swelling, indicating more significant cross-linking following our prior study; the bottom face forms creases at early swelling times. These distinct morphologies coexisting in a single uniform sample serves as further evidence that there is a gradient in material properties within the depth of the specimen.
%(\textbf{Fig.~\ref{fig:sample_prep}}). 

\begin{equation}
    A = \varepsilon c l
    \label{eq:beer_lambert}
\end{equation}

 Following the Beer-Lambert law (\textbf{Eq.~ \ref{eq:beer_lambert}}) 
 which relates Absorbance (A) of light to molar absorptivity ($\varepsilon$), path length (\textit{l}) and concentration (\textit{c}), 
 we estimate that the 365 nm light used for post cure irradiation transmits through the entire thickness of the samples imaged here (2 mm -\textbf{Fig.~\ref{fig:intensity}}) \cite{LearnChemEAttenuation2025}. However, there is an estimated loss in intensity from 0.35 W / $cm^{2}$ at the top surface to 0.0370 W / $cm^{2}$ at the opposite face. This attenuation impacts the efficiency and extent of CoumAc dimerization events, resulting in a gradient in cross-link density.  The other interesting thing noticed is that after 30 minutes of swelling, persistent defects appear in the top of the sample. Previous work has shown that the samples reach a homogeneous surface as moving towards equilibrium, but this is not the case with this system. These findings highlight that gradient structures can be engineered with irradiation protocols; this is an interesting approach compared to prior reports where such structures are achieved using multi-material systems or complex curing environments \cite{Curley2024}.
%This finding highlights an additional factor that should be considered during sample preparation.

%Effect of UV irradiation on wettability}
Given the significant variations in surface topography that evolves during swelling, the captive bubble method is used to quantify how  dimerization impacts surface wettability as measured via contact angle. Surface morphology and roughness has an established influence on wettability following the Wenzel and Cassie Baxter regimes. Depending on the quality and scale of features, surface roughness influences liquid-solid interactions by either amplifying wetting behavior (Wenzel) or promoting air entrapment between a solvent drop and a surface (Cassie-Baxter). 
Here, the captive bubble method is employed instead of a traditional water contact angle since the samples are hydrophilic in nature and thus swelling of water will confound measurements. 
% Because the gel backbone used here (PEG) is hydrophilic, 
To avoid this issue, the captive bubble technique uses an air bubble which is deposited onto a surface submerged in water
% , is appropriate for measuring surface wettability. With the captive bubble method, samples are immersed in water and air is the probing 
\cite{BAEK201223}. Because air is used as the probing fluid, the relationship between contact angle value and wettability is the inverse of that of a traditional water contact angle measurement: higher measured contact angles correspond to more hydrophilic behavior and vice-versa (low contact angle values correspond to hydrophobic behavior). 

\begin{figure}[H]
    \centering
    \includegraphics[width=\linewidth, trim={0.5cm 0cm 0cm 0cm},clip]{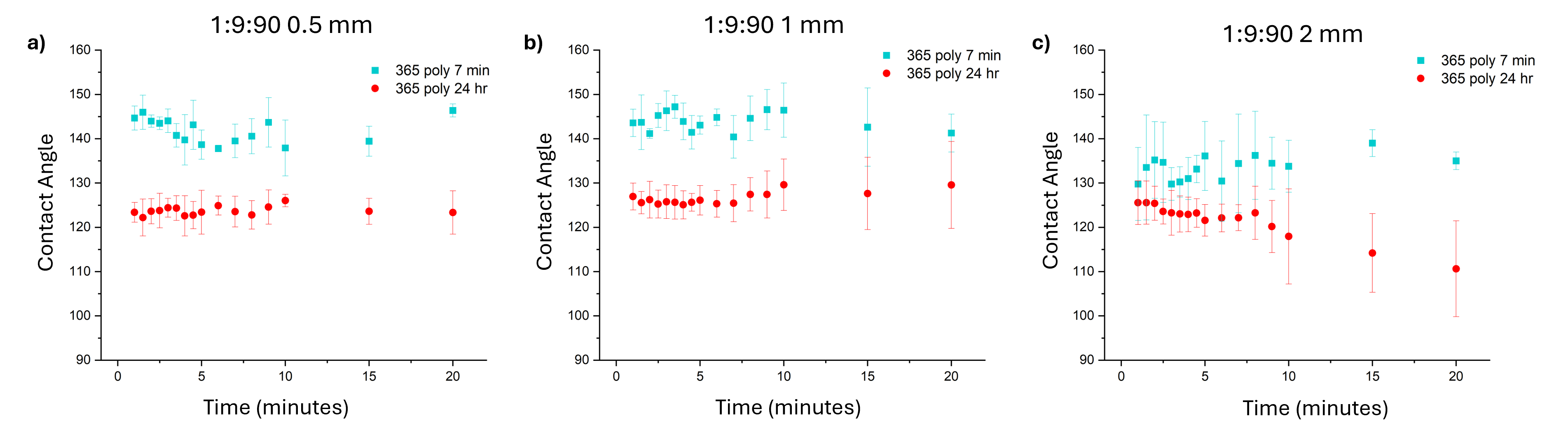}
    \caption{\textbf{1:9:90 7 minute samples  show more hydrophilic behavior compared to 24 hour samples.} The captive bubble method is done underwater with an air bubble as the solvent. The higher contact angle indicates hydrophilicity and low contact angle is hydrophobicity. As the samples swell, the surface wrinkles thus changing the wettability of the surface. (a-c) Regardless of the topography the 7 minute samples are more hydrophilic at all the thicknesses.}
    \label{fig:CA}
\end{figure}

Dimerization of CoumAc impacts the degree of cross-linking within these hybrid networks, and thus  the swelling behavior. As shown in \textbf{Fig \ref{fig:CA}}, this also influences the contact angle which was measured over a 20 minute period of swelling. 
% As the samples swell, the surface features change over time and we monitored the commensurate changes in wettability.  
The 1 mm samples and the 0.5 mm demonstrate similar contact angle ranges (7 min: $140^\circ$-$150^\circ$, 24 hr: $120^\circ$-$130^\circ$) and stability in this measurement as samples swell. Whereas, the 2 mm thick samples demonstrate lower hydrophilicity and more variability in the contact angle during swelling. We conclude that the gradient in network properties that arises is more severe in thicker samples, which results in more significant changes during the swelling process. 

%Impact of UV irradiation based on the thickness of the samples
%The coumarin moiety forms a gradient in constrained and unconstrained samples. This was more evident in samples with higher coumarin concentration and the longer they were cured. %This gradient can be seen by the swelling images with the bottom forming wrinkles while the top staying flat. This was noticed while doing DMA and that's why the samples had to be flipped to get data. The gradient had an impact on the results of the samples. This gradient also creates an edge effect, also evident by the swelling images.

Independent of sample thickness, all 7 minute samples (i.e. samples without any post-cure irradiation) have a higher contact angle with air, which indicates more hydrophilic character and %This indicates more hydrophilicity, since it is using captive bubble it is opposite of sessile drop. 
samples that were treated with post-cure irradiation for 24 hours have a lower contact angle with air. Considering this behavior along with our surface morphology analysis (\textbf{Fig. \ref{fig:wrinkles}}) we conclude that 
the increased hydrophilicity in the 7 minute samples follows the Wenzel regime. Specifically, with increased surface roughness during the swelling process, hydrophilicity is enhanced.  The 24 hour samples, which do not display significant surface morphology during  swelling, have a lower contact angle with air as there is no enhancement of hydrophilic behavior due to roughness. 
%As shown above, \textbf{Fig \ref{fig:wrinkles}} demonstrates the difference in higher cross-linked samples compared to less. Samples irradiated for 7 minutes exhibit surface features for the swelling duration, where the 20 hour irradiated samples show limited or no features at all. This behavior influences the wettability of the gel surface. 
%This can be explained by the amount of water the samples are able to imbibe thus influencing the wettability as a factor of cross-link density. 
%Samples with lower cross-link density will take up more water and demonstrate more hydrophilic behavior. This is critical in understanding how to design material for different applications %like anti-fouling coating 
%by controlling the cross-link density. 
There could be an intermediate state of cross-link density that would demonstrate different surface features (scale or quality); this will be the topic of future investigations.  
%Comparative Young's modulus for mol\% CoumAc

%there is no change in 254 nm irradiation even at longer 254 nm irradiation

%\begin{figure}[H]
 %   \centering
  %  \includegraphics[width=0.7\linewidth]{Figures/Poisson's ratio plot.png}
  %  \caption{}
%    \label{fig:enter-label}
%\end{figure}

    %UV irradiation on samples during swelling. Correlation between cross-link density, surface wrinkling and wettability. 2nd paper

%\newpage
\section{Conclusion}

This work demonstrates how the addition of dynamic, photo-responsive chemistry (coumarin acrylate - CoumAc) influences the properties of a dual-cross-linked poly(ethylene glycol)-based network. The amount of cross-linker, irradiation wavelength and time were varied to investigate how the kinetics and efficiency of CoumAc dimerization and cleavage events were impacted by a surrounding bulk network architecture. 

All samples were prepared via photopolymerization with 365 nm light and a curing period of 7 minutes to fully form the PEG-based acrylate network.
The dimerization process occurs on a different timescale, as additional 365 nm irradiation for 5-20 hours revealed dimerization of the coumarin  via NMR spectroscopy. 
%and significant increase in Young's Modulus is noted. 
%This confirms that the dimerization process occurs on a much different timescale than the free-radical polymerization. 
We found that CoumAc dimerization significantly increases the Young's Modulus; all formulations increased in this measure by 1-2 orders of magnitude during the post-cure irradiation period. However, the time needed to achieve maximum dimerization scales with internal network constraints; when more permanent cross-links are present in the network, this process is slower. In the context of the formulations studied here, an increase from 1 to 9 mol\% of CoumAc in the network formulation corresponded in a shift of 8 to 24 hours needed for maximum dimerization.
%with higher irradiation time alone in each formulations. 
Conversely, cleavage of CoumAc groups within a network via 254 nm irradiation was limited and no significant variations in network stiffness was observed as a result of these events.
%to surface only due to light penetration. This work therefore provides information about how to design materials with dynamic chemistry in a constrained network.

Interestingly, we observed gradients in the extent of dimerization  with higher CoumAc loading (i.e., 9 mol\% as in the 1:9:90 formulation), indicating cross-link density can be manipulated through thickness of the sample. This behavior is confirmed when observing surface morphology during swelling on the upper and lower face of a sample. In samples with extensive post-cure periods, the upper surface (i.e. surface closest to the irradiation source) remains smooth whereas the bottom face develops surface features (i.e., creases) during the swelling process. This confirms that local gradients in cross-link density arise as the flux of water into the network varies within one sample. In the context of material design this is a valuable finding, as a continual gradient in modulus of a soft material can be challenging to engineer without distinct material deposition processes. Our work demonstrates that irradiation can be used as a non-invasive approach for this type of complex design. Future efforts will investigate how these gradient structures can be tailored (i.e., magnitude). 

Using the captive bubble method, we also demonstrated how these variations in morphology during swelling impact key surface properties such as wettability. Samples without significant coumarin dimerization had more hydrophilic character as measured via air bubble contact angles. This is in comparison to samples with significant post-cure irradiation periods and significant dimerization. This correlates with the morphology analysis: with less extensive CoumAc dimerization and lower cross-link density, significant  morphology arises at the sample surface which exacerbates the intrinsic hydrophilic character of the base poly(ethylene glycol) network. Conversely, when dimerization is extensive, particularly at the sample surface, swelling is limited and no significant morphology develops. 
% Furthermore, we confirmed that the cleavage within the network preferentially occurs at the surface. Although the cleavage is restricted to the surface, we are still able to consider this when designing dynamic materials.
%The timescale and depth of tunability indicate that we have greater control over spatiotemporal network formation rather than simply an on/off switching mechanism.

Overall, these findings provide insight as to how photo-responsive chemistries perform within the constraints of a dually-cross-linked network. In addition to identifying how network constraints influence the rate and efficiency of coumarin dimerization events, we have also determined how this platform allows complex gradients in modulus and stiffness of a soft material, which impacts key surface properties such as wettability. This is particularly relevant for soft materials and coating applications where surface character is a critical design parameter. 
%However, the repeatability of the tunability within the network needs further investigation. Our findings here are providing a basis for understanding how tuning cross-link density can impact the surface characterization.
% \newpage
\section{Conflict of Interest}
There are no conflicts of interest to declare.

\section{Acknowledgments}
During this study, Surbhi Punhani-Schillinger was supported by the NSF/DMR (Award 2311697). 
Dr. Priya Pitawala is acknowledged for assistance with laser engraving molds.
Dr. Daniel Holmes and Dr. Li Xie are acknowledged for their assistance and guidance with NMR experiments.

\newpage
\singlespacing
\bibliographystyle{unsrt}
\bibliography{Bibliography}
\newpage
\section*{Supplementary Information}
\setcounter{figure}{0}
\renewcommand{\thefigure}{S\arabic{figure}}
\setcounter{table}{0}
\renewcommand{\thetable}{S\arabic{table}}

    \begin{figure}[H]
    \centering
    \includegraphics[scale=0.8, angle=0, trim={0cm 0cm 0cm 0cm},clip]{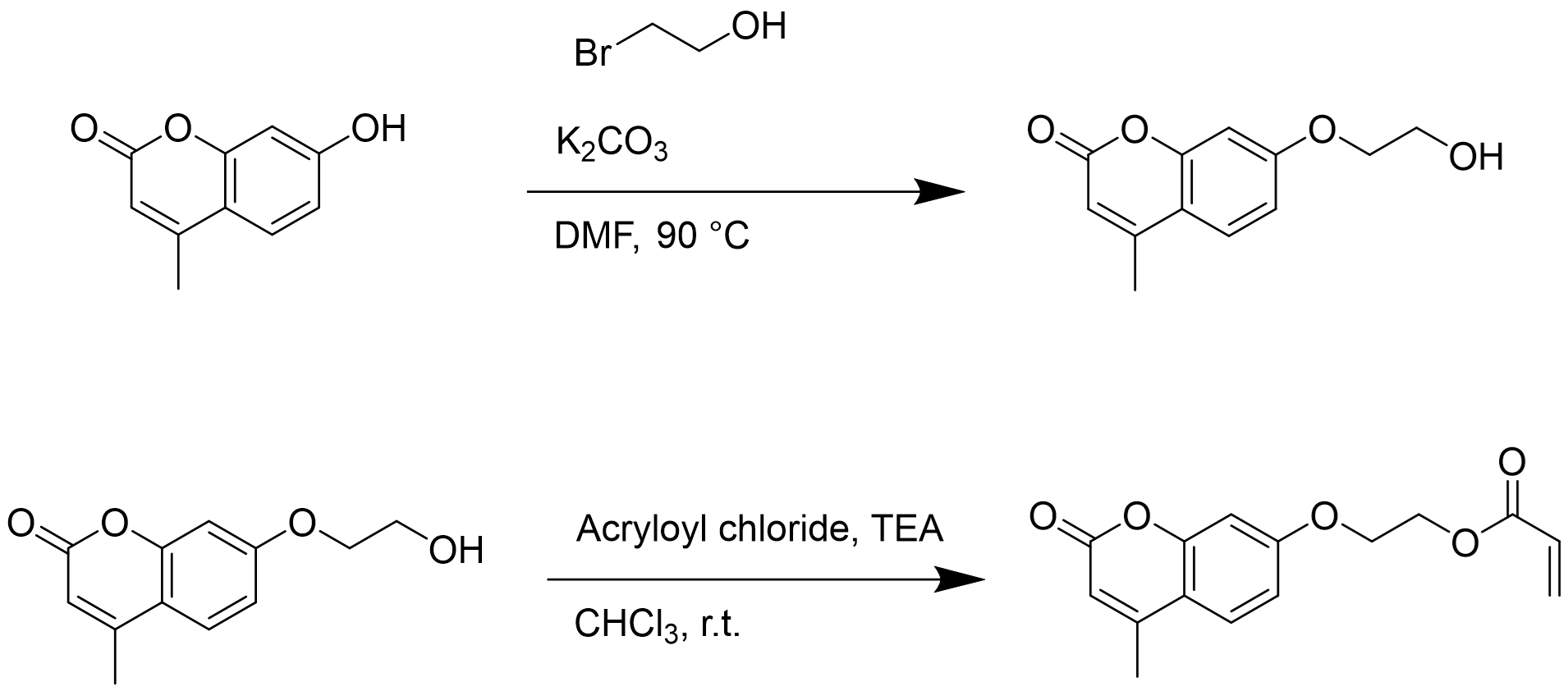}
    \caption{\textbf{Synthesis of CoumAc}}
    \label{fig:synthesis}
\end{figure}

    \begin{figure}[H]
    \centering
    \includegraphics[scale=0.8, angle=0, trim={0.5cm 0cm 0cm 0cm},clip]{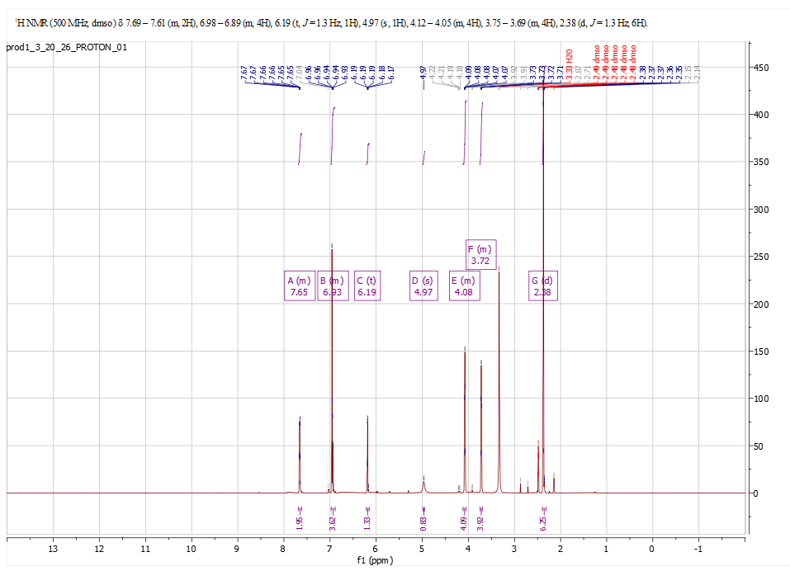}
    \caption{\textbf{$^1H$ NMR spectrum of intermediate product of synthesis in DMSO-d$_6$}}
    \label{fig:syn_step1}
\end{figure}

    \begin{figure}[H]
    \centering
    \includegraphics[scale=0.8, angle=0, trim={0.5cm 0cm 0cm 0cm},clip]{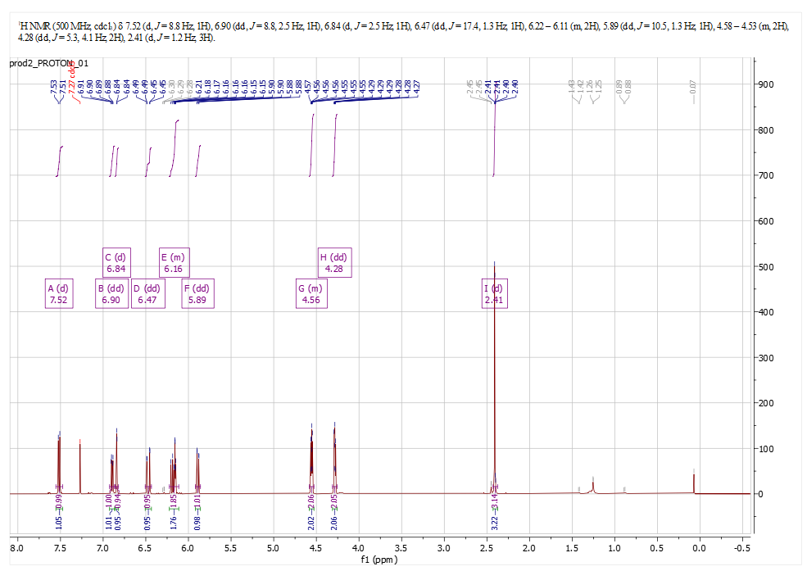}
    \caption{\textbf{$^1H$ NMR spectrum of final product of synthesis in CDCl$_3$}}
    \label{fig:syn_step2}
\end{figure}

    \begin{figure}[H]
    \centering
    \includegraphics[width=0.9\linewidth, trim={0.5cm 0cm 0cm 0cm},clip]{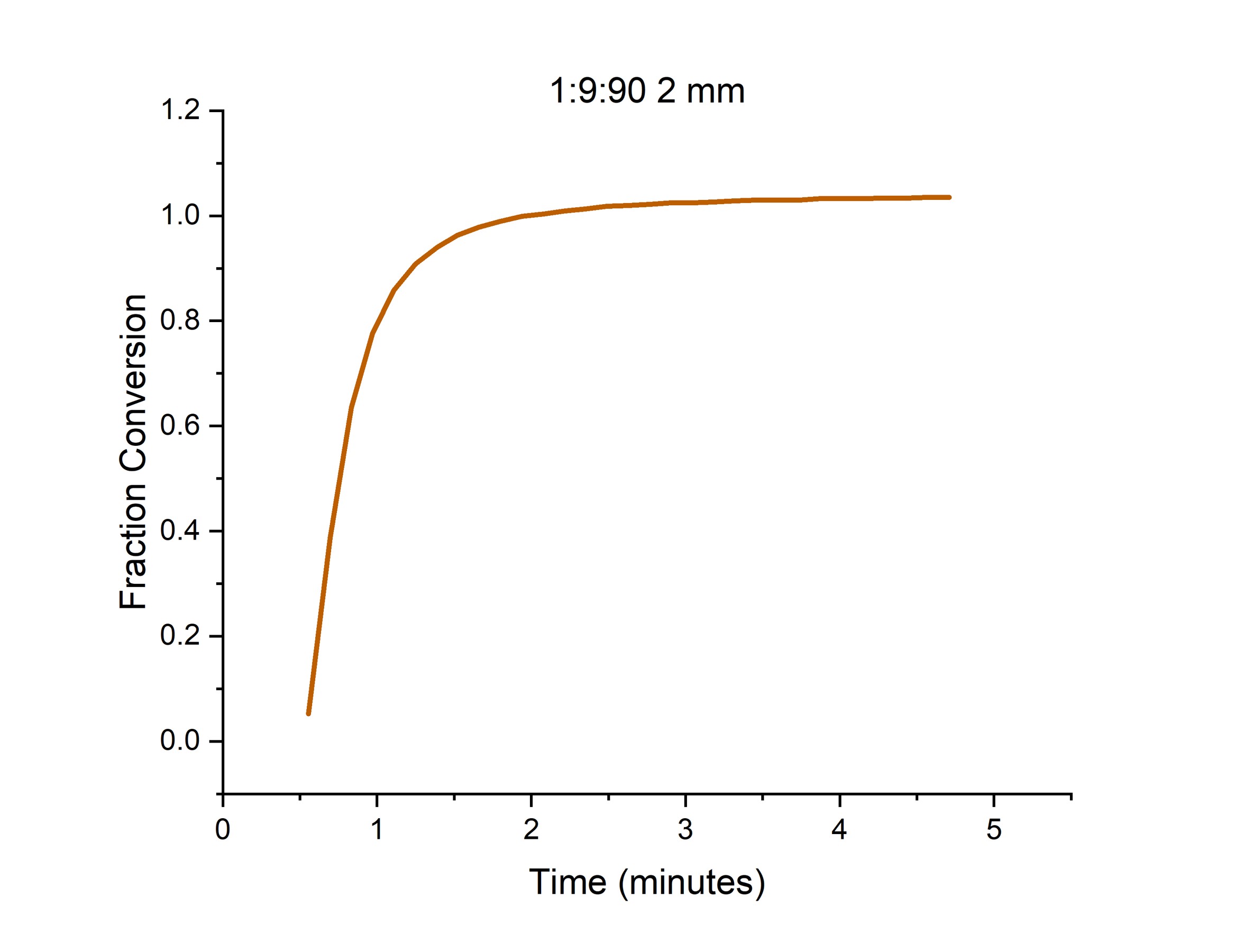}
    \caption{\textbf{FTIR spectrum of 1:9:90 2 mm shows 100\% conversion of acrylates within 2 minutes of 365 nm irradiation.}}
    \label{fig:FTIR}
\end{figure}

%4-methyl
    \begin{figure}[H]
    \centering
    \includegraphics[width=0.9\linewidth, trim={0cm 0cm 0cm 0cm},clip]{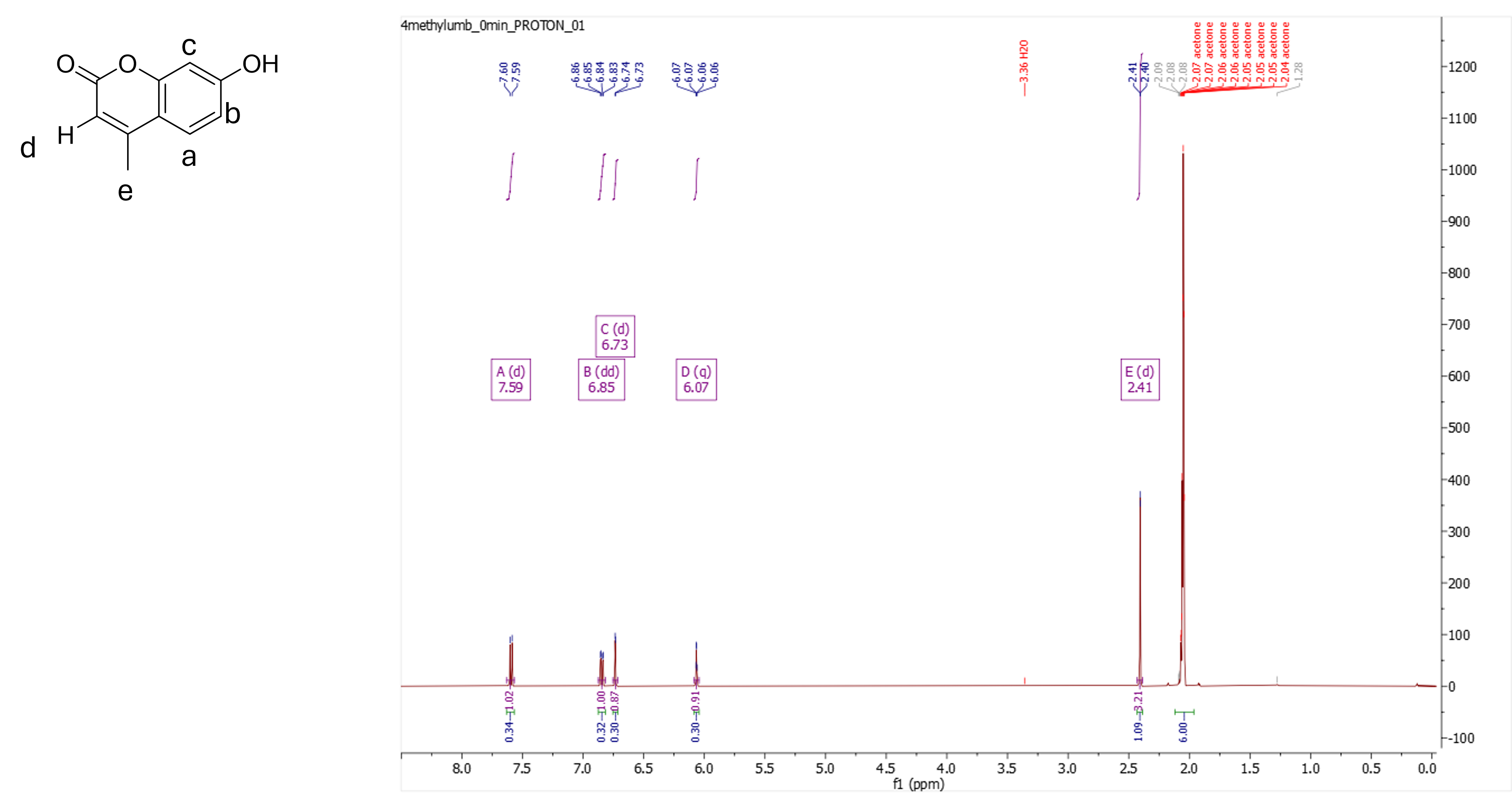}
    \caption{\textbf{{$^1H$ NMR spectrum of 4-methylumbelliferone in acetone-d$_6$ at 0 min irradiation.}} $^1$H NMR (500 MHz, acetone-d$_6$) $\delta$
7.60 (d, 1H, a, =C-C\textbf{H}=CH-C=CH),
6.86 (dd, 1H, b, =C-CH=C\textbf{H}-C=CH),
6.74 (d, 1H, c, =C-CH=CH-C=C\textbf{H}),
6.07 (q, 1H, d, O=C-C\textbf{H}=C-CH$_3$),
2.41 (d, 3H, e, -CH=C-C\textbf{H}$_3$).}
    \label{fig:NMR_4methyl_1}
\end{figure}

    \begin{figure}[H]
    \centering
    \includegraphics[width=0.9\linewidth, trim={0cm 0cm 0cm 0cm},clip]{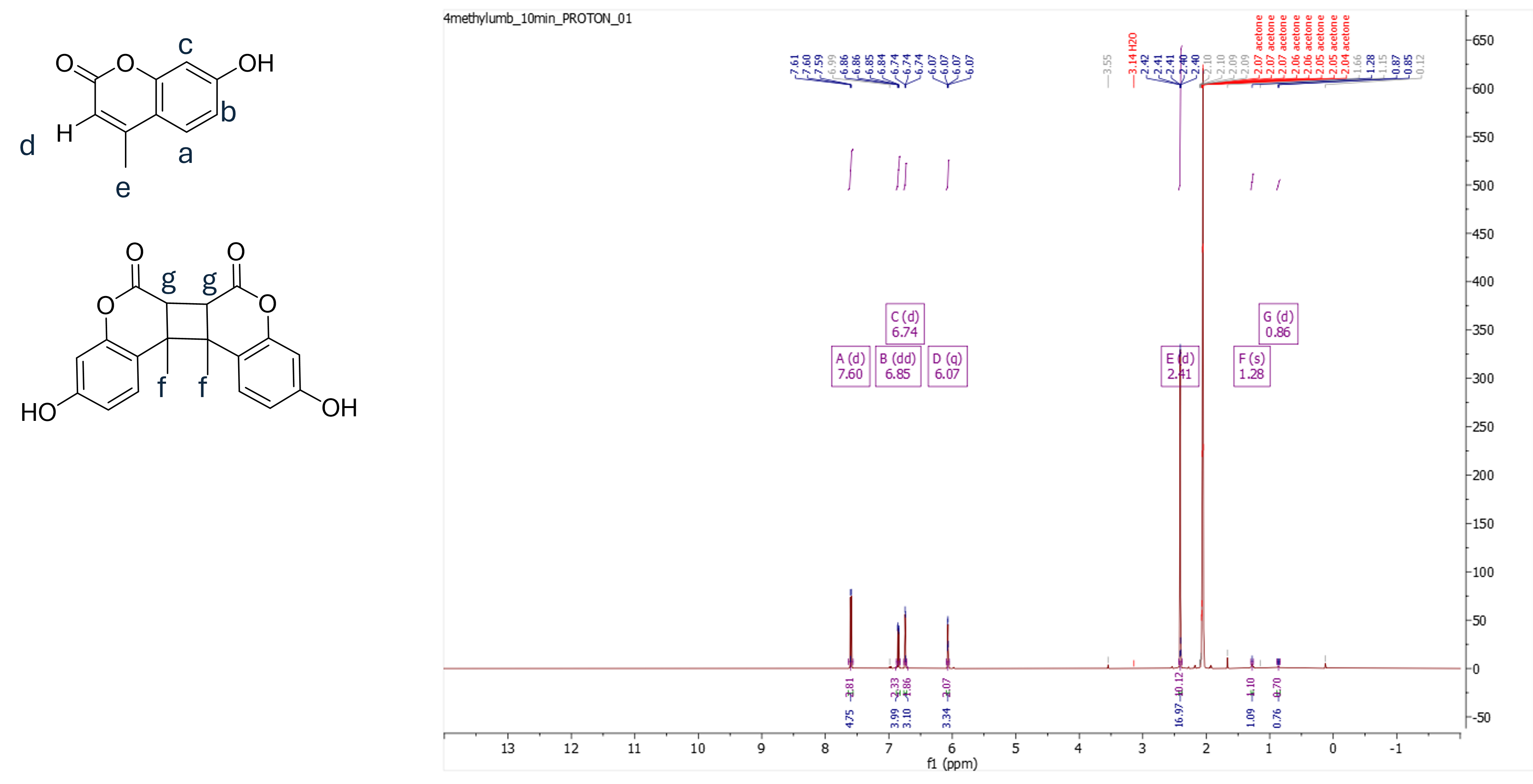}
    \caption{\textbf{{$^1H$ NMR spectrum of 4-methylumbelliferone in acetone-d$_6$ at 10 min irradiation at 365 nm.}} $^1$H NMR (500 MHz, acetone-d$_6$) $\delta$
7.60 (d, 1H, a, =C-C\textbf{H}=CH-C=CH),
6.86 (dd, 1H, b, =C-CH=C\textbf{H}-C=CH),
6.74 (d, 1H, c, =C-CH=CH-C=C\textbf{H}),
6.07 (q, 1H, d, O=C-C\textbf{H}=C-CH$_3$),
2.41 (d, 3H, e, -CH=C-C\textbf{H}$_3$),
1.66 (d, 3H, f, -CH-C-C\textbf{H}$_3$),
3.54 (s, 1H, g, O=C-C\textbf{H}-),
6.97 (d, 1H, h, =C-C\textbf{H}=CH-C=CH),
6.58 (dd, 1H, j, =C-CH=C\textbf{H}-C=C\textbf{H}).}
    \label{fig:NMR_4methyl_2}
\end{figure}

    \begin{figure}[H]
    \centering
    \includegraphics[width=0.9\linewidth, trim={0cm 0cm 0cm 0cm},clip]{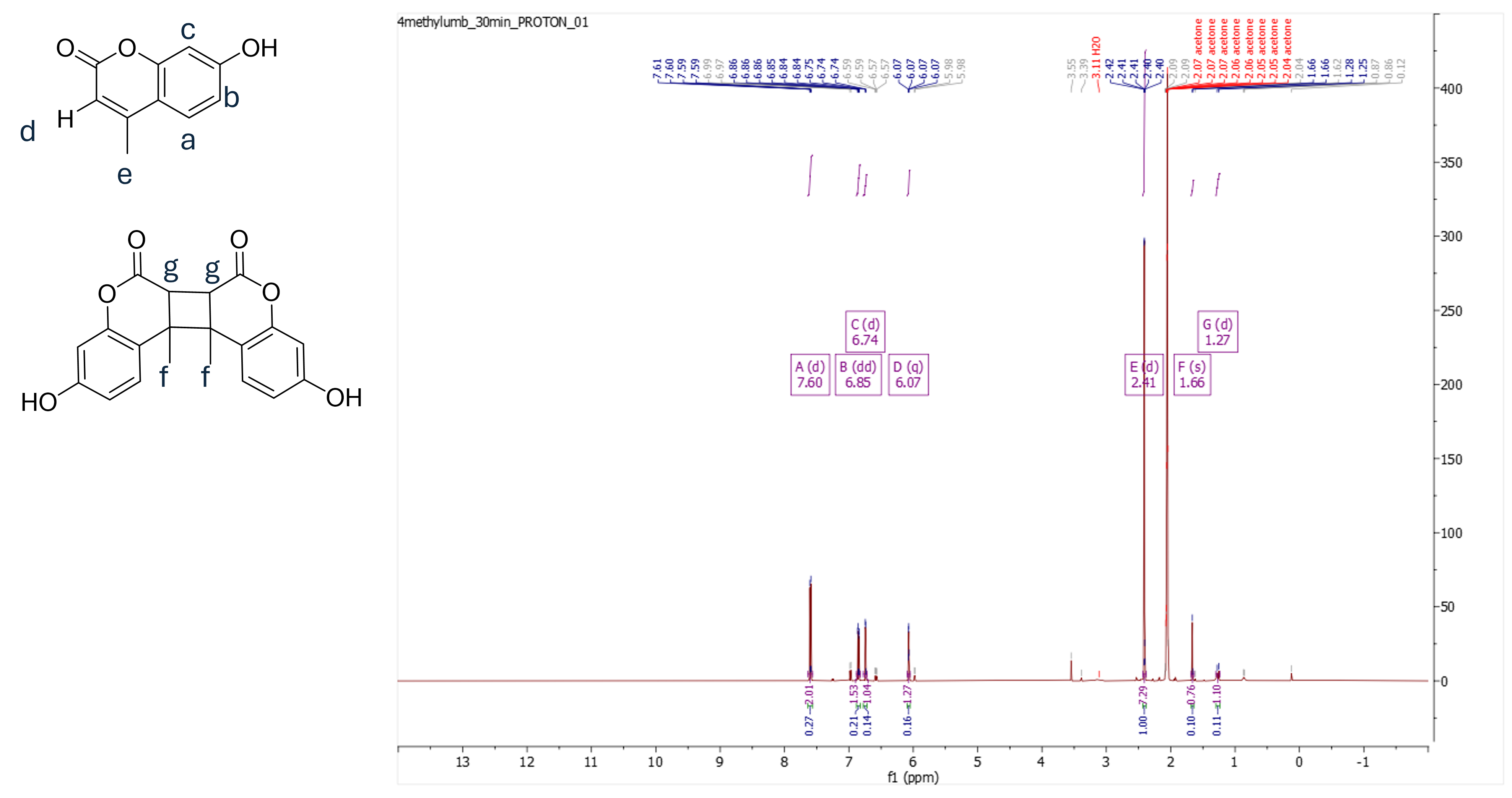}
    \caption{\textbf{{$^1H$ NMR spectrum of 4-methylumbelliferone in Acetone-d$_6$ at 20 min irradiation at 365 nm.}} $^1$H NMR (500 MHz, acetone-d$_6$) $\delta$
7.60 (d, 1H, a, =C-C\textbf{H}=CH-C=CH),
6.86 (dd, 1H, b, =C-CH=C\textbf{H}-C=CH),
6.74 (d, 1H, c, =C-CH=CH-C=C\textbf{H}),
6.07 (q, 1H, d, O=C-C\textbf{H}=C-CH$_3$),
2.41 (d, 3H, e, -CH=C-C\textbf{H}$_3$),
1.66 (d, 3H, f, -CH-C-C\textbf{H}$_3$),
3.54 (s, 1H, g, O=C-C\textbf{H}-),
6.97 (d, 1H, h, =C-C\textbf{H}=CH-C=CH),
6.58 (dd, 1H, j, =C-CH=C\textbf{H}-C=C\textbf{H}).}
    \label{fig:NMR_4methyl_3}
\end{figure}

    \begin{figure}[H]
    \centering
    \includegraphics[width=0.9\linewidth, trim={0cm 0cm 0cm 0cm},clip]{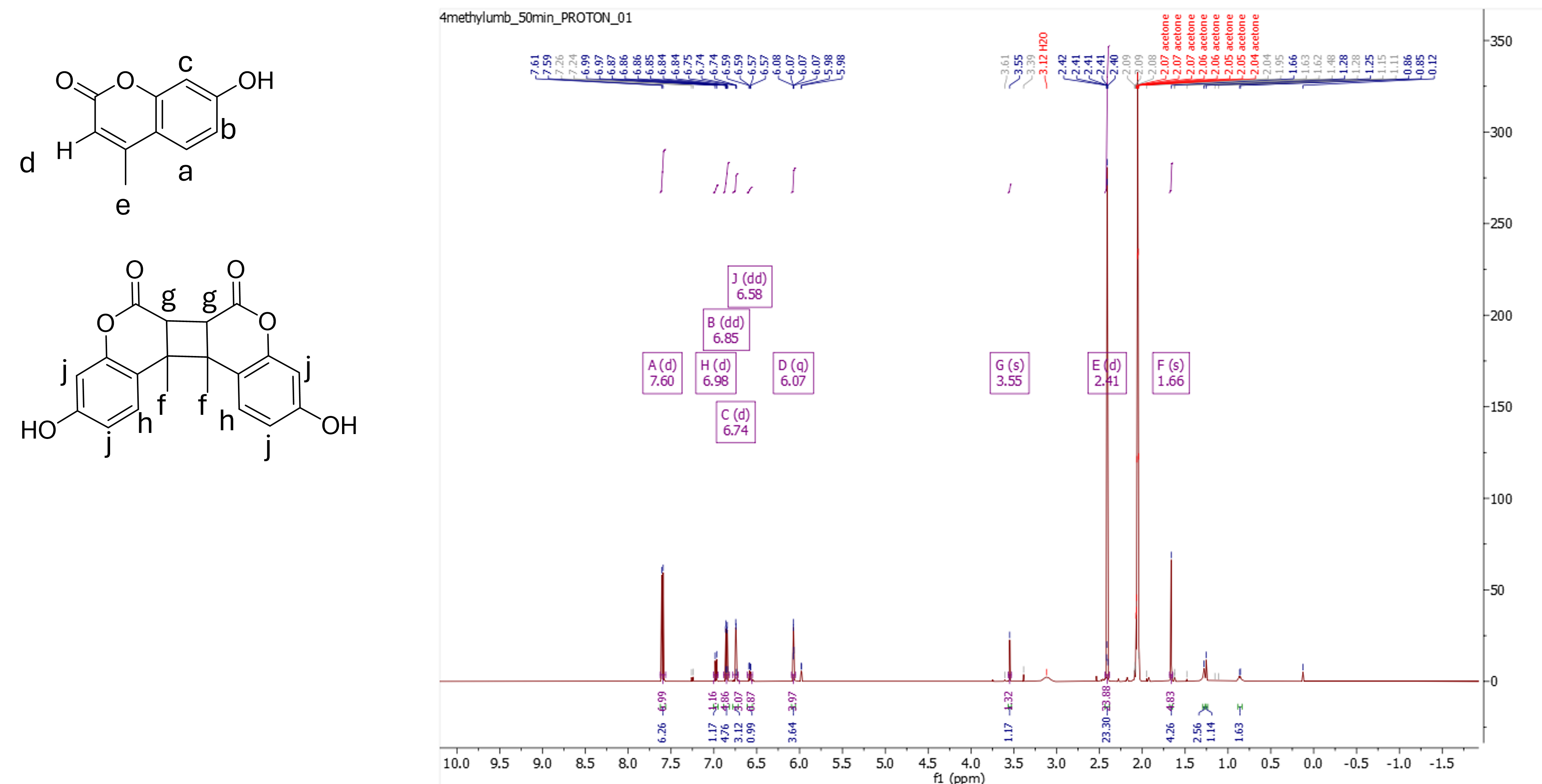}
    \caption{\textbf{{$^1H$ NMR spectrum of 4-methylumbelliferone in Acetone-d$_6$ at 30 min irradiation at 365 nm.}} $^1$H NMR (500 MHz, acetone-d$_6$) $\delta$
7.60 (d, 1H, a, =C-C\textbf{H}=CH-C=CH),
6.86 (dd, 1H, b, =C-CH=C\textbf{H}-C=CH),
6.74 (d, 1H, c, =C-CH=CH-C=C\textbf{H}),
6.07 (q, 1H, d, O=C-C\textbf{H}=C-CH$_3$),
2.41 (d, 3H, e, -CH=C-C\textbf{H}$_3$),
1.66 (d, 3H, f, -CH-C-C\textbf{H}$_3$),
3.54 (s, 1H, g, O=C-C\textbf{H}-),
6.97 (d, 1H, h, =C-C\textbf{H}=CH-C=CH),
6.58 (dd, 1H, j, =C-CH=C\textbf{H}-C=C\textbf{H}).}
    \label{fig:NMR_4methyl_4}
\end{figure}

    \begin{figure}[H]
    \centering
    \includegraphics[width=0.9\linewidth, trim={0cm 0cm 0cm 0cm},clip]{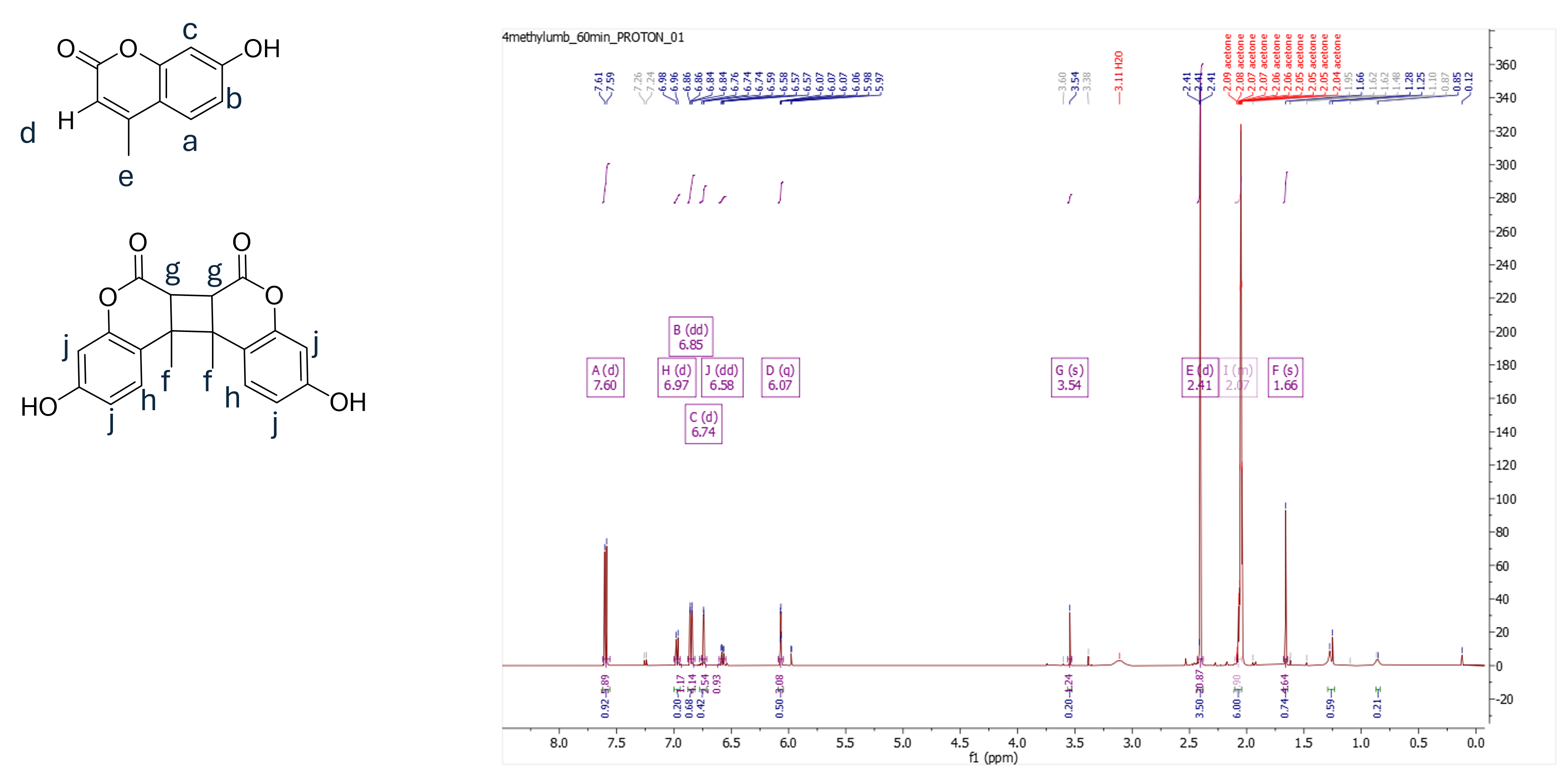}
    \caption{\textbf{{$^1H$ NMR spectrum of 4-methylumbelliferone in Acetone-d$_6$ at 40 min irradiation at 365 nm.}}$^1$H NMR (500 MHz, acetone-d$_6$) $\delta$
7.60 (d, 1H, a, =C-C\textbf{H}=CH-C=CH),
6.86 (dd, 1H, b, =C-CH=C\textbf{H}-C=CH),
6.74 (d, 1H, c, =C-CH=CH-C=C\textbf{H}),
6.07 (q, 1H, d, O=C-C\textbf{H}=C-CH$_3$),
2.41 (d, 3H, e, -CH=C-C\textbf{H}$_3$),
1.66 (d, 3H, f, -CH-C-C\textbf{H}$_3$),
3.54 (s, 1H, g, O=C-C\textbf{H}-),
6.97 (d, 1H, h, =C-C\textbf{H}=CH-C=CH),
6.58 (dd, 1H, j, =C-CH=C\textbf{H}-C=C\textbf{H}).}
    \label{fig:NMR_4methyl_5}
\end{figure}

    \begin{figure}[H]
    \centering
    \includegraphics[width=0.9\linewidth, trim={0cm 0cm 0cm 0cm},clip]{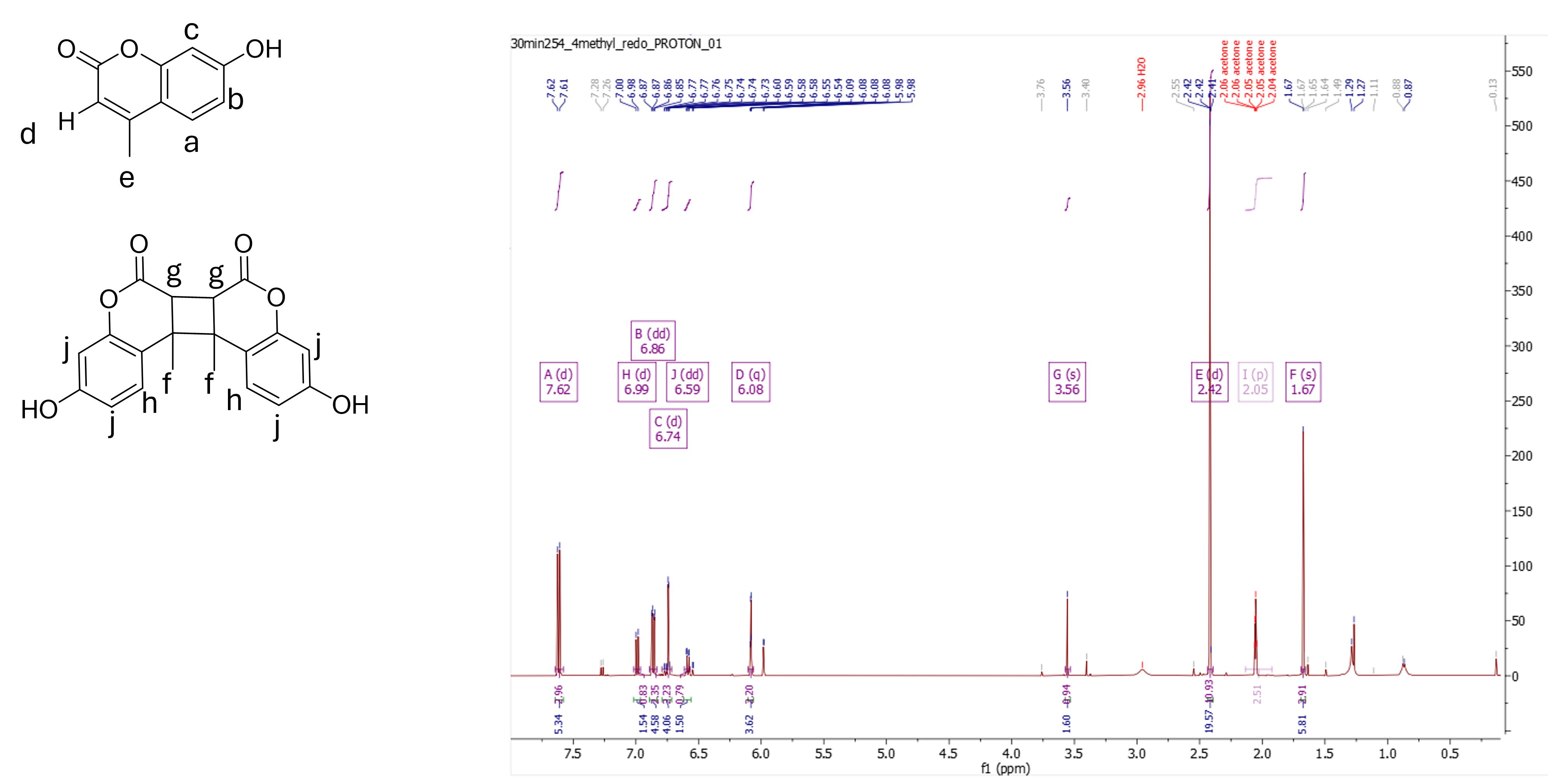}
    \caption{\textbf{{$^1H$ NMR spectrum of 4-methylumbelliferone in Acetone-d$_6$ at 50 min irradiation at 365 nm.}} $^1$H NMR (500 MHz, acetone-d$_6$) $\delta$
7.60 (d, 1H, a, =C-C\textbf{H}=CH-C=CH),
6.86 (dd, 1H, b, =C-CH=C\textbf{H}-C=CH),
6.74 (d, 1H, c, =C-CH=CH-C=C\textbf{H}),
6.07 (q, 1H, d, O=C-C\textbf{H}=C-CH$_3$),
2.41 (d, 3H, e, -CH=C-C\textbf{H}$_3$),
1.66 (d, 3H, f, -CH-C-C\textbf{H}$_3$),
3.54 (s, 1H, g, O=C-C\textbf{H}-),
6.97 (d, 1H, h, =C-C\textbf{H}=CH-C=CH),
6.58 (dd, 1H, j, =C-CH=C\textbf{H}-C=C\textbf{H}).}
    \label{fig:NMR_4methyl_6}
\end{figure}

%Gel
    \begin{figure}[H]
    \centering
    \includegraphics[width=0.9\linewidth, trim={0cm 0cm 0cm 0cm},clip]{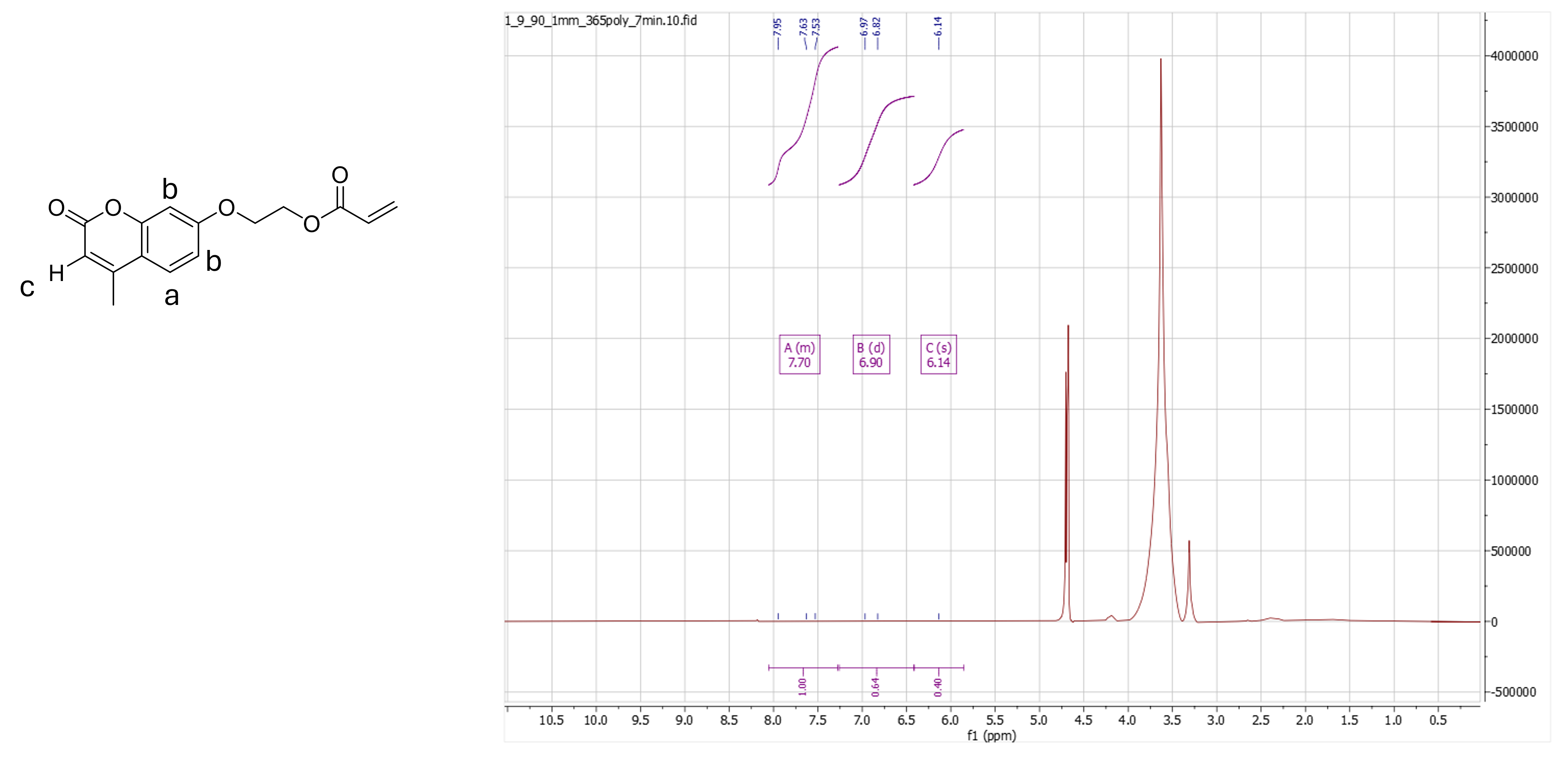}
    \caption{\textbf{{$^1H$ NMR spectrum of 1:9:90 1 mm PEG-CoumAc Gel in D$_2$O at 7 min irradiation at 365 nm.}} The baseline had to be manually set, which arises inconsistencies in the peak ranges.  $^1$H NMR (500 MHz, D$_2$O) $\delta$ 8.00--7.60
(bm, 1H, a, -C\textbf{H}=CH-C=CH), 7.60--6.40 (bm, 1H, b, -CH=C\textbf{H}-C=C\textbf{H}),
6.40--5.90 (bm, 1H, c, O=C-C\textbf{H}=C-CH$_3$).}
    \label{fig:NMR_gel_full}
\end{figure}

    \begin{figure}[H]
    \centering
    \includegraphics[width=0.9\linewidth, trim={0cm 0cm 0cm 0cm},clip]{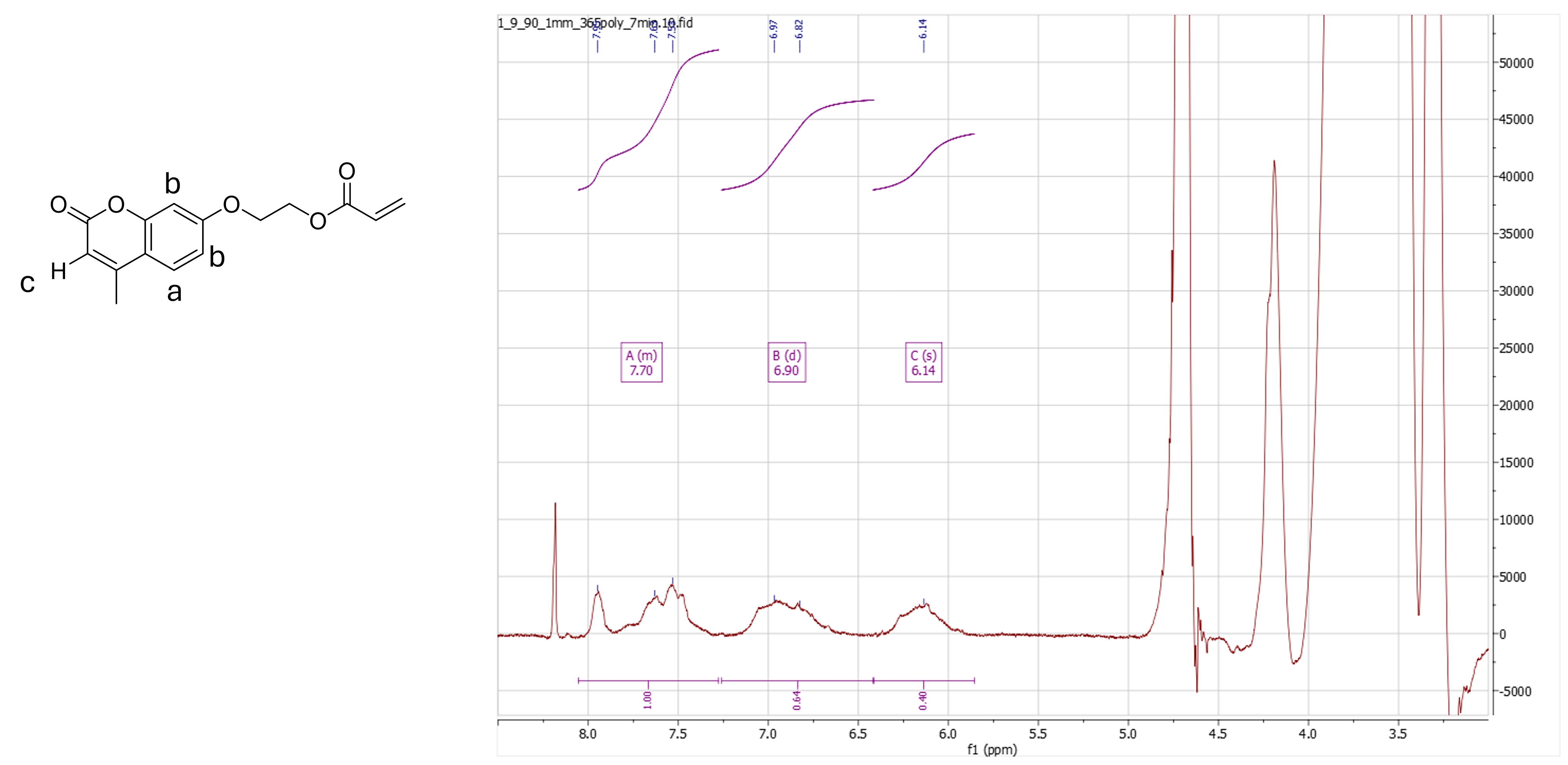}
    \caption{\textbf{{Magnified $^1H$ NMR spectrum of 1:9:90 1 mm PEG-CoumAc Gel in D$_2$O at 7 min irradiation at 365 nm.}} The baseline had to be manually set, which arises inconsistencies in the peak ranges.  $^1$H NMR (500 MHz, D$_2$O) $\delta$ 8.00--7.60
(bm, 1H, a, -C\textbf{H}=CH-C=CH), 7.60--6.40 (bm, 1H, b, -CH=C\textbf{H}-C=C\textbf{H}),
6.40--5.90 (bm, 1H, c, O=C-C\textbf{H}=C-CH$_3$).}
    \label{fig:NMR_gel_1}
\end{figure}

    \begin{figure}[H]
    \centering
    \includegraphics[width=0.9\linewidth, trim={0cm 0cm 0cm 0cm},clip]{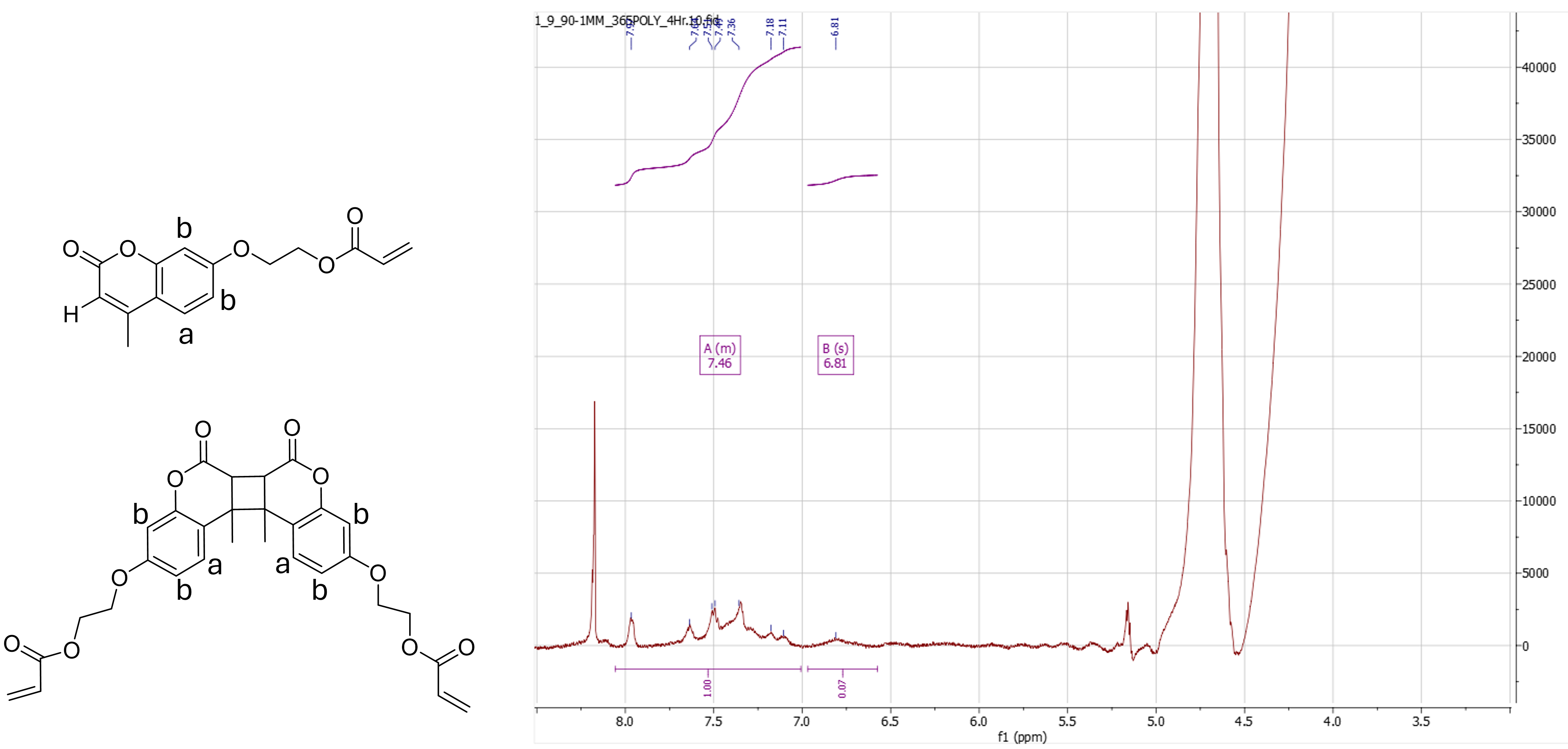}
    \caption{\textbf{{Magnified $^1H$ NMR spectrum of 1:9:90 1 mm PEG-CoumAc Gel in D$_2$O at 4 hours irradiation at 365 nm.}}The baseline had to be manually set, which arises inconsistencies in the peak ranges.  $^1$H NMR (500 MHz, D$_2$O) $\delta$ 8.00--7.00
(bm, 1H, a, -C\textbf{H}=CH-C=CH), 7.00--6.60 (bm, 1H, b, -CH=C\textbf{H}-C=C\textbf{H}).}
    \label{fig:NMR_gel_2}
\end{figure}

    \begin{figure}[H]
    \centering
    \includegraphics[width=0.9\linewidth, trim={0cm 0cm 0cm 0cm},clip]{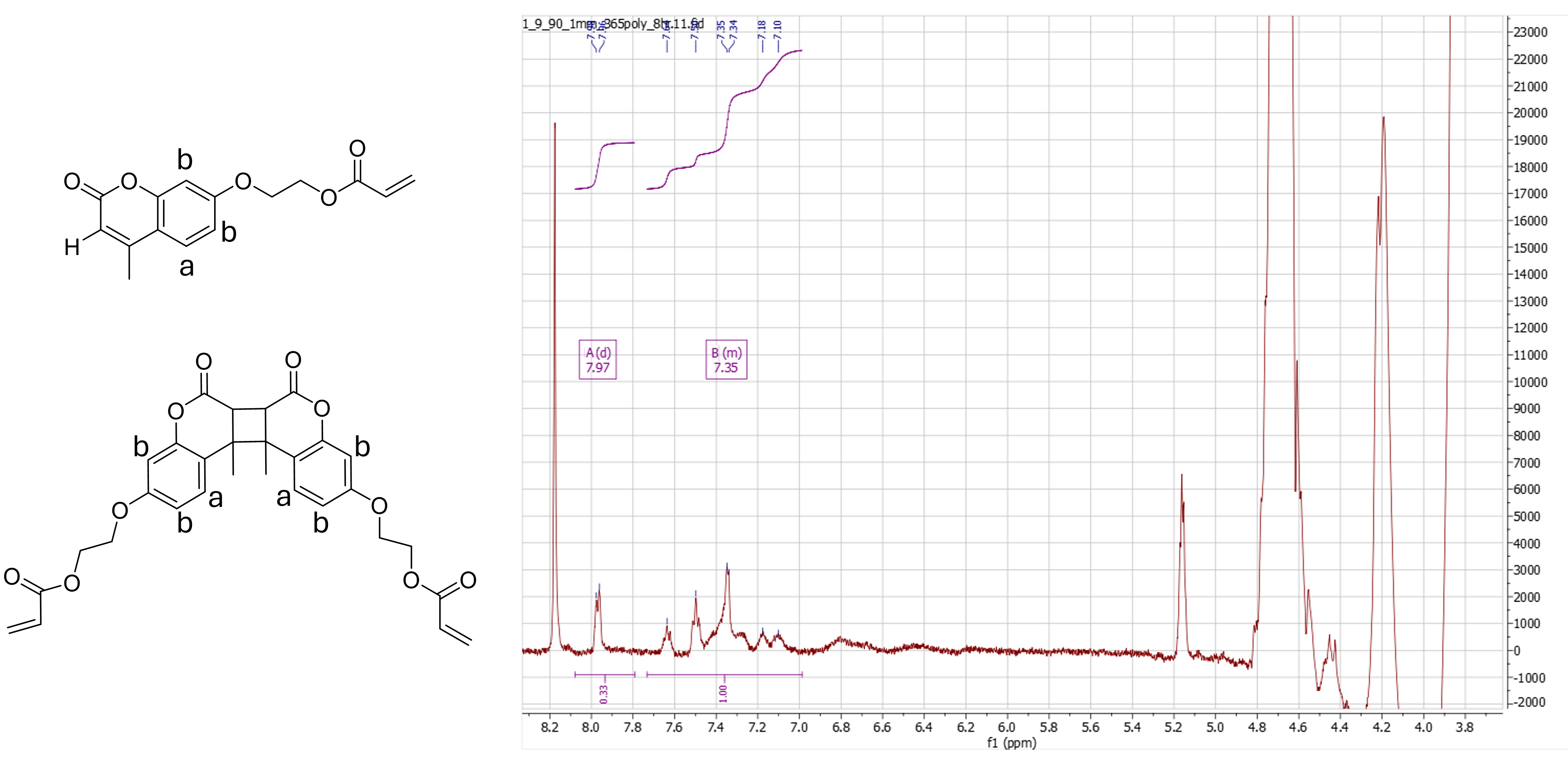}
    \caption{\textbf{{Magnified $^1H$ NMR spectrum of 1:9:90 1 mm PEG-CoumAc Gel in D$_2$O at 8 hours irradiation at 365 nm.}} The baseline had to be manually set, which arises inconsistencies in the peak ranges.  $^1$H NMR (500 MHz, D$_2$O) $\delta$ 8.00--7.80
(bm, 1H, a, -C\textbf{H}=CH-C=CH), 7.70--7.00 (bm, 1H, b, -CH=C\textbf{H}-C=C\textbf{H}).}
    \label{fig:NMR_gel_3}
\end{figure}

    \begin{figure}[H]
    \centering
    \includegraphics[width=0.9\linewidth, trim={0cm 0cm 0cm 0cm},clip]{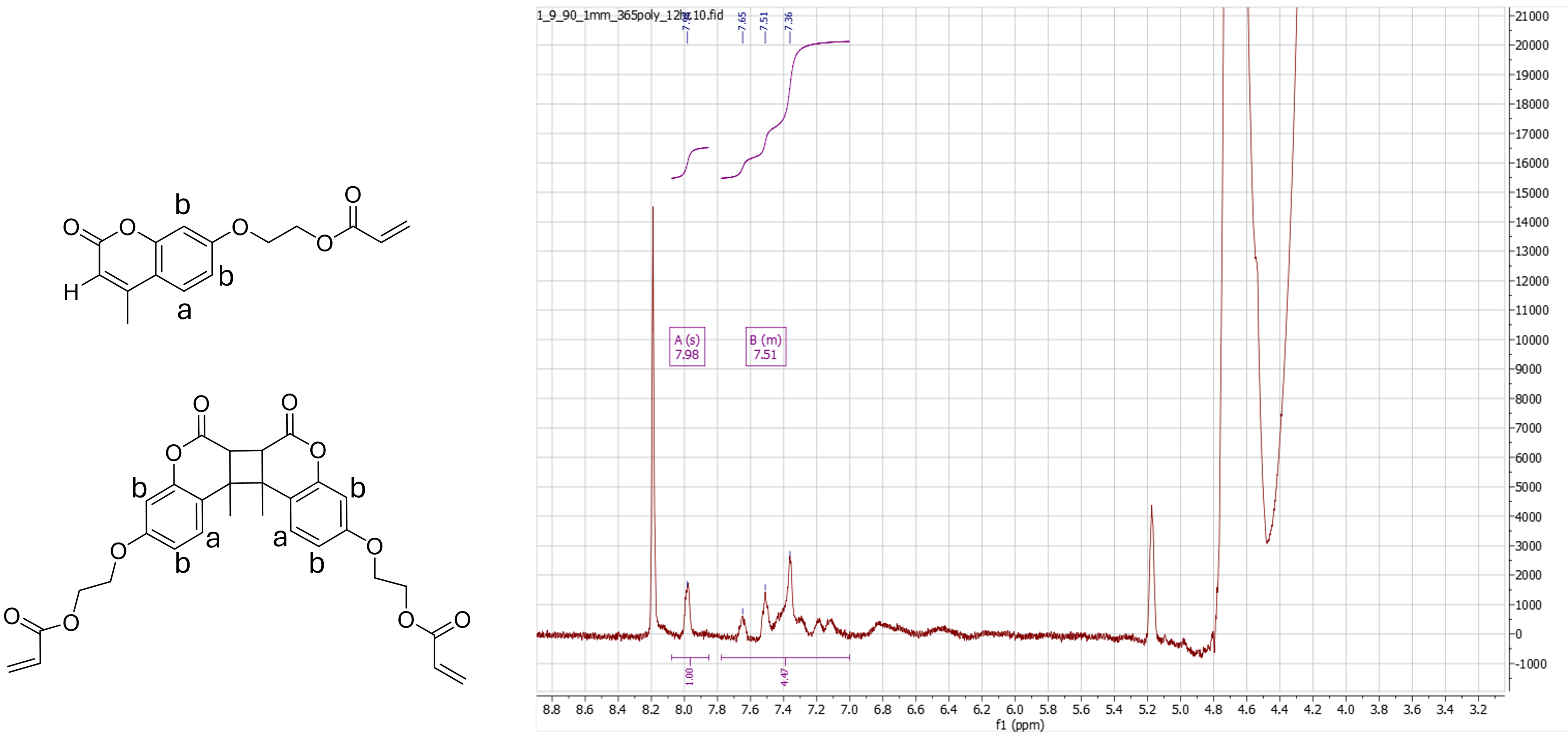}
    \caption{\textbf{{Magnified $^1H$ NMR spectrum of 1:9:90 1 mm PEG-CoumAc Gel in D$_2$O at 12 hours irradiation at 365 nm.}} The baseline had to be manually set, which arises inconsistencies in the peak ranges.  $^1$H NMR (500 MHz, D$_2$O) $\delta$ 8.00--7.80
(bm, 1H, a, -C\textbf{H}=CH-C=CH), 7.70--7.00 (bm, 1H, b, -CH=C\textbf{H}-C=C\textbf{H})}
    \label{fig:NMR_gel_4}
\end{figure}

    \begin{figure}[H]
    \centering
    \includegraphics[width=0.9\linewidth, trim={0cm 0cm 0cm 0cm},clip]{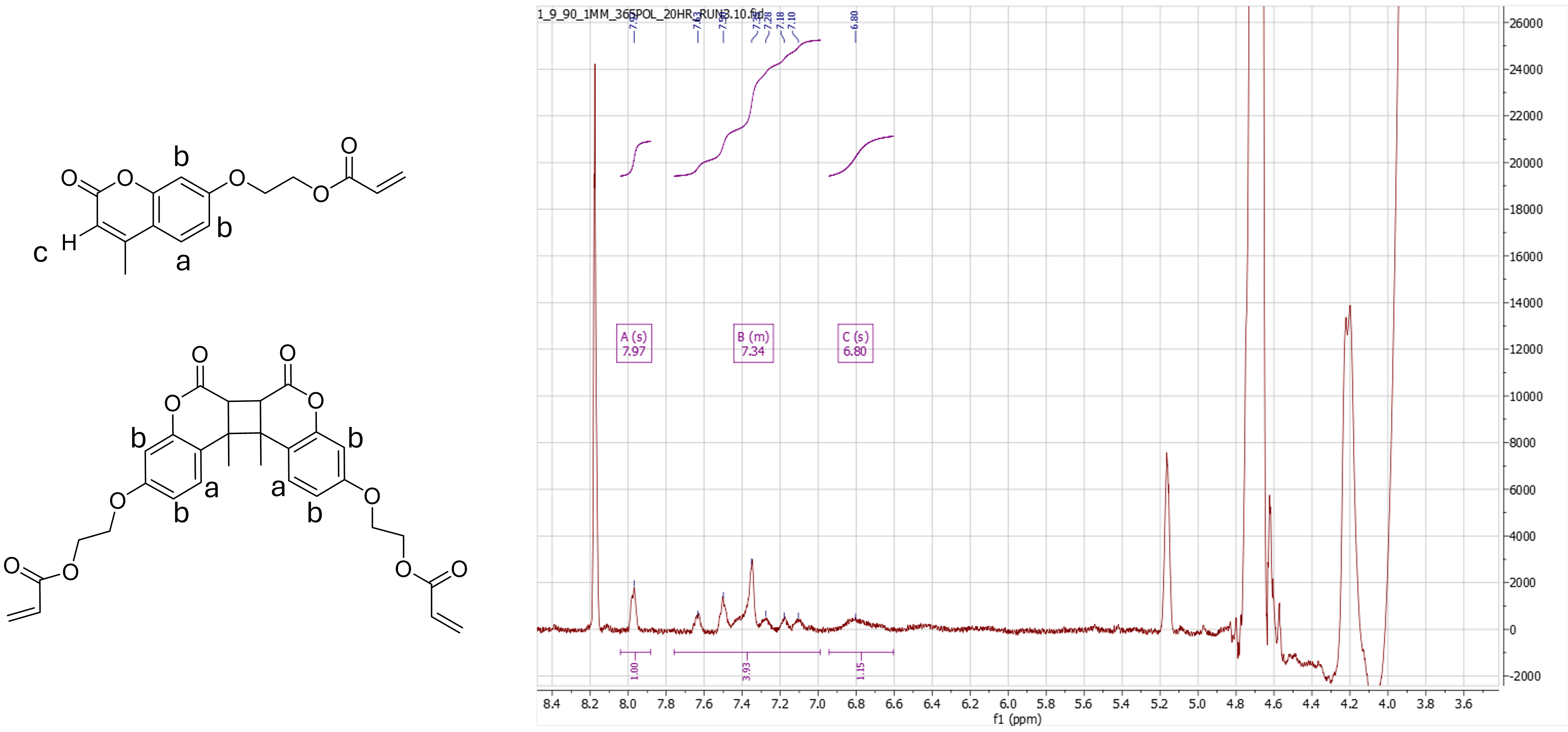}
    \caption{\textbf{{Magnified $^1H$ NMR spectrum of 1:9:90 1 mm PEG-CoumAc Gel in D$_2$O at 20 hours irradiation at 365 nm.}} The baseline had to be manually set, which arises inconsistencies in the peak ranges.  $^1$H NMR (500 MHz, D$_2$O) $\delta$ 8.10--7.90
(bm, 1H, a, -C\textbf{H}=CH-C=CH), 7.70-7.00 (bm, 1H, b, -CH=C\textbf{H}-C=C\textbf{H}),
6.90--6.60 (bm, 1H, c, O=C-C\textbf{H}=C-CH$_3$).}
    \label{fig:NMR_gel_5}
\end{figure}

    \begin{figure}[H]
    \centering
    \includegraphics[width=0.9\linewidth, trim={0cm 0cm 0cm 0cm},clip]{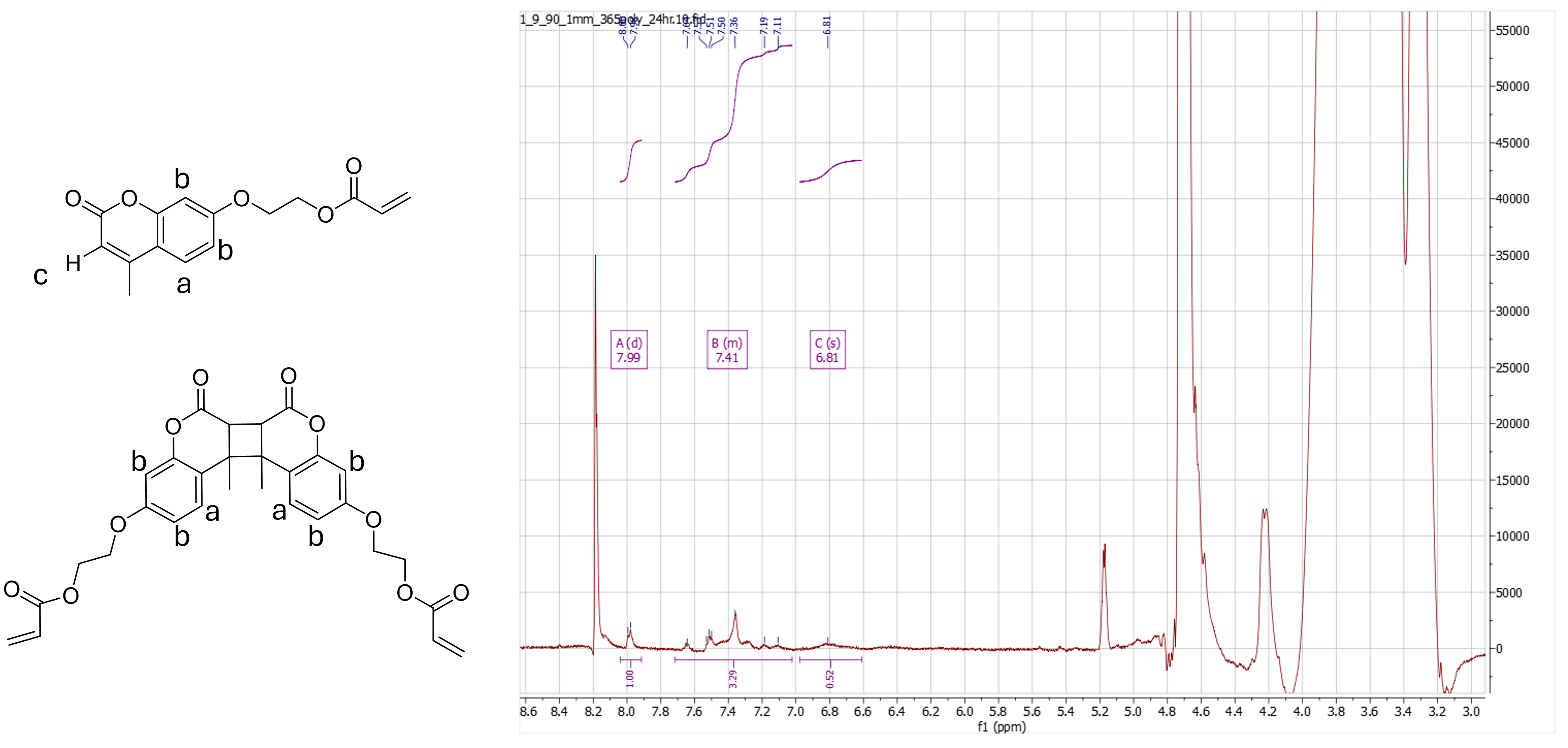}
    \caption{\textbf{{Magnified $^1H$ NMR spectrum of 1:9:90 1 mm PEG-CoumAc Gel in D$_2$O at 24 hours irradiation at 365 nm.}} The baseline had to be manually set, which arises inconsistencies in the peak ranges.  $^1$H NMR (500 MHz, D$_2$O) $\delta$ 8.10--7.90
(bm, 1H, a, -C\textbf{H}=CH-C=CH), 7.70-7.00 (bm, 1H, b, -CH=C\textbf{H}-C=C\textbf{H}),
6.90--6.60 (bm, 1H, c, O=C-C\textbf{H}=C-CH$_3$).} 
    \label{fig:NMR_gel_6}
\end{figure}

    \begin{figure}[H]
    \centering
    \includegraphics[width=0.9\linewidth, trim={0cm 0cm 0cm 0cm},clip]{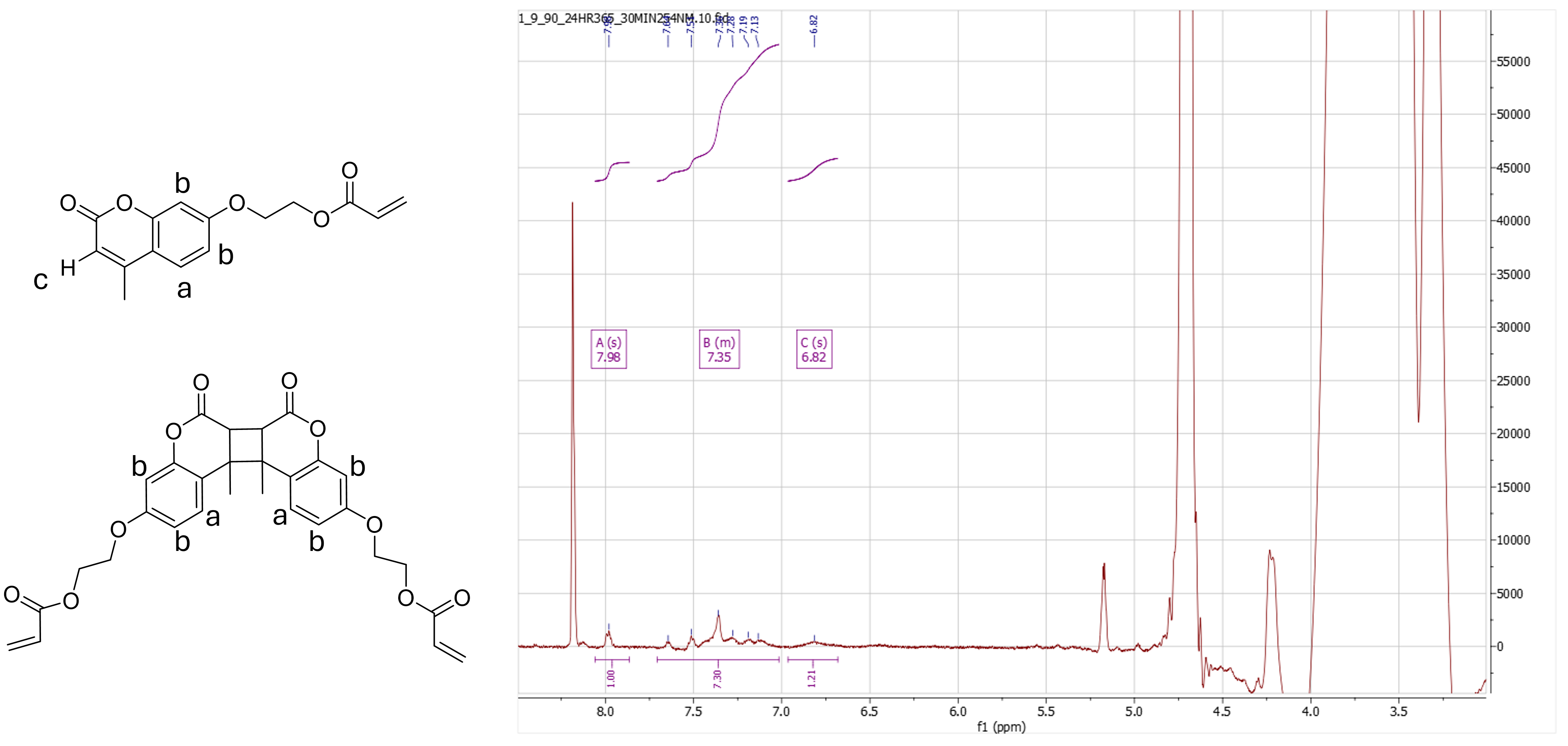}
    \caption{\textbf{{Magnified $^1H$ NMR spectrum of 1:9:90 1 mm PEG-CoumAc Gel in D$_2$O at 24 hours irradiation at 365 nm followed by 30 min at 254 nm.}} The baseline had to be manually set, which arises inconsistencies in the peak ranges.  $^1$H NMR (500 MHz, D$_2$O) $\delta$ 8.10--7.90
(bm, 1H, a, -C\textbf{H}=CH-C=CH), 7.70-7.00 (bm, 1H, b, -CH=C\textbf{H}-C=C\textbf{H}),
6.90--6.60 (bm, 1H, c, O=C-C\textbf{H}=C-CH$_3$).}
    \label{fig:NMR_gel_7}
\end{figure}

%coumac

    \begin{figure}[H]
    \centering
    \includegraphics[width=0.9\linewidth, trim={0cm 0cm 0cm 0cm},clip]{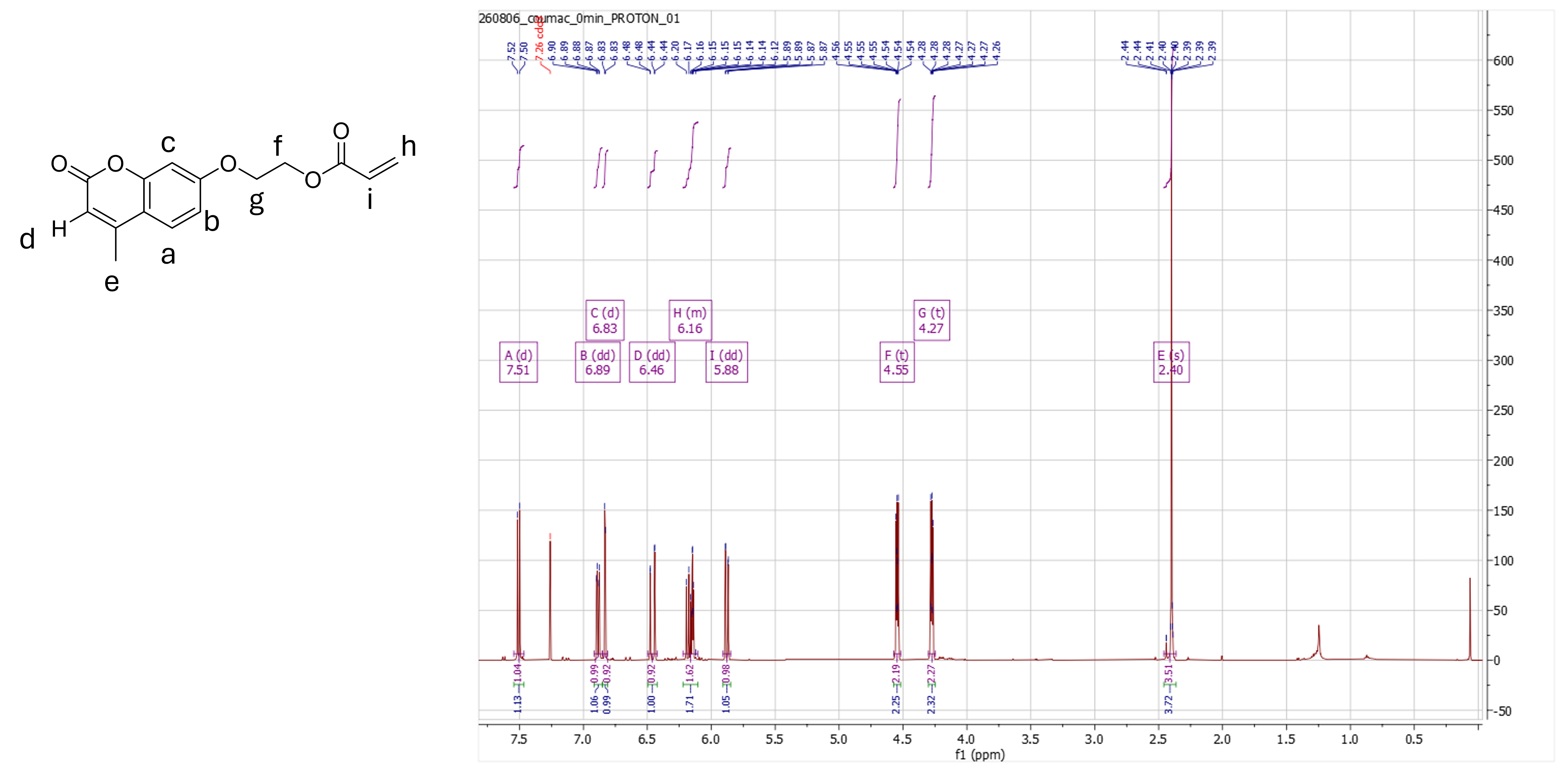}
    \caption{\textbf{{$^1H$ NMR spectrum of synthesized CoumAc in CDCl$_3$ at 0 min irradiation at 365 nm.}} $^1$H NMR (500 MHz, CDCl$_3$) $\delta$
7.51 (d, 1H, a, -C\textbf{H}=CH-C=CH),
6.89 (dd, 1H, b, -CH=C\textbf{H}-C=CH),
6.83 (d, 1H, c, -CH=CH-C=C\textbf{H}),
6.46 (dd, 1H, d, O=C-C\textbf{H}=C-CH$_3$),
2.40 (d, 3H, e, O=C-CH=C-C\textbf{H}$_3$),
4.55 (t, 2H, f, O-C\textbf{H$_2$}-CH$_2$-O),
4.27 (t, 2H, g, O-CH$_2$-C\textbf{H$_2$}-O),
6.16 (m, 2H, h, O=C-C\textbf{H}=CH$_2$),
6.46 (dd, 1H, i, O=C-CH=C\textbf{H$_2$}).}
    \label{fig:NMR_coumac_1}
\end{figure}

    \begin{figure}[H]
    \centering
    \includegraphics[width=0.9\linewidth, trim={0cm 0cm 0cm 0cm},clip]{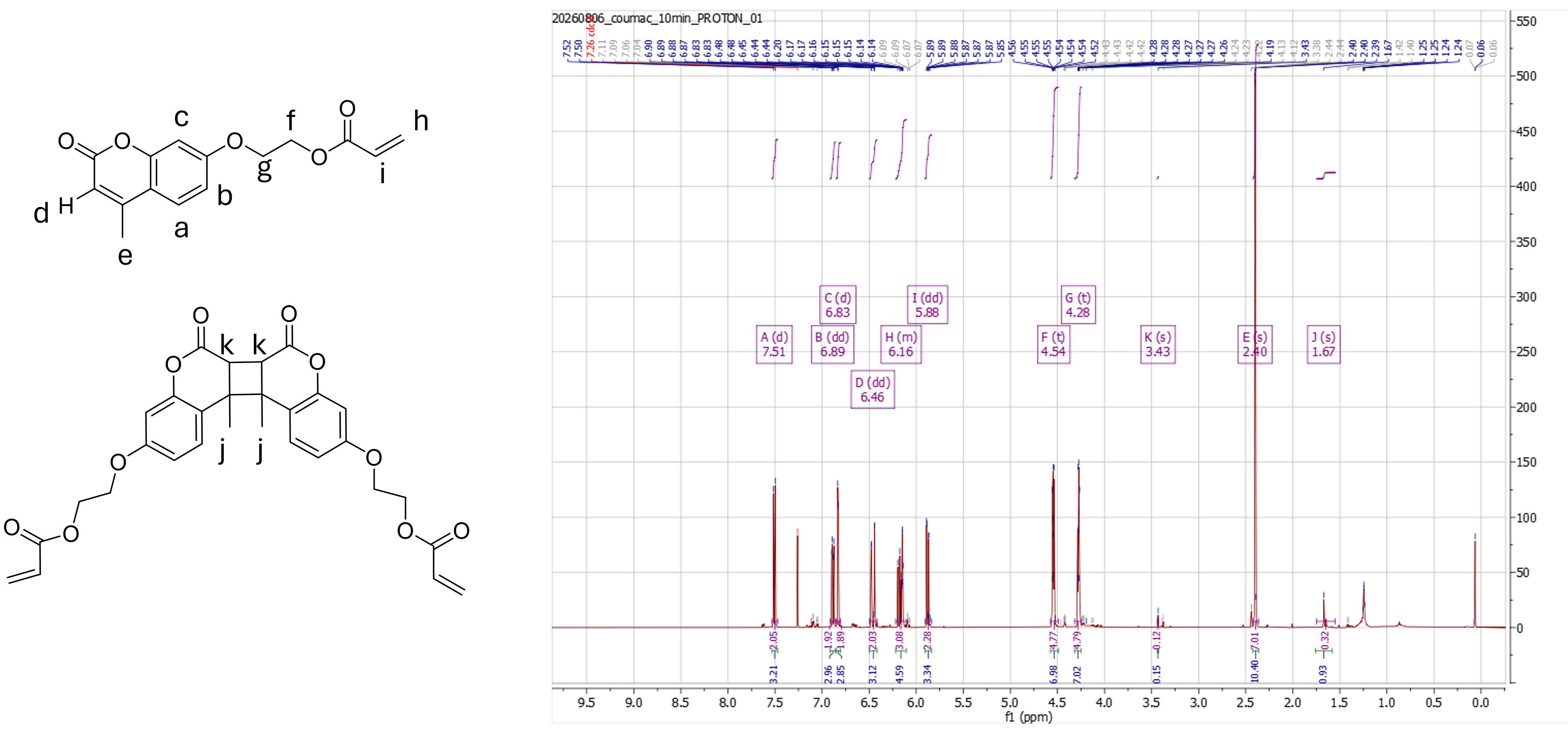}
    \caption{\textbf{{$^1H$ NMR spectrum of synthesized CoumAc in CDCl$_3$ at 10 min irradiation at 365 nm.}} $^1$H NMR (500 MHz, CDCl$_3$) $\delta$
7.51 (d, 1H, a, -C\textbf{H}=CH-C=CH),
6.89 (dd, 1H, b, -CH=C\textbf{H}-C=CH),
6.83 (d, 1H, c, -CH=CH-C=C\textbf{H}),
6.46 (dd, 1H, d, O=C-C\textbf{H}=C-CH$_3$),
2.40 (d, 3H, e, O=C-CH=C-C\textbf{H}$_3$),
4.55 (t, 2H, f, O-C\textbf{H$_2$}-CH$_2$-O),
4.27 (t, 2H, g, O-CH$_2$-C\textbf{H$_2$}-O),
6.16 (m, 2H, h, O=C-C\textbf{H}=CH$_2$),
6.46 (dd, 1H, i, O=C-CH=C\textbf{H$_2$}),
3.43 (s, 1H, k, O=C-C\textbf{H}-C-CH$_3$),
1.67 (d, 3H, j, O=C-CH-C-C\textbf{H}$_3$).}
    \label{fig:NMR_coumac_2}
\end{figure}

    \begin{figure}[H]
    \centering
    \includegraphics[width=0.9\linewidth, trim={0cm 0cm 0cm 0cm},clip]{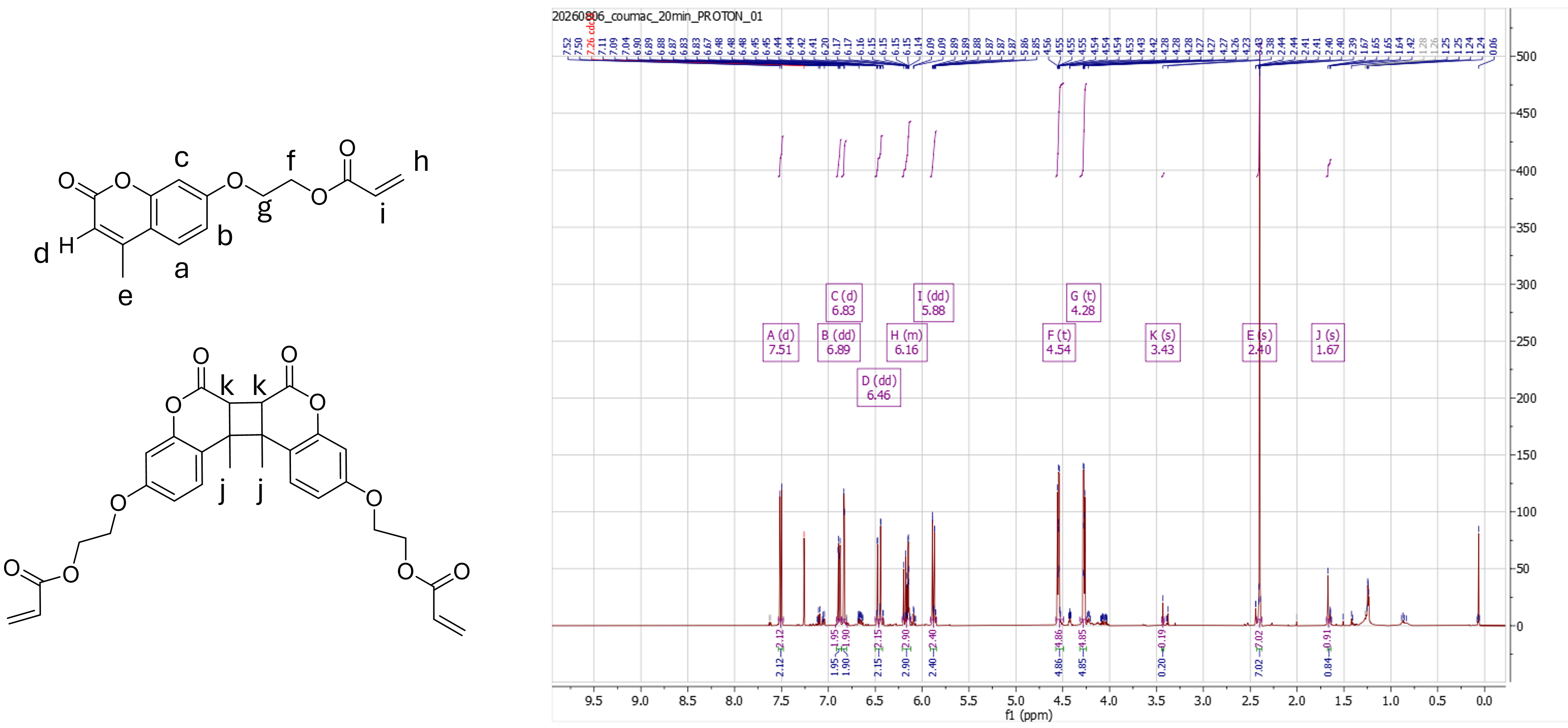}
    \caption{\textbf{{$^1H$ NMR spectrum of synthesized CoumAc in CDCl$_3$ at 20 min irradiation at 365 nm.}} $^1$H NMR (500 MHz, CDCl$_3$) $\delta$
7.51 (d, 1H, a, -C\textbf{H}=CH-C=CH),
6.89 (dd, 1H, b, -CH=C\textbf{H}-C=CH),
6.83 (d, 1H, c, -CH=CH-C=C\textbf{H}),
6.46 (dd, 1H, d, O=C-C\textbf{H}=C-CH$_3$),
2.40 (d, 3H, e, O=C-CH=C-C\textbf{H}$_3$),
4.55 (t, 2H, f, O-C\textbf{H$_2$}-CH$_2$-O),
4.27 (t, 2H, g, O-CH$_2$-C\textbf{H$_2$}-O),
6.16 (m, 2H, h, O=C-C\textbf{H}=CH$_2$),
6.46 (dd, 1H, i, O=C-CH=C\textbf{H$_2$}),
3.43 (s, 1H, k, O=C-C\textbf{H}-C-CH$_3$),
1.67 (d, 3H, j, O=C-CH-C-C\textbf{H}$_3$).}
    \label{fig:NMR_coumac_3}
\end{figure}

    \begin{figure}[H]
    \centering
    \includegraphics[width=0.9\linewidth, trim={0cm 0cm 0cm 0cm},clip]{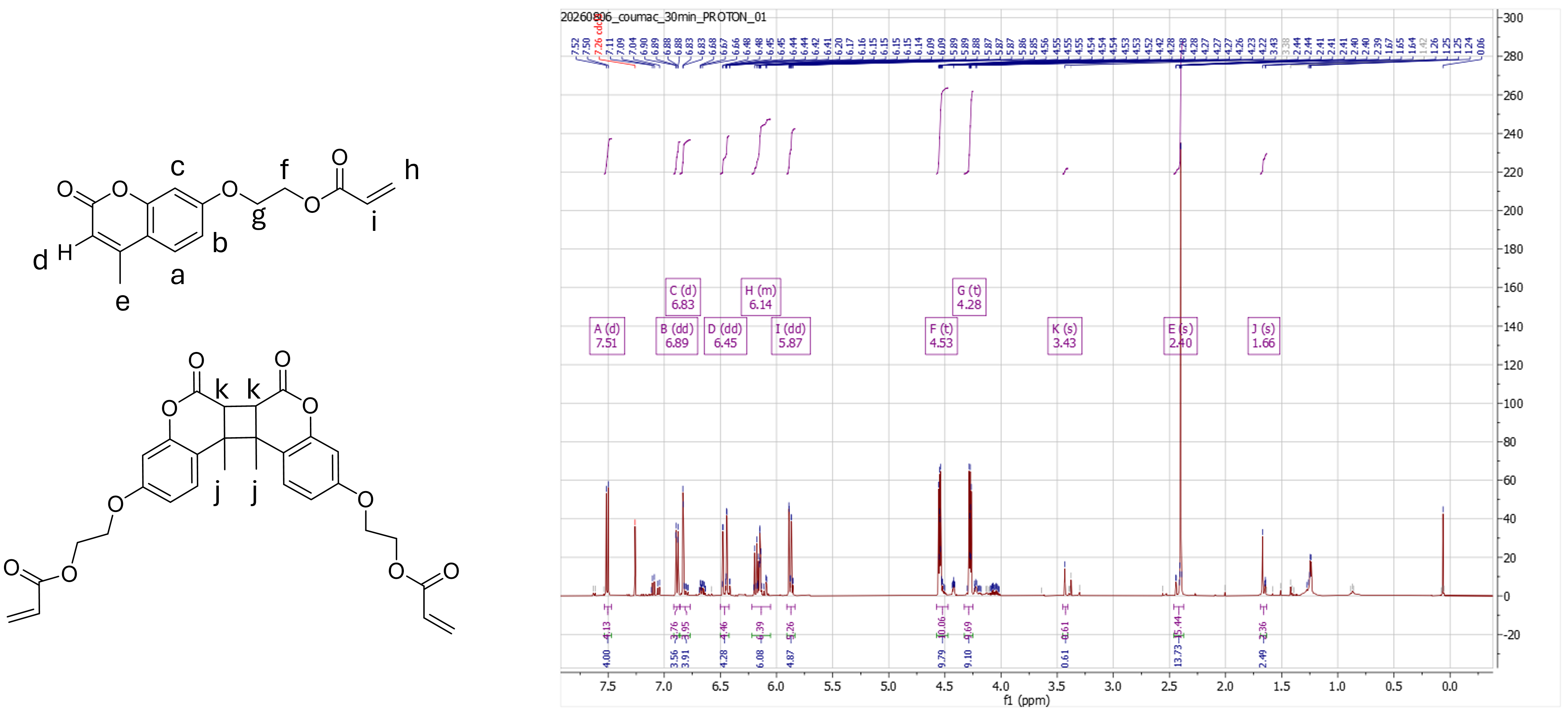}
    \caption{\textbf{{$^1H$ NMR spectrum of synthesized CoumAc in CDCl$_3$ at 30 min irradiation at 365 nm.}} $^1$H NMR (500 MHz, CDCl$_3$) $\delta$
7.51 (d, 1H, a, -C\textbf{H}=CH-C=CH),
6.89 (dd, 1H, b, -CH=C\textbf{H}-C=CH),
6.83 (d, 1H, c, -CH=CH-C=C\textbf{H}),
6.46 (dd, 1H, d, O=C-C\textbf{H}=C-CH$_3$),
2.40 (d, 3H, e, O=C-CH=C-C\textbf{H}$_3$),
4.55 (t, 2H, f, O-C\textbf{H$_2$}-CH$_2$-O),
4.27 (t, 2H, g, O-CH$_2$-C\textbf{H$_2$}-O),
6.16 (m, 2H, h, O=C-C\textbf{H}=CH$_2$),
6.46 (dd, 1H, i, O=C-CH=C\textbf{H$_2$}),
3.43 (s, 1H, k, O=C-C\textbf{H}-C-CH$_3$),
1.67 (d, 3H, j, O=C-CH-C-C\textbf{H}$_3$).}
    \label{fig:NMR_coumac_4}
\end{figure}

    \begin{figure}[H]
    \centering
    \includegraphics[width=0.9\linewidth, trim={0cm 0cm 0cm 0cm},clip]{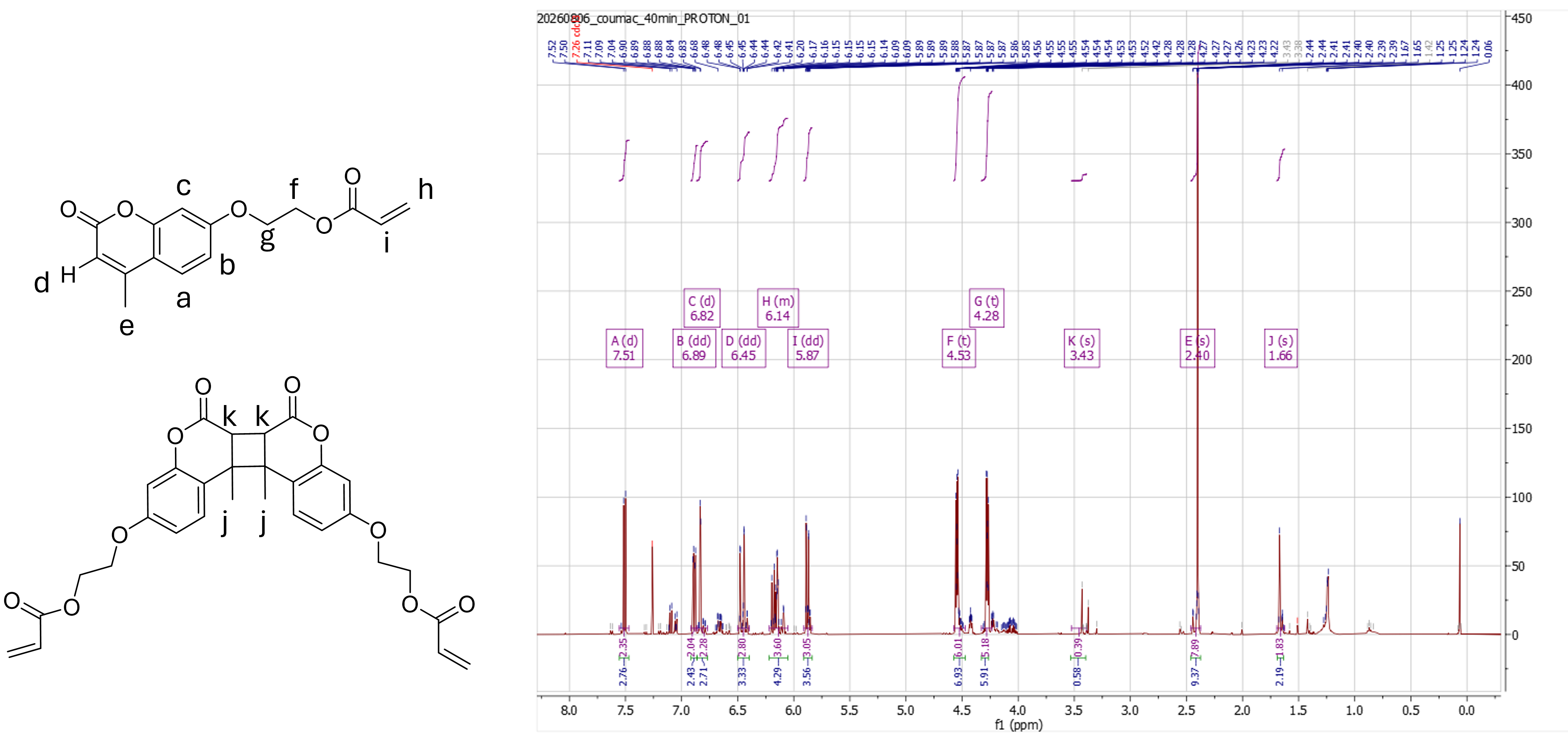}
    \caption{\textbf{{$^1H$ NMR spectrum of synthesized CoumAc in CDCl$_3$ at 40 min irradiation at 365 nm.}} $^1$H NMR (500 MHz, CDCl$_3$) $\delta$
7.51 (d, 1H, a, -C\textbf{H}=CH-C=CH),
6.89 (dd, 1H, b, -CH=C\textbf{H}-C=CH),
6.83 (d, 1H, c, -CH=CH-C=C\textbf{H}),
6.46 (dd, 1H, d, O=C-C\textbf{H}=C-CH$_3$),
2.40 (d, 3H, e, O=C-CH=C-C\textbf{H}$_3$),
4.55 (t, 2H, f, O-C\textbf{H$_2$}-CH$_2$-O),
4.27 (t, 2H, g, O-CH$_2$-C\textbf{H$_2$}-O),
6.16 (m, 2H, h, O=C-C\textbf{H}=CH$_2$),
6.46 (dd, 1H, i, O=C-CH=C\textbf{H$_2$}),
3.43 (s, 1H, k, O=C-C\textbf{H}-C-CH$_3$),
1.67 (d, 3H, j, O=C-CH-C-C\textbf{H}$_3$).}
    \label{fig:NMR_coumac_5}
\end{figure}

    \begin{figure}[H]
    \centering
    \includegraphics[width=0.9\linewidth, trim={0cm 0cm 0cm 0cm},clip]{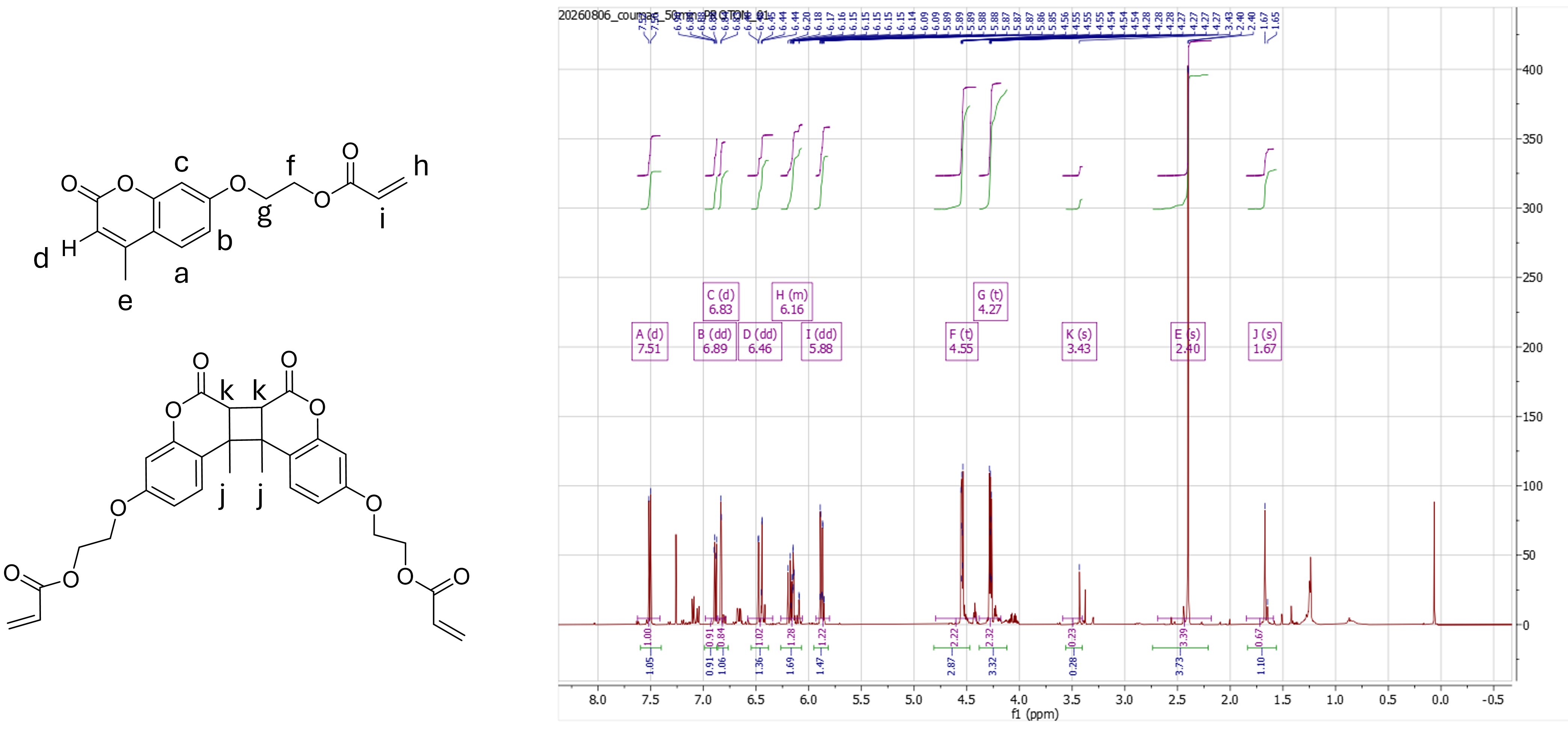}
    \caption{\textbf{{$^1H$ NMR spectrum of synthesized CoumAc in CDCl$_3$ at 50 min irradiation at 365 nm.}} $^1$H NMR (500 MHz, CDCl$_3$) $\delta$
7.51 (d, 1H, a, -C\textbf{H}=CH-C=CH),
6.89 (dd, 1H, b, -CH=C\textbf{H}-C=CH),
6.83 (d, 1H, c, -CH=CH-C=C\textbf{H}),
6.46 (dd, 1H, d, O=C-C\textbf{H}=C-CH$_3$),
2.40 (d, 3H, e, O=C-CH=C-C\textbf{H}$_3$),
4.55 (t, 2H, f, O-C\textbf{H$_2$}-CH$_2$-O),
4.27 (t, 2H, g, O-CH$_2$-C\textbf{H$_2$}-O),
6.16 (m, 2H, h, O=C-C\textbf{H}=CH$_2$),
6.46 (dd, 1H, i, O=C-CH=C\textbf{H$_2$}),
3.43 (s, 1H, k, O=C-C\textbf{H}-C-CH$_3$),
1.67 (d, 3H, j, O=C-CH-C-C\textbf{H}$_3$).}
    \label{fig:NMR_coumac_6}
\end{figure}

    \begin{figure}[H]
    \centering
    \includegraphics[width=0.9\linewidth, trim={0cm 0cm 0cm 0cm},clip]{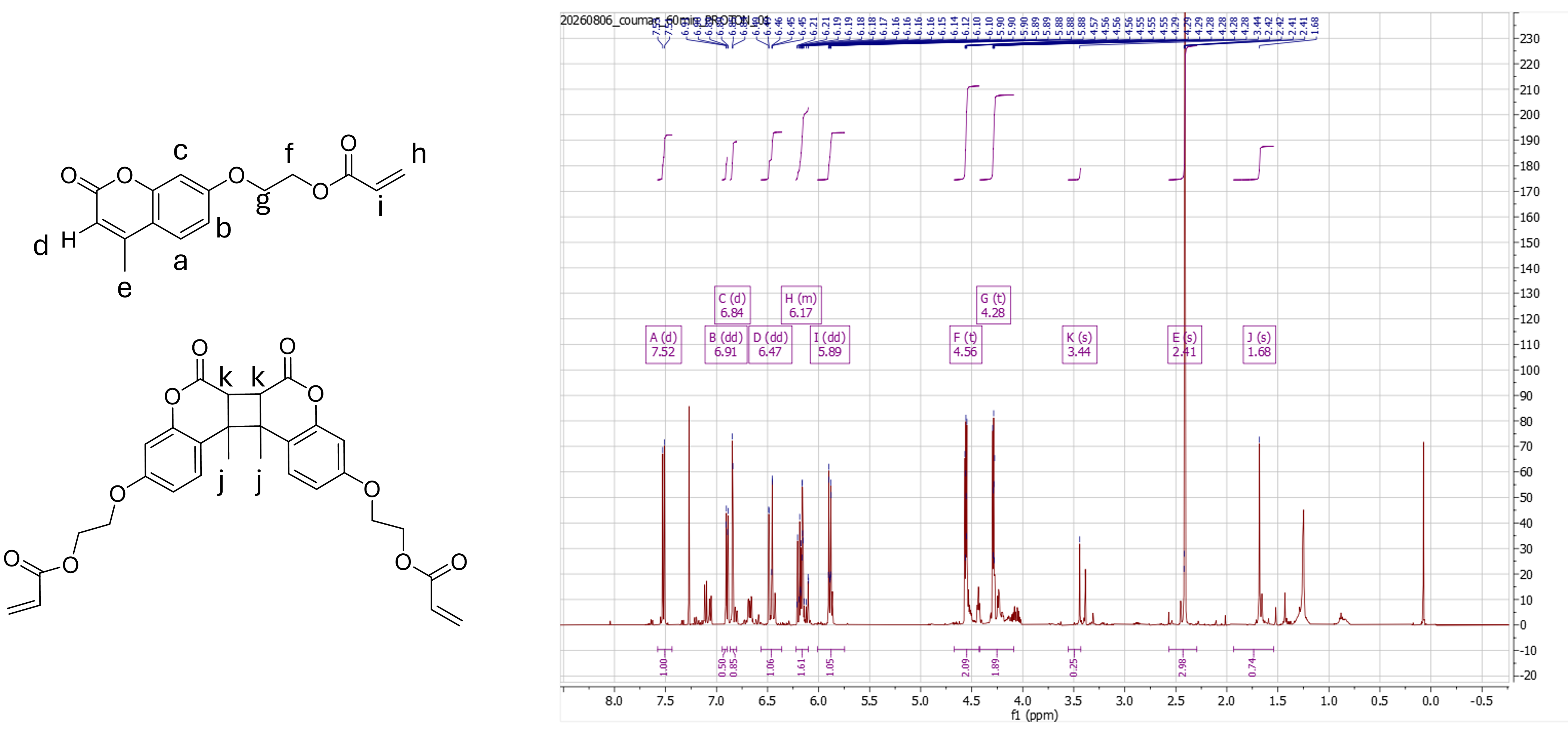}
    \caption{\textbf{{$^1H$ NMR spectrum of synthesized CoumAc in CDCl$_3$ at 60 min irradiation at 365 nm.}}$^1$H NMR (500 MHz, CDCl$_3$) $\delta$
7.51 (d, 1H, a, -C\textbf{H}=CH-C=CH),
6.89 (dd, 1H, b, -CH=C\textbf{H}-C=CH),
6.83 (d, 1H, c, -CH=CH-C=C\textbf{H}),
6.46 (dd, 1H, d, O=C-C\textbf{H}=C-CH$_3$),
2.40 (d, 3H, e, O=C-CH=C-C\textbf{H}$_3$),
4.55 (t, 2H, f, O-C\textbf{H$_2$}-CH$_2$-O),
4.27 (t, 2H, g, O-CH$_2$-C\textbf{H$_2$}-O),
6.16 (m, 2H, h, O=C-C\textbf{H}=CH$_2$),
6.46 (dd, 1H, i, O=C-CH=C\textbf{H$_2$}),
3.43 (s, 1H, k, O=C-C\textbf{H}-C-CH$_3$),
1.67 (d, 3H, j, O=C-CH-C-C\textbf{H}$_3$).}
    \label{fig:NMR_coumac_7}
\end{figure}

\begin{table}[htbp]
\centering
\caption{CoumAc in solution $^1H$ NMR peak integrals and conversion as a function of UV irradiation time. Peak e represents the methyl group that shifts to peak j when dimers form. After 60 minutes of irradiation about ~24\% dimers have formed.}
\label{tab:nmr_conversion_coumac}
\resizebox{\textwidth}{!}{%
\begin{tabular}{cccccc}
\toprule
\textbf{Time} &
\textbf{Reference peak $f$ (4.55 ppm)} &
\textbf{Peak $e$ (2.40 ppm)} &
\textbf{e Conversion (\%)} &
\textbf{Peak $j$ (1.67 ppm)} &
\textbf{j Conversion (\%)} \\
\midrule
0 min  & 2 & 3.27 & 0  & 0    & 0.000 \\
10 min & 2 & 2.98 & 9  & 0.24 & 0.075 \\
20 min & 2 & 2.88 & 12 & 0.29 & 0.091 \\
30 min & 2 & 2.81 & 14 & 0.40 & 0.125 \\
40 min & 2 & 2.70 & 17 & 0.66 & 0.196 \\
50 min & 2 & 2.61 & 20 & 0.75 & 0.223 \\
60 min & 2 & 2.48 & 24 & 0.89 & 0.264 \\
\bottomrule
\end{tabular}%
}
\end{table}

%hrmas

    \begin{figure}[H]
    \centering
    \includegraphics[width=0.9\linewidth, trim={0cm 0cm 0cm 0cm},clip]{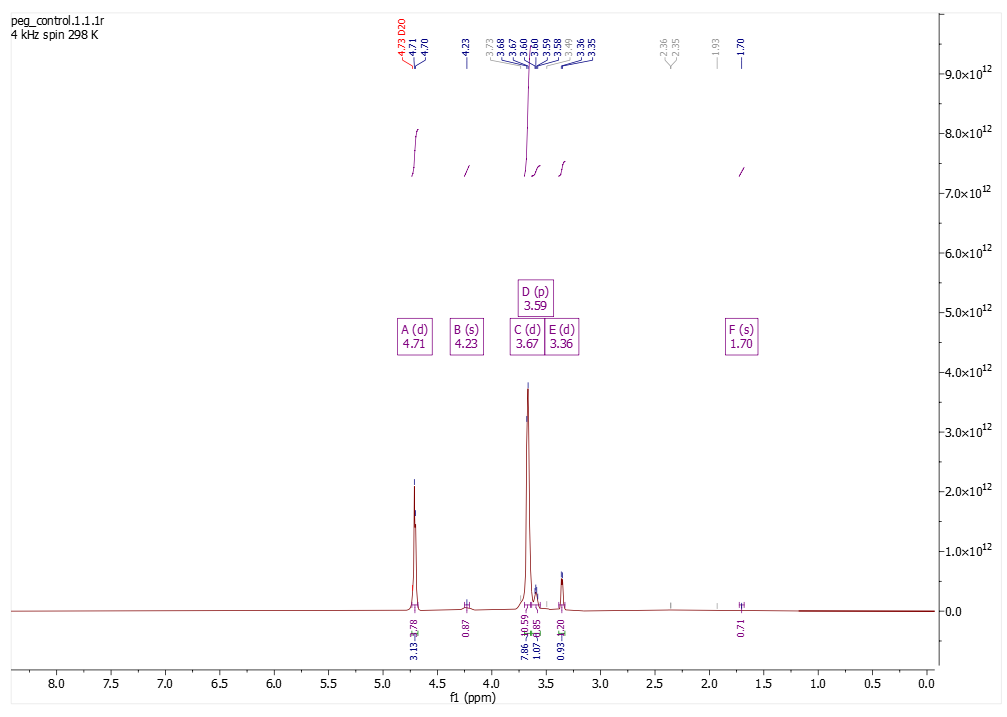}
    \caption{\textbf{{$^1H$ HR-MAS NMR spectrum of 1:99 PEG Gel (1 mol\% PEGDA: 99 mol\% PEGMA) in D$_2$O at 7 min irradiation at 365 nm.}} $^1$H NMR (400 MHz, D$_2$O) $\delta$ 3.843--3.475
(bm, PEG backbone, CH$_2$CH$_2$O), 1.8--1.6 (s, PEG acrylate network).}
    \label{fig:NMR_basePEG}
\end{figure}

    \begin{figure}[H]
    \centering
    \includegraphics[width=0.9\linewidth, trim={0cm 0cm 0cm 0cm},clip]{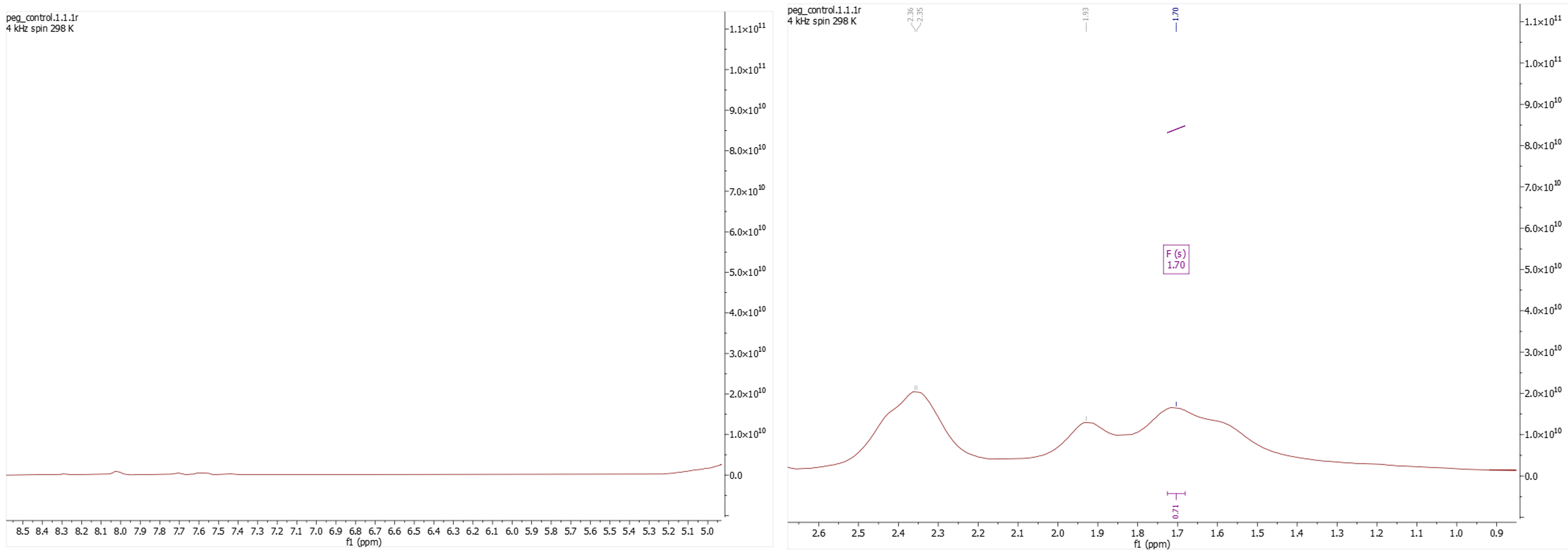}
    \caption{\textbf{{Maginified $^1H$ HR-MAS NMR spectrum of 1:99 PEG Gel (1 mol\% PEGDA: 99 mol\% PEGMA) in D$_2$O at 7 min irradiation at 365 nm.}} $^1$H NMR (400 MHz, D$_2$O) $\delta$ 1.8--1.6 (s, PEG acrylate network)}
    \label{fig:NMR_focPEG}
\end{figure}

    \begin{figure}[H]
    \centering
    \includegraphics[width=0.9\linewidth, trim={0cm 0cm 0cm 0cm},clip]{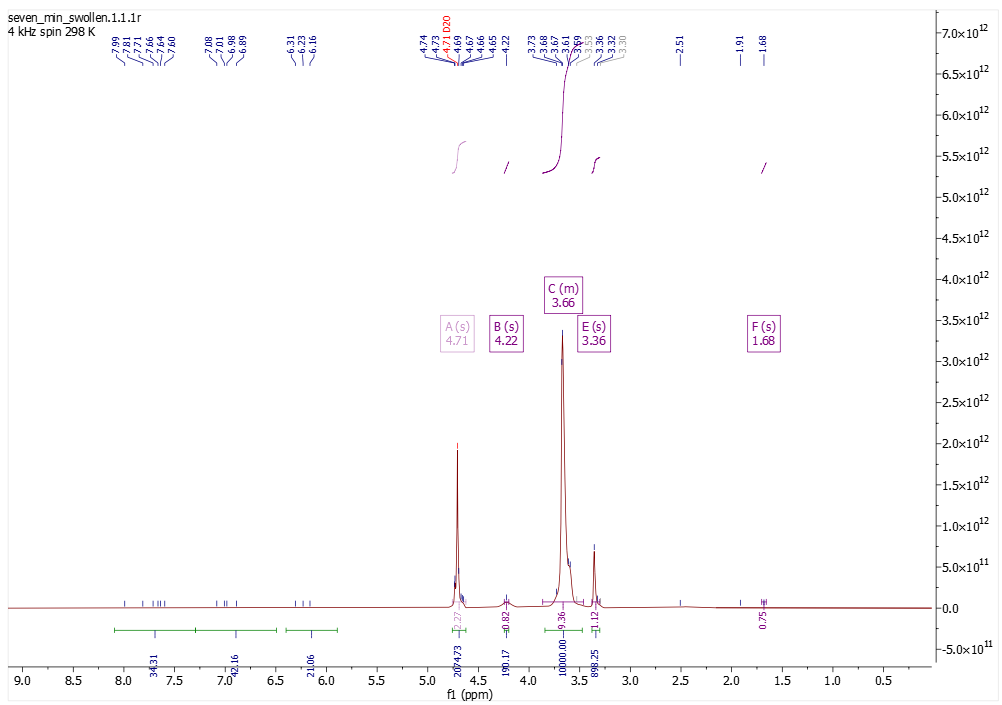}
    \caption{\textbf{{$^1H$ HR-MAS NMR spectrum of 1:9:90 PEG-CoumAc Gel in D$_2$O at 7 min irradiation at 365 nm.}} $^1$H NMR (400 MHz, D$_2$O) $\delta$ 3.843--3.475
(bm, PEG backbone, CH$_2$CH$_2$O).}
    \label{fig:NMR_hrmas_full}
\end{figure}

    \begin{figure}[H]
    \centering
    \includegraphics[width=0.9\linewidth, trim={0cm 0cm 0cm 0cm},clip]{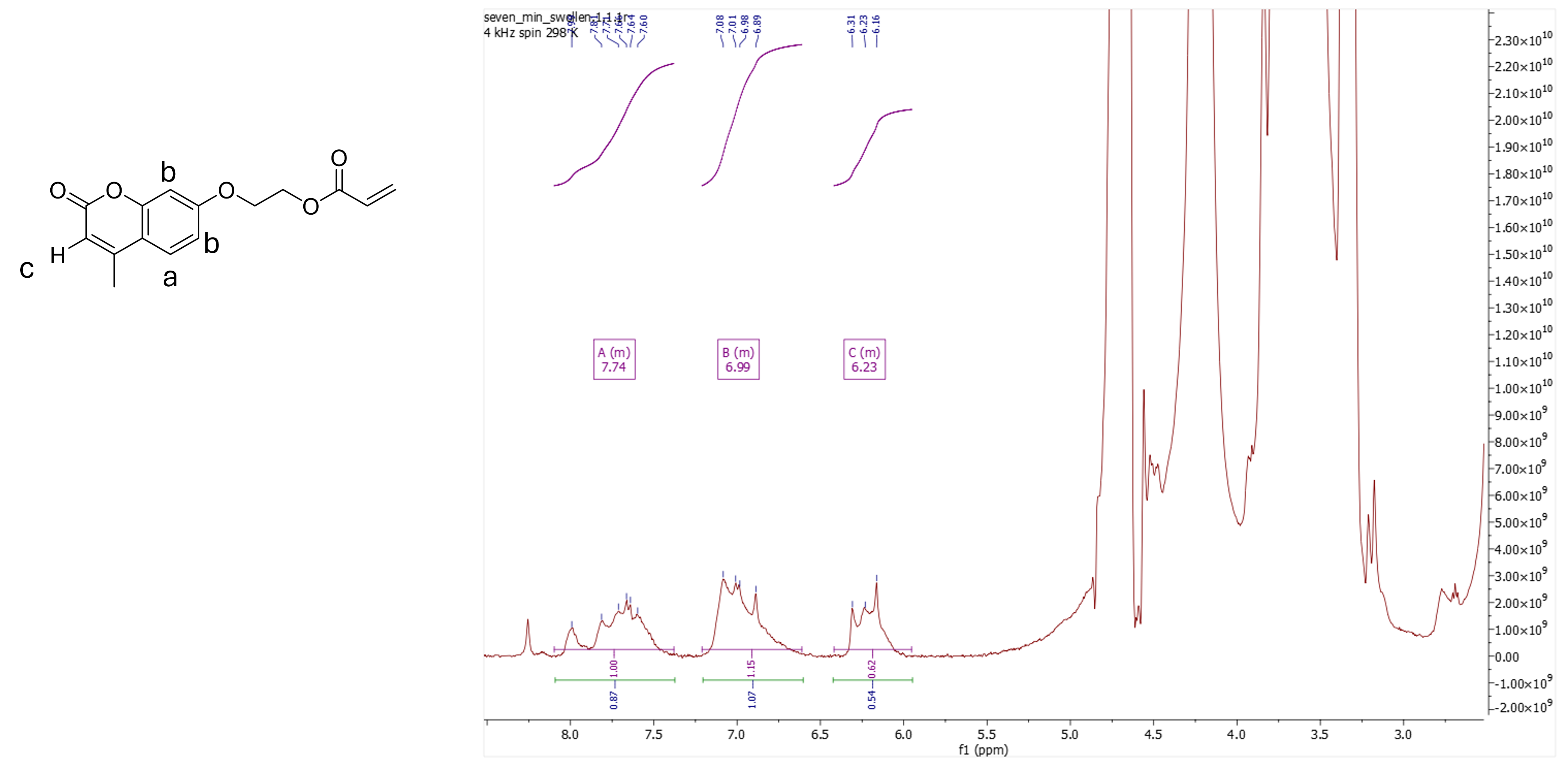}
    \caption{\textbf{{Magnified $^1H$ HR-MAS NMR spectrum of 1:9:90 PEG-CoumAc Gel in D$_2$O at 7 min irradiation at 365 nm.}} $^1$H NMR (400 MHz, D$_2$O) $\delta$ 8.00--7.40
(bm, 1H, a, -C\textbf{H}=CH-C=CH), 7.20--6.60 (bm, 1H, b, -CH=C\textbf{H}-C=C\textbf{H}),
6.40--5.90 (bm, 1H, c, O=C-C\textbf{H}=C-CH$_3$), 3.843--3.475
(bm, PEG backbone, CH$_2$CH$_2$O).}
    \label{fig:NMR_hrmas_1}
\end{figure}

    \begin{figure}[H]
    \centering
    \includegraphics[width=0.9\linewidth, trim={0cm 0cm 0cm 0cm},clip]{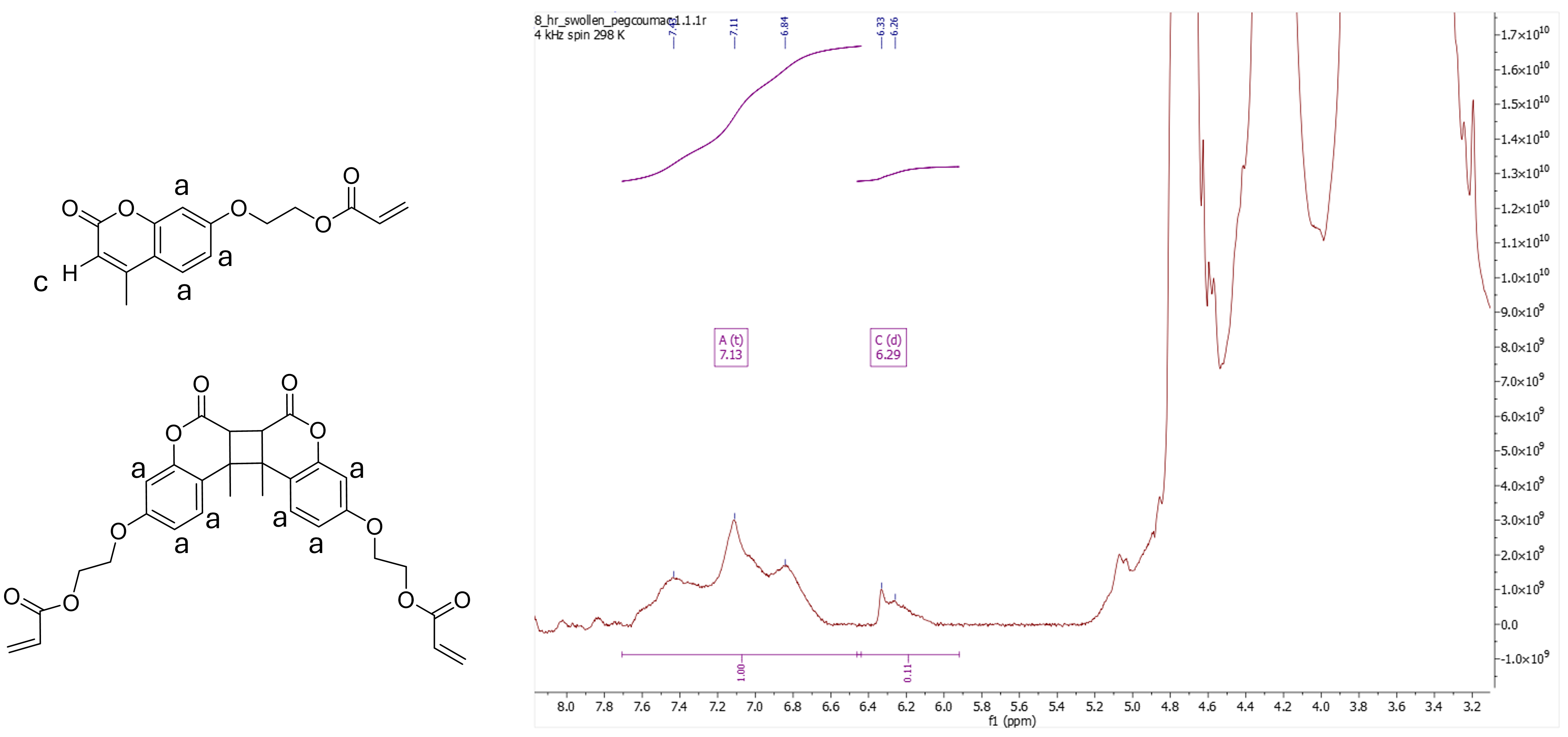}
    \caption{\textbf{{Magnified $^1H$ HR-MAS NMR spectrum of 1:9:90 PEG-CoumAc Gel in D$_2$O at 8 hours irradiation at 365 nm.}}
   $^1$H NMR (400 MHz, D$_2$O) $\delta$ 8.00--6.60
(bm, 1H, a, -C\textbf{H}=C\textbf{H}-C=C\textbf{H}),
6.40--5.90 (bm, 1H, c, O=C-C\textbf{H}=C-CH$_3$), 3.843--3.475
(bm, PEG backbone, CH$_2$CH$_2$O).}
    \label{fig:NMR_hrmas_2}
\end{figure}

    \begin{figure}[H]
    \centering
    \includegraphics[width=0.9\linewidth, trim={0cm 0cm 0cm 0cm},clip]{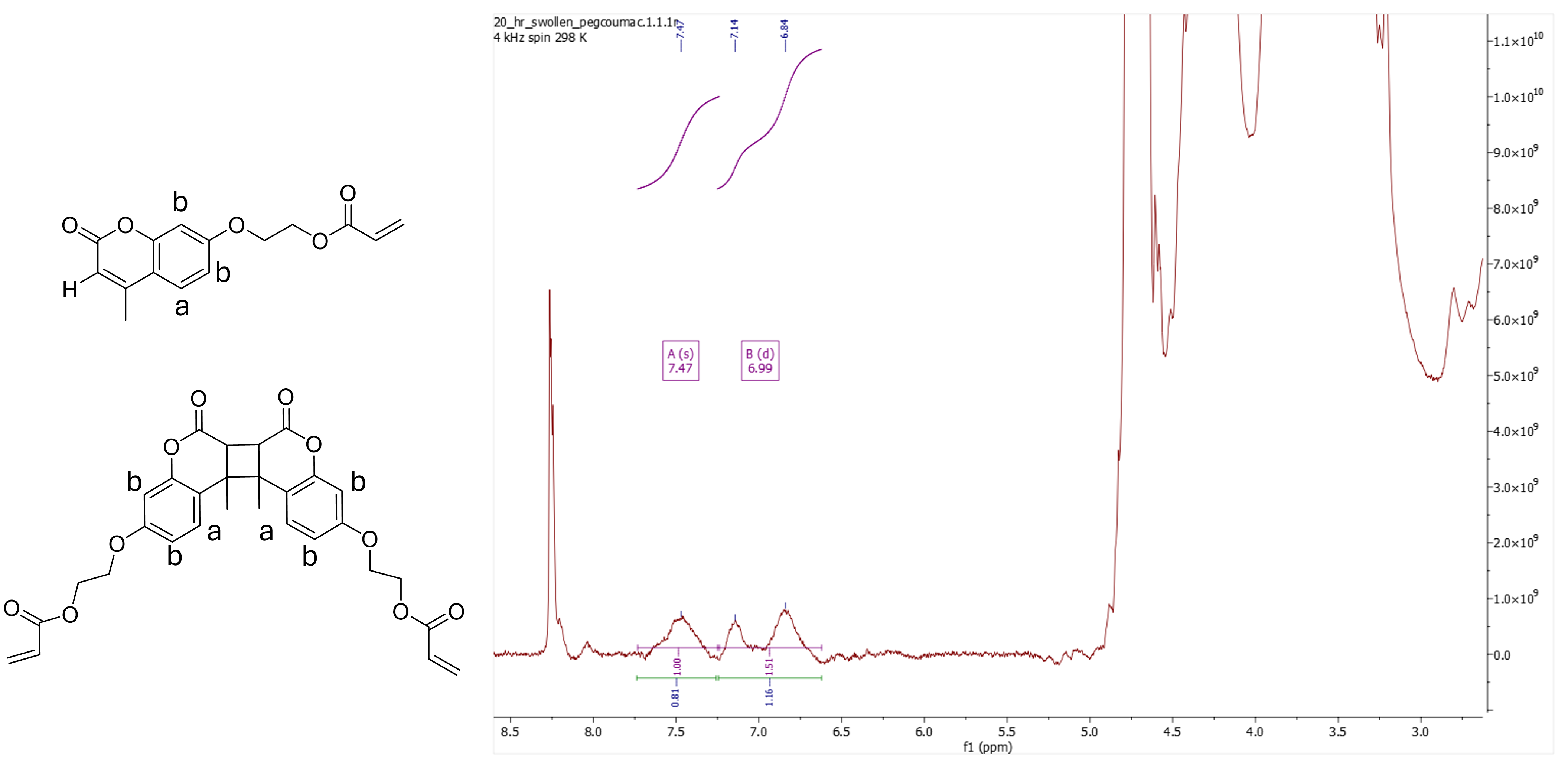}
    \caption{\textbf{{Magnified $^1H$ HR-MAS NMR spectrum of 1:9:90 PEG-CoumAc Gel in D$_2$O at 24 hours irradiation at 365 nm.}} $^1$H NMR (400 MHz, D$_2$O) $\delta$ 8.00--7.40
(bm, 1H, a, -C\textbf{H}=CH-C=CH), 7.20--6.60 (bm, 1H, b, -CH=C\textbf{H}-C=C\textbf{H}),
6.40--5.90 (bm, 1H, c, O=C-C\textbf{H}=C-CH$_3$), 3.843--3.475
(bm, PEG backbone, CH$_2$CH$_2$O).} 
    \label{fig:NMR_hrmas_3}
\end{figure}

\begin{table}[htbp]
\centering
\caption{1:9:90 peak integrals from HR-MAS spectroscopy and conversion as a function of time. PEG-backbone integral was set to 10,000 to be used as reference. Peak at 6.23 represents the dimer formation and the peak decreases over time. At 20 hour, the peak could not be resolved due to the nature of the polymer resulting in pronounced baseline noise.}
\label{tab:nmr_conversion}
\begin{tabular}{cccc}
\toprule
\textbf{Time} &
\shortstack{\textbf{PEG backbone}\\\textbf{(3.67 ppm)}} &
\shortstack{\textbf{Peak}\\\textbf{(6.23 ppm)}} &
\textbf{Conversion (\%)} \\
\midrule
7 min & 10000 & 21.06 & 0 \\
8 hr  & 10000 & 6.15  & 71 \\
\bottomrule
\end{tabular}
\end{table}

    \begin{figure}[H]
    \centering
    \includegraphics[width=0.9\linewidth, trim={0.5cm 0cm 0cm 0cm},clip]{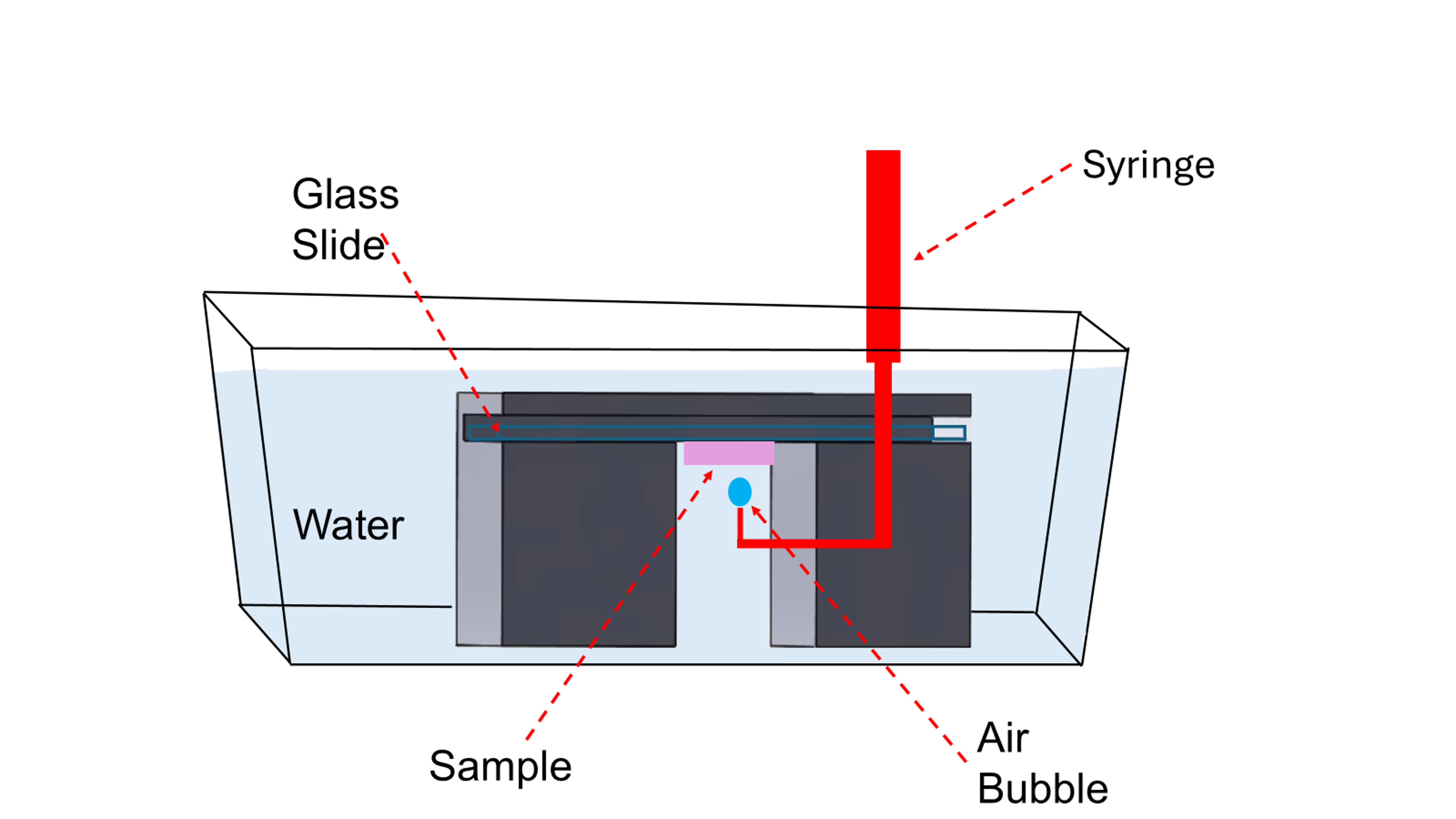}
    \caption{\textbf{Set up used for measuring the contact angle of the samples underwater}}
    \label{fig:set_up}
\end{figure}

    \begin{figure}[H]
    \centering
    \includegraphics[width=0.9\linewidth, trim={0cm 0cm 0cm 0cm},clip]{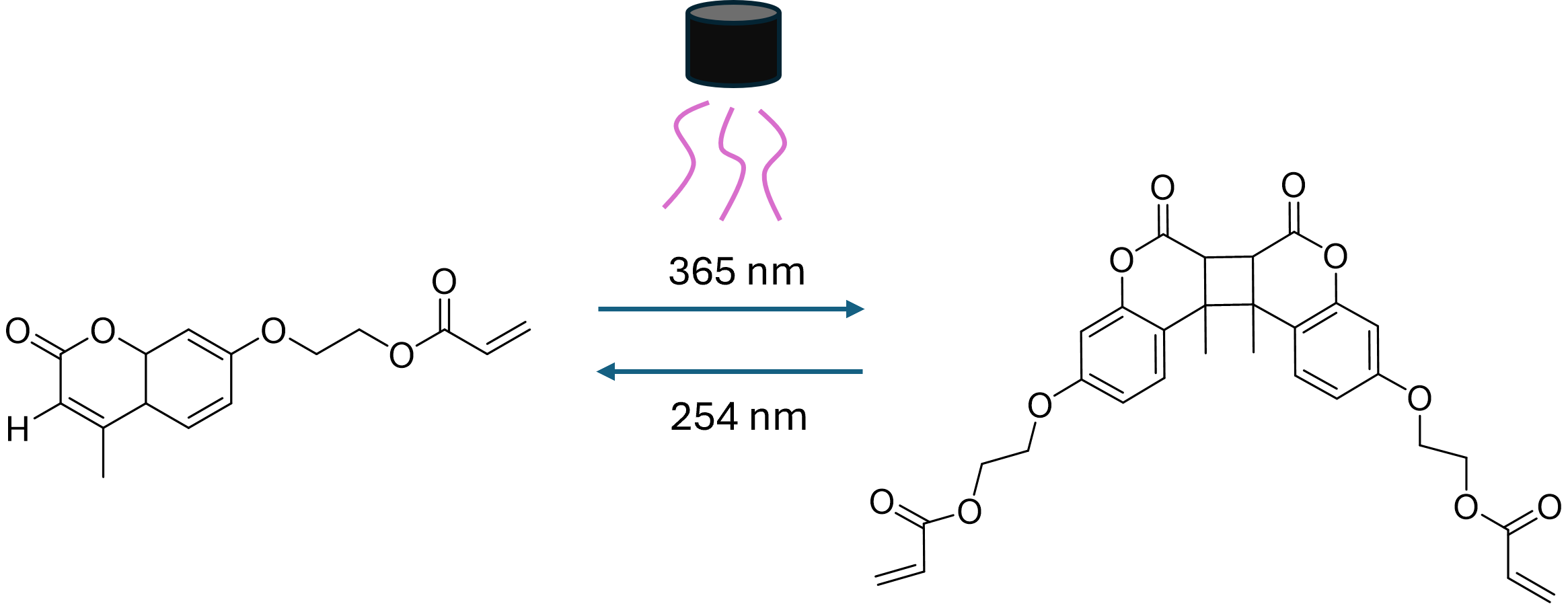}
    \caption{\textbf{CoumAc schematic of photoresponsive behavior}}
    \label{fig:schematic}
\end{figure}

    \begin{figure}[H]
    \centering
    \includegraphics[scale=0.8, angle=0, trim={0cm 0cm 0cm 0cm},clip]{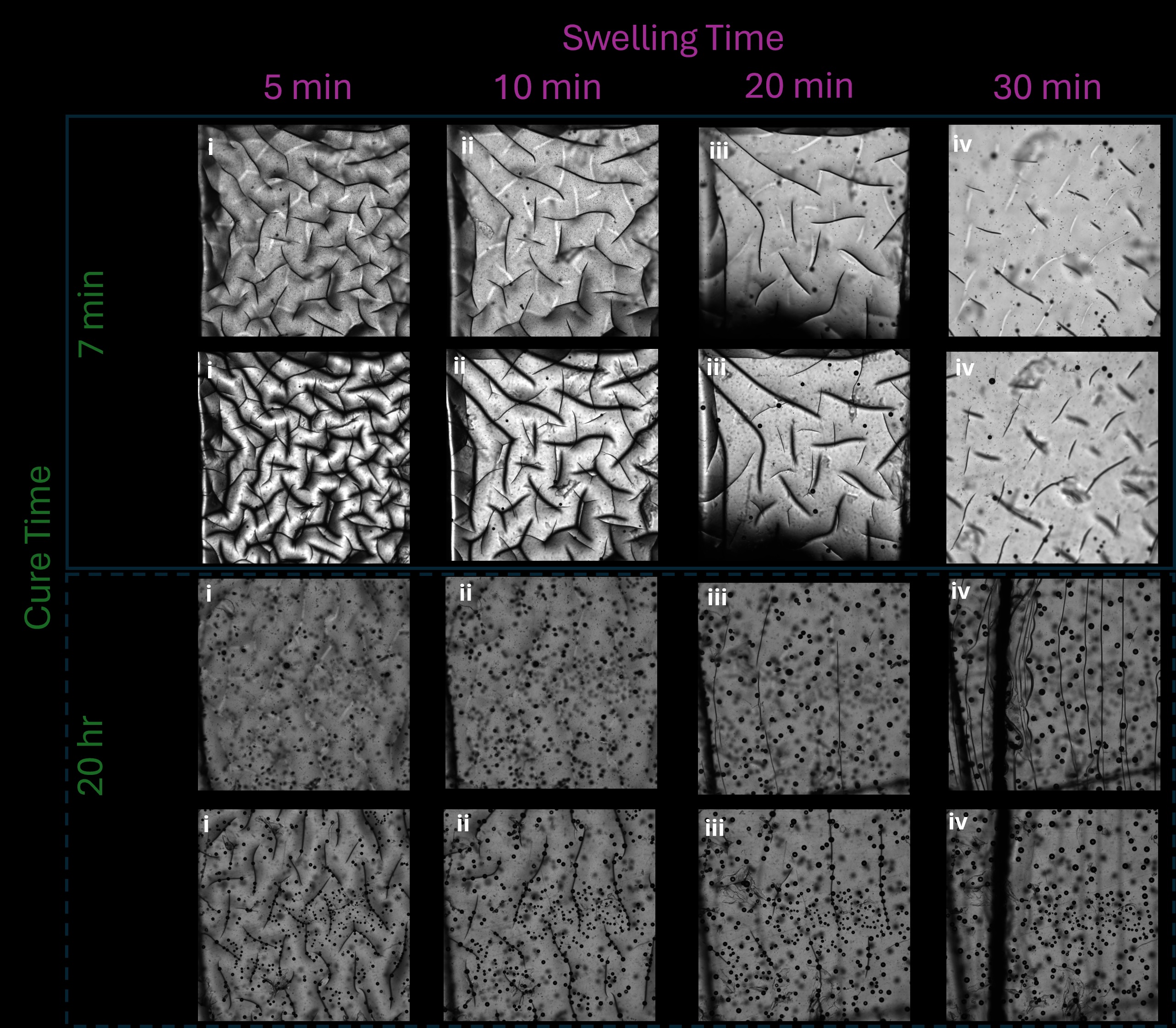}
    \caption{\textbf{Original microscope images without tracing of 1:9:90 2 mm thick samples.} (a,b) shows the top and the bottom of the sample for 7 minutes. (c,d) top and bottom of the samples irradiated for 20 hours post-cure.}
    \label{fig:wrinkles_NT}
\end{figure}

    \begin{figure}[H]
    \centering
    \includegraphics[width=0.9\linewidth, trim={0.5cm 0cm 0cm 0cm},clip]{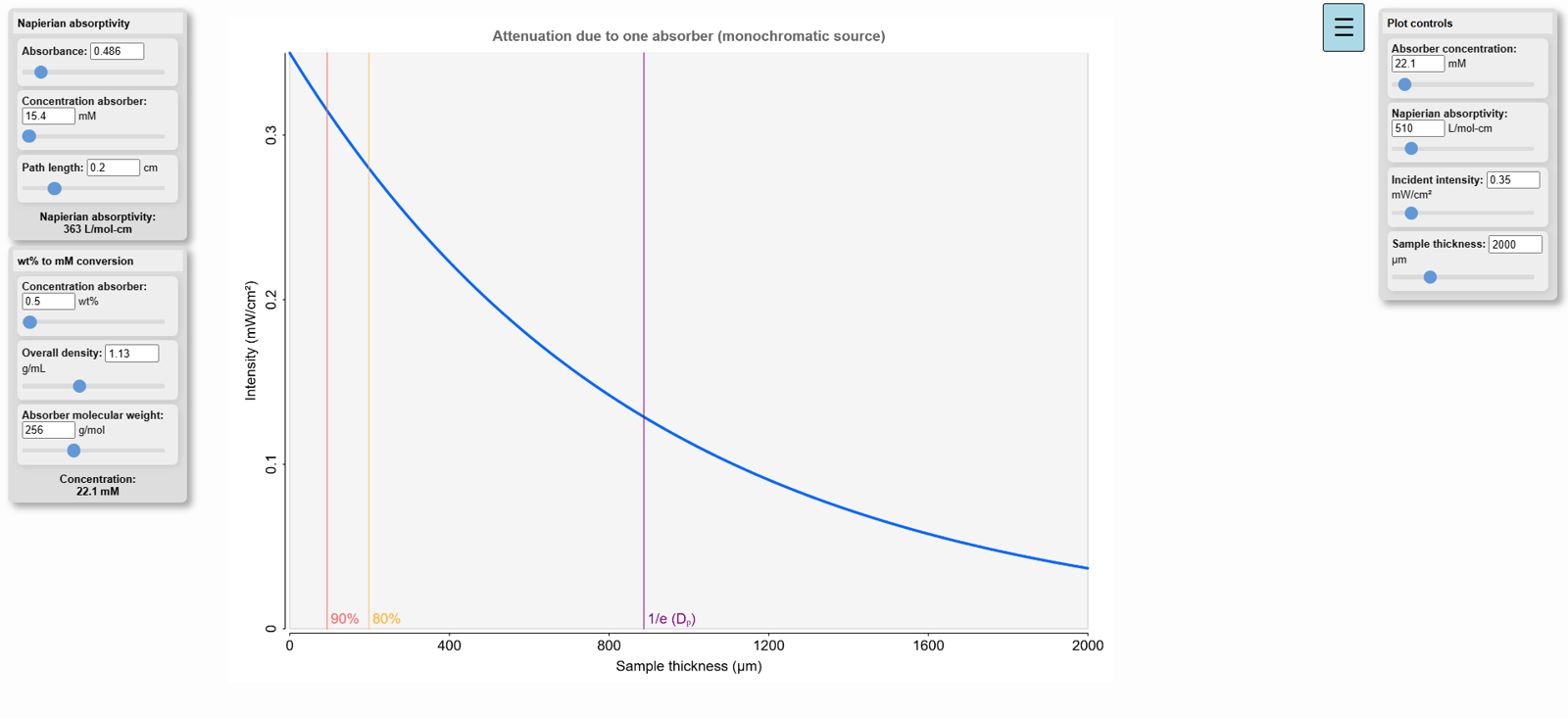}
    \caption{\textbf{Profile of intensity through 2 mm thick samples at 365 nm light}}
    \label{fig:intensity}
\end{figure}

    \begin{figure}[H]
    \centering
    \includegraphics[scale=0.6, angle=0, trim={0.0cm 0cm 0cm 0cm},clip]{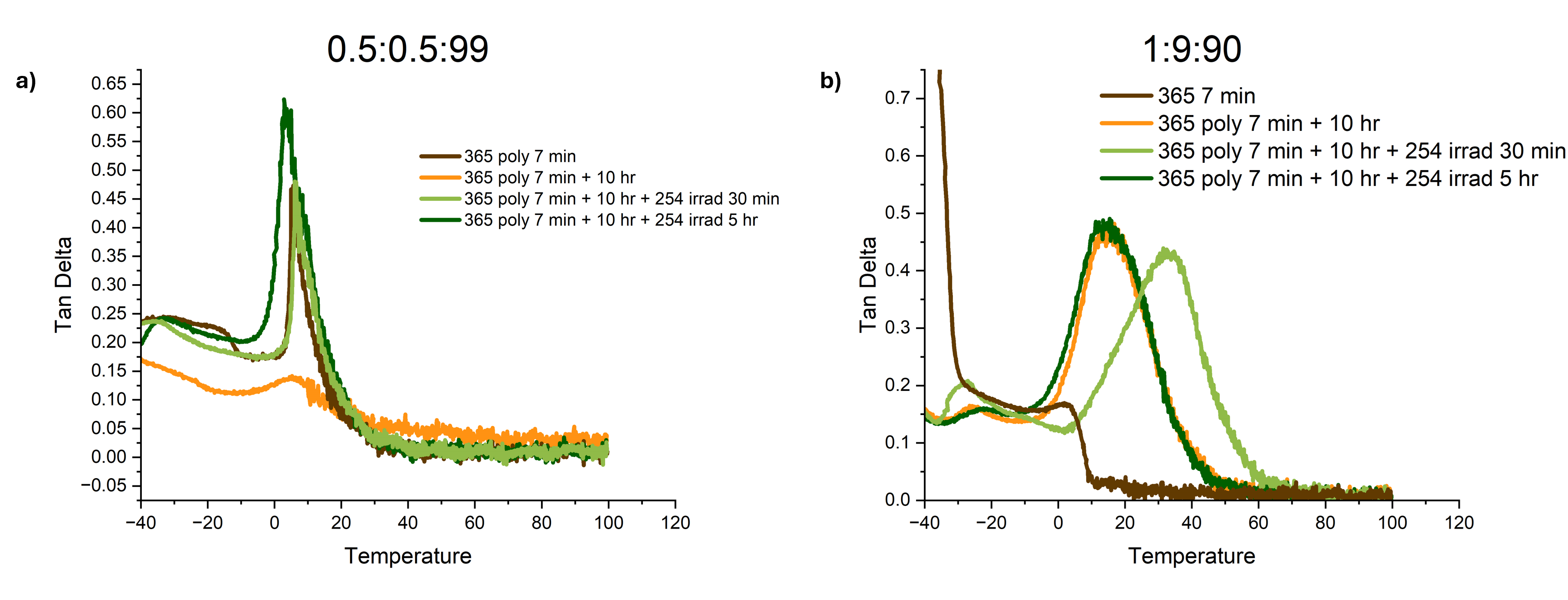}
    \caption{\textbf{Tan delta of 0.5:0.5:99 and 1:9:90 2 mm under different irradiation conditions.}}
    \label{fig:tan_D}
\end{figure}

    \begin{figure}[H]
    \centering
    \includegraphics[scale=0.6, angle=0, trim={0.5cm 0cm 0cm 0cm},clip]{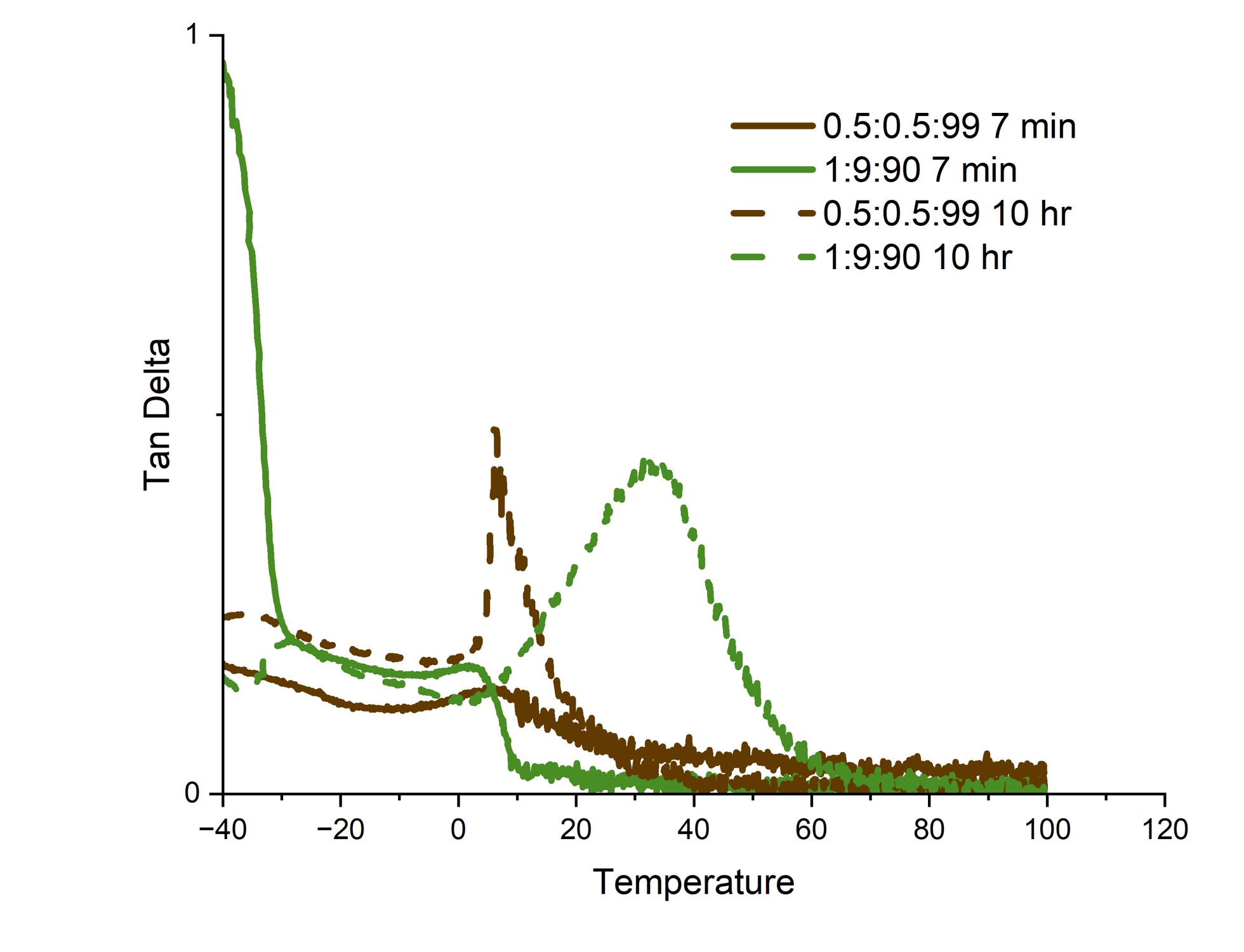}
    \caption{\textbf{Tan delta of 0.5:0.5:99 and 1:9:90 2 mm cured at 7 minutes and 10 hours.}}
    \label{fig:tanD_2}
\end{figure}

\end{document}